\ifdefined\MainSubmission\else
  \ifdefined\SupplementSubmission\else
    \documentclass{biometrika}
  \fi
\fi

\newif\ifSubmissionMain
\newif\ifSubmissionSupplement
\ifdefined\MainSubmission\SubmissionMaintrue\fi
\ifdefined\SupplementSubmission\SubmissionSupplementtrue\fi

\usepackage{url}
\usepackage{amsmath}
\usepackage{newtxtext}
\usepackage{xcolor}
\usepackage[normalem]{ulem}
\usepackage[subscriptcorrection]{newtxmath}
\usepackage{bm}
\usepackage[plain,noend]{algorithm2e}
\usepackage{tikz}
\usepackage{placeins}
\usepackage{multirow}
\usepackage{kotex}
\usetikzlibrary{arrows.meta,positioning,calc,fit,shapes.geometric}

\newcommand{\submissioncrossrefs}{%
  \ifdefined\SubmissionLabelProbe\else
    \InputIfFileExists{\jobname-1217-live-refs.tex}{}{%
      \InputIfFileExists{1217-crossrefs.tex}{}{%
        \PackageWarningNoLine{1208}{Cross-reference file missing; run build_1208_submission.sh}}}%
  \fi}
\ifSubmissionMain
  \submissioncrossrefs
\else\ifSubmissionSupplement
  \submissioncrossrefs
\fi
\fi

\graphicspath{{figures/}}

\makeatletter
\AtBeginDocument{%
  \ifx\@received\@empty
    \ifx\@revised\@empty\let\printhistory\relax\fi
  \fi}
\renewcommand{\algocf@captiontext}[2]{#1\algocf@typo. \AlCapFnt{}#2}

\def\@algocf@capt@plain{top}
\renewcommand{\algocf@makecaption}[2]{%
  \addtolength{\hsize}{\algomargin}%
  \sbox\@tempboxa{\algocf@captiontext{#1}{#2}}%
  \ifdim\wd\@tempboxa >\hsize%
    \hskip .5\algomargin%
    \parbox[t]{\hsize}{\algocf@captiontext{#1}{#2}}%
  \else%
    \global\@minipagefalse%
    \hbox to\hsize{\box\@tempboxa}%
  \fi%
  \addtolength{\hsize}{-\algomargin}%
}
\makeatother

\newcommand{\E}{\mathbb{E}}
\newcommand{\Prb}{\mathbb{P}}
\newcommand{\1}{\mathbf{1}}
\newcommand{\XY}{X\!\to\!Y}
\newcommand{\YX}{Y\!\to\!X}
\newcommand{\logit}{\operatorname{logit}}

\newcommand{\figurealttext}[1]{%
  \par\vspace{3pt}\noindent
  \parbox{\linewidth}{\figcaptionfont\raggedright Alt text: #1}\par}

\definecolor{gcol}{RGB}{110,110,110}
\newcommand{\cs}{0.70}
\newcommand{\drawmat}[8]{%
\begin{scope}[shift={(#1,#2)}]
 \foreach \r/\c/\val in {1/1/#3,1/2/#4,2/1/#5,2/2/#6}{%
   \pgfmathsetmacro{\xx}{(\c-1.5)*\cs}
   \pgfmathsetmacro{\yy}{(1.5-\r)*\cs}
   \def\fillc{white}%
   \ifnum\r=#7 \ifnum\c=#8 \def\fillc{black!14}\fi\fi
   \draw[fill=\fillc,draw=gcol,line width=0.3pt]
     (\xx-\cs/2,\yy-\cs/2) rectangle ++(\cs,\cs);
   \node[font=\scriptsize] at (\xx,\yy) {\val};}
 \pgfmathsetmacro{\dx}{(#8-1.5)*\cs}
 \pgfmathsetmacro{\dy}{(1.5-#7)*\cs}
 \draw[draw=black,line width=1.3pt] (\dx-\cs/2,\dy-\cs/2) rectangle ++(\cs,\cs);
\end{scope}}

\begin{document}

\jname{Biometrika}
\jyear{2026}
\jvol{XX}
\jnum{X}
\cyear{2026}
\markboth{S. Oh et~al.}{Parent--child orientation from phased haplotypes}

\title{Parent–child orientation using transmission asymmetry}

\author{SUNMIN~OH$^{1,2}$, DONGHYEON~LEE$^{1}$, CHOONGWON~JEONG$^{2,3}$,
HYOUNGMIN~MOON$^{2,3}$, SARA~JANG$^{2,3}$ \and GUNWOONG~PARK$^{1,2,4}$}
\affil{$^{1}$Department of Statistics\\
$^{2}$Institute for Data Innovation in Science\\
$^{3}$School of Biological Sciences\\
$^{4}$Interdisciplinary Program in Artificial Intelligence\\
Seoul National University, 1 Gwanak-ro, Gwanak-gu, Seoul 08826, Republic of Korea
\email{sunmin01111@gmail.com}
\email{donghyn03@gmail.com}
\email{cwjeong@snu.ac.kr}
\email{minlala@snu.ac.kr}
\email{jsl2651@snu.ac.kr}
\email{gw.park23@gmail.com}
}

\maketitle

\ifSubmissionSupplement\else
\begin{abstract}
%% Orientation from phased haplotypes %%
We develop a statistical framework for parent--child orientation from phased haplotypes, without external information such as age or pedigree. Our approach exploits a transmission asymmetry in which recombination switches the inherited sequence between parental haplotypes while remaining on one child haplotype. The transmission-asymmetry hidden Markov model (TA-HMM) compares the two directions by exchanging the parental and child switch probabilities between the two individuals, holding local matching evidence fixed and summing over latent sharing paths.
%% Theoretical guarantees for the sign of the score %%
We quantify transmission asymmetry with a blockwise true-haplotype score and characterize when it identifies the parent. An exact boundary representation connects this score to the TA-HMM log-likelihood ratio through shared boundary weights. For any admissible parametrization, we bound the probability of a wrong sign under explicit conditions. The bound allows the match distribution induced by phasing to differ from that specified by the TA-HMM and requires no exact path recovery. If the expected score has the correct sign, the error bound for the averaged score decays exponentially with the number of independent runs.
%% Orientation accuracy in the two phasing settings %%
On the 1240K input, TA-HMM achieved 99--100\% accuracy across block partitions for 100 parent--child pairs from the 1000 Genomes Project with about 134,000 reference individuals, compared with 59\% for a phased identity-by-descent (IBD) score. With about 3,000 reference individuals, averaging scores over ten phasing runs improved TA-HMM accuracy, yielding 63--69\% accuracy compared with 48\% for phased IBD.
\end{abstract}


\section{Introduction}\label{sec:introduction}

%% Why the direction of a parent--child pair matters %%
Identifying the parent in a known parent--child pair matters in pedigree reconstruction, forensic familial searching \citep{RohlfsEtAl:2013} and studies of ancient kinship \citep{MittnikEtAl:2019,RivollatEtAl:2023}. However, summaries of pairwise genetic sharing are symmetric between the two individuals and therefore cannot identify the parent \citep{GusevEtAl:2009,ManichaikulEtAl:2010,StaplesEtAl:2014}. Age information, pedigree records and genotypes from other relatives can help determine the direction, but are often unavailable in studies of ancient remains \citep{MonroyKuhnEtAl:2018,RingbauerEtAl:2024}. We study \emph{duo-only parent--child orientation}, the problem of identifying the parent from the pair's phased haplotypes alone.

%% Previous methods for assigning parent and offspring roles %%
When data from additional offspring are available, \citet{HowardVanDeWegLuby:2022} use them to identify the parent. For a pair with no other genotyped relatives, CARROT addresses parent--child orientation as part of a broader supervised classification of pedigree relationships \citep{KyriazopoulouPanagiotopoulouEtAl:2011}. For the specific task of orienting a known parent--child pair, \citet{WilliamsEtAl:2025} compare the total length of called identity-by-descent (IBD) segments assigned to each haplotype on each chromosome. They identify the individual whose IBD sharing is more concentrated as the child and report that orientation accuracy is sensitive to phasing errors.

%% Transmission asymmetry and the statistical problem %%
Our approach uses the sequence of local haplotype matches along a chromosome. Recombination can change which parental haplotype contributes to the inherited sequence, whereas that sequence remains on a single haplotype in the child. We call this property \emph{transmission asymmetry}. Using it to orient a pair from statistically phased haplotypes poses two difficulties. (i) \emph{Sharing-path ambiguity.} Even when the true haplotypes are known, the same local sequence matches can support different sharing paths that attribute switches to different individuals. (ii) \emph{Phasing switch errors.} A phasing switch error can conceal a recombination-induced switch in the parent or make the shared haplotype appear to switch in the child. The statistical task is therefore to combine evidence across possible sharing paths and establish when the resulting orientation score has the correct sign after phasing.

%% How TA-HMM addresses sharing-path ambiguity and phasing errors %%
We propose a \emph{transmission-asymmetry hidden Markov model} (TA-HMM) to compare the two candidate directions. To account for sharing-path ambiguity, the model marginalizes over latent sharing paths, weighting each by local matching evidence and the transition probabilities under the candidate direction. To accommodate phasing switch errors, it allows switches in either individual's haplotype assignment, with separate switch probabilities for the parent and child. Our contributions are as follows.
\begin{enumerate}
    %% Orientation score and algorithm for TA-HMM %%
    \item \textbf{Orientation score and algorithm for TA-HMM.} We define the orientation score as the log-likelihood ratio obtained by exchanging the parental and child switch probabilities while holding the local haplotype-matching evidence fixed. We specify a practical parametrization and compute the score exactly by a four-state forward recursion.

    %% Quantifying transmission asymmetry at block boundaries %%
    \item \textbf{Quantifying transmission asymmetry at block boundaries.}     
    We quantify transmission asymmetry with a blockwise score from the true haplotypes, using weighted switches at boundaries where adjacent blocks each have a unique best match. The score identifies the parent exactly when parent-only switches carry greater total weight than child-only switches. We then derive an exact boundary representation of the TA-HMM log-likelihood ratio that uses the same weights across all boundaries, with switch contrasts averaged over latent sharing paths along a self-dual bridge between the two orientations.

    %% Sign recovery under phasing uncertainty %%
    \item \textbf{Sign recovery under phasing uncertainty.} We derive an upper bound on orientation error under explicit margin and fluctuation conditions. The bound allows the match distribution induced by phasing to differ from that specified by the TA-HMM and requires no exact recovery of the sharing path. We give sufficient conditions for the expected score to favour the true direction. When it does, averaging scores from $K$ independent runs of the same phasing and scoring procedure gives an error bound of $\exp(-cK)$ for some $c>0$ independent of $K$.

    %% Numerical experiments %%
    \item \textbf{Numerical experiments.} Simulations examine how block width, marker density, and phasing switch errors affect the score components and orientation accuracy. For 100 parent--child pairs from the 1000 Genomes Project, we phased the 1240K input against two reference panels. The large-reference setting using the TOPMed R3 panel of about 134,000 individuals \citep{TaliunEtAl:2021} yielded 99--100\% orientation accuracy for TA-HMM across block partitions, compared with 59\% for phased IBD. In the small-reference setting using about 3,000 reference individuals from the expanded 1000 Genomes Project \citep{ByrskaBishop2022}, averaging scores across ten runs improved TA-HMM accuracy, yielding 63--69\% accuracy compared with 48\% for phased IBD.
\end{enumerate}

%%% Organization %%%
%Section~\ref{sec:related-work} reviews related methods. Sections~\ref{sec:observed-ta}--\ref{sec:results} develop the four contributions in the order listed above. Section~\ref{sec:discussion} discusses the findings and extensions. The appendices provide proofs, implementation details and additional analyses. 

%%%%%%%%%%%%%%%%%%%%%%%%%%%%%%%%%%%%%%%%%%%%%%%%%%%%%%%%%%%

\section{Related work}\label{sec:related-work}

%% Symmetric summaries of pairwise relatedness %%
Existing methods for inferring genetic relatedness from pairwise summaries are symmetric between the two individuals and therefore do not, by themselves, determine parent--child direction. PLINK and KING estimate pairwise relatedness from genotype summaries \citep{PurcellEtAl:2007,ManichaikulEtAl:2010}, while GERMLINE detects shared IBD segments from haplotype data \citep{GusevEtAl:2009}. PRIMUS combines pairwise relationship estimates across multiple individuals to reconstruct pedigrees \citep{StaplesEtAl:2014}.

%% How existing methods use or infer direction %%
For direction inference, \mbox{CARROT} assigns HMM likelihoods to ordered relationship hypotheses, including both parent--child orders. It combines these likelihoods with IBD and haplotype-frequency summaries using a supervised classifier that must be trained on simulated relative pairs \citep{KyriazopoulouPanagiotopoulouEtAl:2011}. Methods specifically targeting parent--child direction include the recombinant-inheritance tests of \citet{HowardVanDeWegLuby:2022}, which use additional family information to establish phase or localize recombination. \citet{WilliamsEtAl:2025} orient known parent--child pairs using haplotype-concentration scores from called phased IBD segments. Their statistic treats the estimated IBD segments and haplotype assignments as fixed.

%% Remaining statistical question %%
What remains open is how to infer parent--child direction from phased haplotypes while accounting for sharing-path ambiguity and phasing switch errors, and when such orientation is reliable. We develop a statistical framework to address both by quantifying transmission asymmetry. Table~\ref{tab:related-orientation} compares inference requirements and theoretical guarantees.

\begin{table}[t]
\caption{Comparison of TA-HMM with related orientation methods: inference requirements and theoretical guarantees.}
\label{tab:related-orientation}
\centering
\tablefont
\setlength{\tabcolsep}{1.5pt}
\begin{tabular*}{\textwidth}{@{\extracolsep{\fill}}lcccc@{}}
\noalign{\vskip 4pt}
& CARROT
& Howard et al.
& Williams et al.
& \textbf{TA-HMM} \\[3pt]
No trained relationship classifier
& X & O & O & \textbf{O} \\[4pt]

No hard IBD-segment calls required
& X & O & X & \textbf{O} \\[4pt]

No additional genotyped relatives
& O & X & O & \textbf{O} \\[4pt]

Theoretical orientation error bound
& X & X & X & \textbf{O} \\
\end{tabular*}
\begin{tabnote}
\raggedright
%% Criteria for the method comparison %%
O, criterion satisfied; X, not satisfied. The last row concerns an upper bound on orientation error under phasing uncertainty. TA-HMM, transmission-asymmetry hidden Markov model; IBD, identity by descent.
\end{tabnote}
\end{table}

\section{Orientation score and algorithm for TA-HMM}\label{sec:observed-ta}

%% Candidate orientations and chromosomal scope %%
TA-HMM assigns a likelihood to each candidate parent--child direction by exchanging the parental and child switch probabilities and summing over latent sharing paths. We define the model and its orientation score, then specify a parametrization and a forward recursion. Let $X$ and $Y$ form a known parent--child pair with unknown orientation
\[
D_0\in\{\XY,\YX\}.
\]
We consider any subset of human autosomes or analogous diploid chromosomes in other species.

\subsection{Observed haplotypes and match matrices}\label{sec:observed-blocks}

%% From unphased genotypes to ordered haplotypes %%
The observed data consist of a pair of unphased genotype arrays measured at finitely many genomic markers, indexed by $\ell=1,\ldots,L$. Statistical phasing \citep{BrowningTianZhouBrowning:2021,DelaneauMarchiniZagury:2012,LohPalamaraPrice:2016} converts these arrays into ordered haplotype pairs $(\widehat X^{(1)},\widehat X^{(2)})$ and $(\widehat Y^{(1)},\widehat Y^{(2)})$, where $\widehat X^{(u)}_\ell,\widehat Y^{(v)}_\ell\in\{0,1\}$ are the alleles at marker $\ell$, for $u,v\in\{1,2\}$. Both individuals are phased by the same procedure and marker set, without specifying the parent.

%% Blockwise counts of matching alleles %%
To capture transmission asymmetry from local sharing evidence, we partition each chromosome into ordered nonoverlapping blocks $\mathcal W_1,\ldots,\mathcal W_T$ and track haplotype switches across their boundaries $\mathcal G=\{1,\ldots,T-1\}$. Pooling the retained markers $\mathcal J_t\subset\mathcal W_t$ with $n_t=\vert{}\mathcal J_t\vert{}$ mitigates local sharing ambiguity within each block. The $2\times2$ match matrix for block $t$ is
\begin{equation}\label{eq:match-matrix}
M_t(u,v)=\sum_{\ell\in \mathcal J_t}\1\{\widehat X^{(u)}_\ell=\widehat Y^{(v)}_\ell\},\qquad u,v\in\{1,2\}.
\end{equation}

%% Exchanging individuals transposes the match matrix %%
Rows index the two phased haplotypes of $X$ and columns index the two phased haplotypes of $Y$. Figure~\ref{fig:ta-blockwise} illustrates this representation using true haplotypes. In this example, the best-matching row changes across blocks while the column remains fixed. Write $M=(M_1,\ldots,M_T)$ for the observed sequence of match matrices. Transposing each matrix exchanges the two individuals and corresponds to the reverse candidate orientation in the likelihood-ratio calculation.

\begin{figure}[!htbp]
\centering
\global\figwidth=\linewidth
\resizebox{\textwidth}{!}{%
\begin{tikzpicture}[>=Stealth,font=\small]

%% ================= panel (a) =================
\begin{scope}
  \def\xa{0}\def\xb{6.4}
  \def\ra{2.1}\def\rb{4.3}
  \def\bh{0.28}

  \foreach \y/\lab in {3.20/{$X^{(1)}$},2.60/{$X^{(2)}$},1.10/{$Y^{(1)}$},0.50/{$Y^{(2)}$}}{
    \draw[draw=gcol,fill=white] (\xa,\y-\bh/2) rectangle (\xb,\y+\bh/2);
    \node[left,font=\footnotesize] at (\xa-0.12,\y) {\lab};}

  \fill[black!22] (\xa,3.20-\bh/2) rectangle (\ra,3.20+\bh/2);
  \fill[black!22] (\ra,2.60-\bh/2) rectangle (\rb,2.60+\bh/2);
  \fill[black!22] (\rb,3.20-\bh/2) rectangle (\xb,3.20+\bh/2);
  \fill[black!22] (\xa,1.10-\bh/2) rectangle (\xb,1.10+\bh/2);
  \foreach \y in {3.20,2.60,1.10,0.50}{
    \draw[draw=gcol] (\xa,\y-\bh/2) rectangle (\xb,\y+\bh/2);}

  \foreach \x in {\ra,\rb}{\draw[dashed,black] (\x,-0.02) -- (\x,3.68);}
  \node[font=\scriptsize,above] at (\ra,3.68) {recombination};
  \node[font=\scriptsize,above] at (\rb,3.68) {recombination};

  \foreach \x/\ytop in {1.05/3.20, 3.20/2.60, 5.35/3.20}{
    \draw[->,gcol,line width=0.6pt] (\x,\ytop-\bh/2-0.05) -- (\x,1.10+\bh/2+0.05);}

  \node[rotate=90,font=\footnotesize] at (-1.15,2.90) {Parent $X$};
  \node[rotate=90,font=\footnotesize] at (-1.15,0.80) {Child $Y$};

  \node[font=\small] at (3.2,4.50) {(a) Transmission asymmetry};
\end{scope}

%% ================= panel (b) =================
\begin{scope}[xshift=8.15cm,yshift=1.35cm]

  \foreach \x/\lab in {0/{Block 1},2.1/{Block 2},4.2/{Block 3}}{
    \draw[draw=gcol,fill=black!5] (\x-0.70,2.52) rectangle (\x+0.70,2.88);
    \node[font=\scriptsize] at (\x,2.70) {\lab};}

  \begin{scope}[yshift=0.15cm]
  \drawmat{0}{1.0}{15}{6}{5}{4}{1}{1}
  \drawmat{2.1}{1.0}{4}{5}{16}{7}{2}{1}
  \drawmat{4.2}{1.0}{19}{8}{6}{5}{1}{1}

  \node[font=\tiny] at (-0.35,1.88) {1};
  \node[font=\tiny] at (0.35,1.88) {2};
  \node[font=\tiny] at (-0.85,1.35) {1};
  \node[font=\tiny] at (-0.85,0.65) {2};
  \node[font=\scriptsize] at (0,2.12) {Child};
  \node[font=\scriptsize,rotate=90] at (-1.15,1.00) {Parent};

  \foreach \x/\lab in {0/{$(1,1)$},2.1/{$(2,1)$},4.2/{$(1,1)$}}{
    \node[font=\scriptsize] at (\x,-0.02) {\lab};}
  \draw[->,thick] (0.85,-0.02) -- (1.25,-0.02);
  \draw[->,thick] (2.95,-0.02) -- (3.35,-0.02);
  \node[font=\scriptsize] at (2.10,-0.35) {Best-matching pair (parent, child)};

  \begin{scope}[yshift=-1.80cm]
    \draw[gcol,line width=0.3pt] (-0.55,0.20) -- (4.70,0.20);
    \draw[gcol,line width=0.3pt] (-0.55,0.20) -- (-0.55,1.15);
    \node[font=\tiny,left] at (-0.60,0.40) {2};
    \node[font=\tiny,left] at (-0.60,0.95) {1};
    \draw[black!25,line width=2.4pt] (-0.35,0.95) -- (4.55,0.95);
    \draw[black,line width=1.0pt]
      (-0.35,0.95) -- (1.05,0.95) -- (1.05,0.40) -- (3.15,0.40) -- (3.15,0.95) -- (4.55,0.95);
    \foreach \x in {1.05,3.15}{\draw[dotted,gcol] (\x,0.20) -- (\x,1.15);}
    \node[font=\scriptsize] at (1.05,-0.10) {Row switch};
    \node[font=\scriptsize] at (3.15,-0.10) {Row switch};
    \draw[black!25,line width=2.4pt] (4.80,0.95) -- (5.20,0.95);
    \draw[black,line width=1.0pt] (4.80,0.55) -- (5.20,0.55);
    \node[font=\scriptsize,right] at (5.25,0.95) {Child};
    \node[font=\scriptsize,right] at (5.25,0.55) {Parent};
  \end{scope}

  \end{scope}

  \node[font=\small] at (2.1,3.15) {(b) Local matches across blocks};
\end{scope}

\end{tikzpicture}
}
\caption{Transmission asymmetry with true haplotypes. Grey shading marks (a) the sequence transmitted from parent $X$ to child $Y$ and (b) unique best matches in the blockwise match matrices.}
\label{fig:ta-blockwise}
\figurealttext{The inherited sequence switches parental haplotypes but stays on one child haplotype. Across three blocks, dominant rows change while the dominant column remains fixed.}
\end{figure}
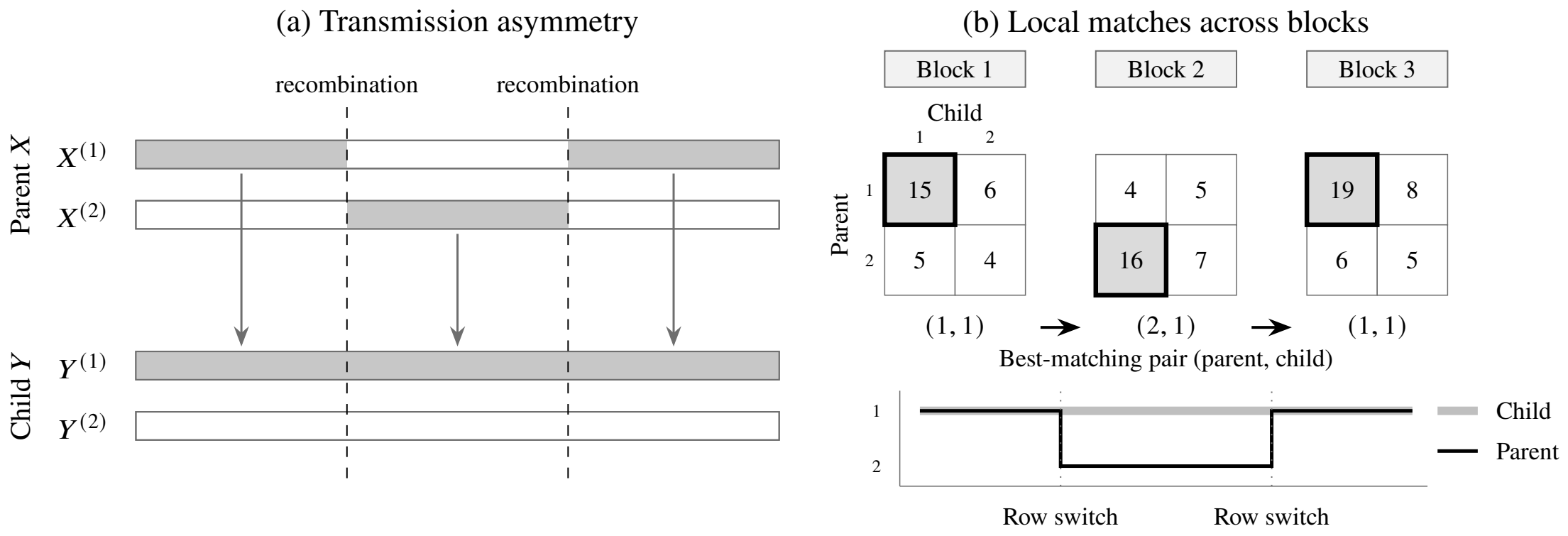
\FloatBarrier

\subsection{Latent sharing paths and directional likelihoods}\label{sec:ta-hmm-law}

%% Latent sharing paths for ambiguous matches %%
The match matrices need not determine a unique sharing path, so we represent local sharing by a latent state sequence. We formulate this as a hidden Markov model, a standard framework for inheritance, haplotype copying and pedigree-based phase refinement \citep{LanderGreen:1987,LiStephens:2003,OConnellEtAl:2014}. The TA-HMM joint probability mass function factorizes into an initial distribution, blockwise emissions and transition kernels. We specify these components and define the admissible parametrizations used in the subsequent analysis.

%% Joint probability mass function for a candidate transmission direction %%
Let $A=(A_1,\ldots,A_T)$ be a sequence of match matrices, and let $Z=(Z_1,\ldots,Z_T)$ be the latent state sequence, where $Z_t=(U_t,V_t)\in\{1,2\}^2$. 
%Here $U_t$ and $V_t$ index the haplotypes of $X$ and $Y$ in the candidate local sharing pair. 
Write $z=(z_1,\ldots,z_T)$ for a state path, with $z_t=(u_t,v_t)$. For a state $(u,v)$, write $(u,v)^\top=(v,u)$ and apply transposition componentwise to matrix sequences and paths. Under the candidate direction $\XY$, the first coordinate receives the parental switch probability and the second receives the child switch probability. For given $g$, $q$ and $\mu$, the single-chromosome TA-HMM joint probability mass function under this direction is
\begin{equation}\label{eq:ta-hmm-joint-law}
p_{\XY}(A,z;g,q,\mu)
=
\mu(z_1)
\prod_{t=1}^T g_t(A_t\mid z_t)
\prod_{t=1}^{T-1}Q_{t,q}(z_{t+1}\mid z_t).
\end{equation}
Then $Z$ is Markov and the block matrices are conditionally independent given $Z$, with $A_t$ depending on $Z$ only through $Z_t$.

%% State potentials from block emission probabilities %%
Here $g_t(\cdot\mid z)$ is a positive probability mass function over the match matrices for block $t$, for every state $z$. Its induced local state potential is
\[
    E_t^{A_t}(z)
    =
    \log g_t(A_t\mid z)
    -\log\sum_{z'}g_t(A_t\mid z').
\]

%% Separate switch probabilities for each coordinate %%
Let $q=\{q_U(t),q_V(t)\}_{t\in\mathcal G}$ be the transition family, with $q_U(t),q_V(t)\in[0,1]$. The TA-HMM transition at boundary $t$ in \eqref{eq:ta-hmm-joint-law} is
\begin{equation}\label{eq:transition-factorization}
Q_{t,q}(z_{t+1}\mid z_t)
=
Q_{q_U(t)}(u_{t+1}\mid u_t)
Q_{q_V(t)}(v_{t+1}\mid v_t),
\end{equation}
where $Q_p$ is the transition kernel on $\{1,2\}$ defined by ${Q_p(a'\mid a)=1-p}$ when $a'=a$ and $p$ otherwise, with $p\in[0,1]$. The coordinate factorization allows either or both latent coordinates to change, providing tolerance for phasing discrepancies while retaining separate transition probabilities for the two coordinates. These probabilities are specified as part of the TA-HMM; inference does not require estimating population transition probabilities.

\begin{definition}[Admissible parametrization]
\label{def:admissible}
%% Admissible TA-HMM parametrizations %%
A TA-HMM parametrization $\vartheta=(E,q,\mu)$ is admissible if the following conditions hold.
\begin{enumerate}
%% Potential symmetry under transposition and relabelling %%
\item[(i)] For every block $t$, match matrix $A_t$ and state $z$, the state potential $E_t^{A_t}(z)$ is finite and satisfies
\[
E_t^{A_t^\top}(z^\top)=E_t^{A_t}(z),
\qquad
E_t^{A_t'}(z')=E_t^{A_t}(z),
\]
where $A_t'$ and $z'$ are obtained by applying the same independent row and column label exchanges to $A_t$ and $z$.

%% Uniform initial sharing state %%
\item[(ii)] The initial distribution is uniform: $\mu(z)=1/4$ for every $z\in\{1,2\}^2$.

%% Interior switch probabilities %%
\item[(iii)] The transition probabilities satisfy $q_U(t),q_V(t)\in(0,1)$ for every boundary $t\in\mathcal G$.
\end{enumerate}
\end{definition}

%% Transition assignments under the reverse orientation %%
Transposition exchanges the two individuals, whereas row and column label exchanges relabel the haplotypes within each individual. Conditions (i) and (ii) ensure that the state potentials and the initial distribution, respectively, are invariant under these operations. For an admissible parametrization, $p_{\YX}(A,z;g,q,\mu)$ is defined by exchanging the assignments of $q_U$ and $q_V$ to the two coordinate transitions in \eqref{eq:ta-hmm-joint-law}.

%% A boundary weight for each coordinate-switch contrast %%
Through the coordinate factorization, exchanging the assignments gives a weighted coordinate-switch contrast at each boundary. The boundary weights associated with $q$ are
\[
w_{t,q}=\logit q_U(t)-\logit q_V(t),
\qquad
w_q=\{w_{t,q}:t\in\mathcal G\},
\]
and are finite by condition (iii). For $z=(u,v)$ and $z'=(u',v')$, factorization in \eqref{eq:transition-factorization} gives
\[
\log\frac{Q_{t,q}(z'\mid z)}{Q_{t,q}(z'^\top\mid z^\top)}
=
w_{t,q}\left(\1\{u'\ne u\}-\1\{v'\ne v\}\right).
\]

%% Marginal likelihood for one chromosome %%
For each candidate direction $D\in\{\XY,\YX\}$, marginalizing the latent path gives the single-chromosome TA-HMM likelihood,
\[
p_D(A;g,q,\mu)=\sum_z p_D(A,z;g,q,\mu).
\]

\subsection{The orientation log-likelihood ratio}\label{sec:forward-call}

%% The chromosome-level log-likelihood ratio %%
For a single-chromosome match-matrix sequence $A=(A_1,\ldots,A_T)$, we define the TA-HMM score as the log-likelihood ratio between the two candidate orientations,
\[
\Lambda_{T,\vartheta}(A)
=
\log\frac{p_{\XY}(A_{1:T};g,q,\mu)}
{p_{\YX}(A_{1:T};g,q,\mu)}.
\]
%% Orientation from the sign of the score %%
For the observed match-matrix sequence $M$, the orientation estimator $\widehat D$ selects $\XY$ when $\Lambda_{T,\vartheta}(M)>0$ and $\YX$ when $\Lambda_{T,\vartheta}(M)<0$. A zero score leaves the pair unoriented.

%% Cancellation of common emission factors %%
Since $g_t(A_t\mid z)=\bigl(\sum_{z'}g_t(A_t\mid z')\bigr)\exp\bigl(E_t^{A_t}(z)\bigr)$, the factor $\prod_t\sum_{z'}g_t(A_t\mid z')$ is common to the two candidate likelihoods and cancels from their ratio. We therefore work with the normalizer
\[
\mathcal Z_{\vartheta}(A_{1:T})
=
\sum_{z_{1:T}}
\mu(z_1)
\prod_{t=1}^{T}\exp\bigl(E_t^{A_t}(z_t)\bigr)
\prod_{t=1}^{T-1}Q_{t,q}(z_{t+1}\mid z_t).
\]
%% The reverse likelihood through transposition %%
Using Definition~\ref{def:admissible}(i) and (ii), reindexing the state path under coordinate exchange maps the reverse-candidate normalizer at $A_{1:T}$ to $\mathcal Z_{\vartheta}(A_{1:T}^\top)$. Consequently,
\[
\Lambda_{T,\vartheta}(A)
=
\log\mathcal Z_{\vartheta}(A_{1:T})
-
\log\mathcal Z_{\vartheta}(A_{1:T}^\top).
\]

%% Two forward passes with fixed parameters %%
The two normalizers are computed by the same forward recursion described in Section~\ref{sec:orientation-algorithm}, once on the match matrices and once on their transposes, with fixed block order and transition kernels. Transposition implements the reverse assignment of switch probabilities.

%% Emission completion %%
The score depends on $g$ only through the state potentials. Section~\ref{app:emission-completion} of the Supplementary Material constructs emissions giving the same score for every admissible parametrization.

%% Additivity of chromosome-level scores %%
Write $A^{(c)}_{1:T_c}$ for the match-matrix sequence over the $T_c$ blocks on chromosome $c$, with $T=\sum_cT_c$. For each candidate direction $D\in\{\XY,\YX\}$, let the multi-chromosome joint probability mass function $p_D(A,z;g,q,\mu)$ be the product of the single-chromosome joint probability mass functions, with an initial factor for each chromosome and no transition across chromosome breaks. The likelihoods and normalizers multiply across chromosomes, and the TA-HMM scores add,
\begin{equation}\label{eq:genome-wide-score}
    \Lambda_{T,\vartheta}(A)=\sum_c\Lambda_{T_c,\vartheta}(A^{(c)}_{1:T_c}).
\end{equation}
%% Exclusion of between-chromosome boundaries %%
For analyses combining multiple chromosomes, $\mathcal G$ contains only boundaries between adjacent blocks on the same chromosome, using the global block indexing convention. Relabelling either individual's haplotypes throughout a chromosome preserves the score (Section~\ref{app:chromosomewise-extension}).

% %% Additivity of chromosome-level scores %%
% Write $A^{(c)}_{1:T_c}$ for the $T_c$ blocks on chromosome $c$, with $T=\sum_cT_c$. Each chromosome starts a new path, so the normalizers multiply across chromosomes and the scores add,
% \begin{equation}\label{eq:genome-wide-score}
% \Lambda_{T,\vartheta}(A)=\sum_c\Lambda_{T_c,\vartheta}(A^{(c)}_{1:T_c}).
% \end{equation}

\subsection{A binomial state potential}\label{sec:blockwise-binomial-score}
%\subsection{A binomial state potential for computation}\label{sec:blockwise-binomial-score}

%% Block construction from recombination hotspots %%
We now give one parametrization for computing the score. Recombination hotspots on the genetic map determine the block boundaries, so blocks can differ in physical and genetic width. Figure~\ref{fig:marginal-ta-hmm} shows the calculation for one chromosome, with implementation details in Section~\ref{app:implementation}.

\begin{figure}[tbp]
\centering
\global\figwidth=\linewidth
\resizebox{0.81\linewidth}{!}{%
\begin{tikzpicture}[
  >=Latex,
  x=1mm,y=1mm,
  Zst/.style={draw,rounded corners=2pt,fill=white,align=center,minimum width=15mm,minimum height=7mm,font=\small},
  Mob/.style={draw,rounded corners=2pt,fill=gray!18,align=center,minimum width=20mm,minimum height=7mm,font=\small},
  ev/.style={draw,rounded corners=2pt,fill=gray!6,align=center,inner sep=1.8pt,minimum width=19mm,minimum height=7mm,font=\footnotesize},
  fac/.style={draw,diamond,aspect=1.85,fill=gray!5,align=center,inner sep=1.2pt,minimum width=18mm,minimum height=10mm,font=\small},
  arr/.style={->,thick},
  guide/.style={densely dotted,semithick}
]
\draw[rounded corners=3pt,fill=gray!4,draw=gray!55,dashed] (65,44) rectangle (137,57);
\node[font=\footnotesize] at (101,54) {transition probabilities at boundary $t$};
\node[ev,minimum width=32mm,minimum height=5.5mm]  (r) at (83,48.5) {parent axis: $\widehat q_U(t)$};
\node[ev,minimum width=32mm,minimum height=5.5mm]  (b) at (119,48.5) {child axis: $\widehat q_V(t)$};
\node[Zst] (z1) at (33,38) {$Z_{t-1}$};
\node[Zst] (z2) at (78,38) {$Z_t$};
\node[Zst] (z3) at (123,38) {$Z_{t+1}$};
\draw[arr] (z1) -- (z2);
\draw[arr] (z2) -- (z3);
\node[fac] (p1) at (55.5,38) {$\widehat Q_{t-1}$};
\node[fac] (p2) at (100.5,38) {$\widehat Q_t$};
\draw[arr] (r) -- (p2);
\draw[arr] (b) -- (p2);
\node[Mob] (m1) at (33,24) {$M_{t-1}$};
\node[Mob] (m2) at (78,24) {$M_t$};
\node[Mob] (m3) at (123,24) {$M_{t+1}$};
\draw[thick] (m1) -- (z1);
\draw[thick] (m2) -- (z2);
\draw[thick] (m3) -- (z3);
\node[font=\footnotesize,anchor=west] at (79,30.5) {$\widehat E_t$: state potential from $M_t$};
\node[draw,rounded corners=2pt,fill=gray!3,draw=gray!55,align=center,font=\footnotesize,
      minimum width=104mm,minimum height=6.5mm] (lam) at (78,14.5)
{TA-HMM score\quad $\widehat\Lambda_T=\log\widehat{\mathcal Z}(M_{1:T})-\log\widehat{\mathcal Z}(M_{1:T}^{\top})$};
\draw[guide] (m1.south) -- (m1.south|-lam.north);
\draw[guide] (m2.south) -- (m2.south|-lam.north);
\draw[guide] (m3.south) -- (m3.south|-lam.north);
\end{tikzpicture}
}
\caption{TA-HMM scoring on one chromosome. White boxes denote latent sharing states, shaded boxes observed match matrices and diamonds transition factors. The two directions share local matching evidence and exchange the parental and child switch probabilities.}
\label{fig:marginal-ta-hmm}
\figurealttext{Three linked latent sharing states each connect to an observed match matrix. Transitions use separate parental and child switch probabilities.}
\end{figure}
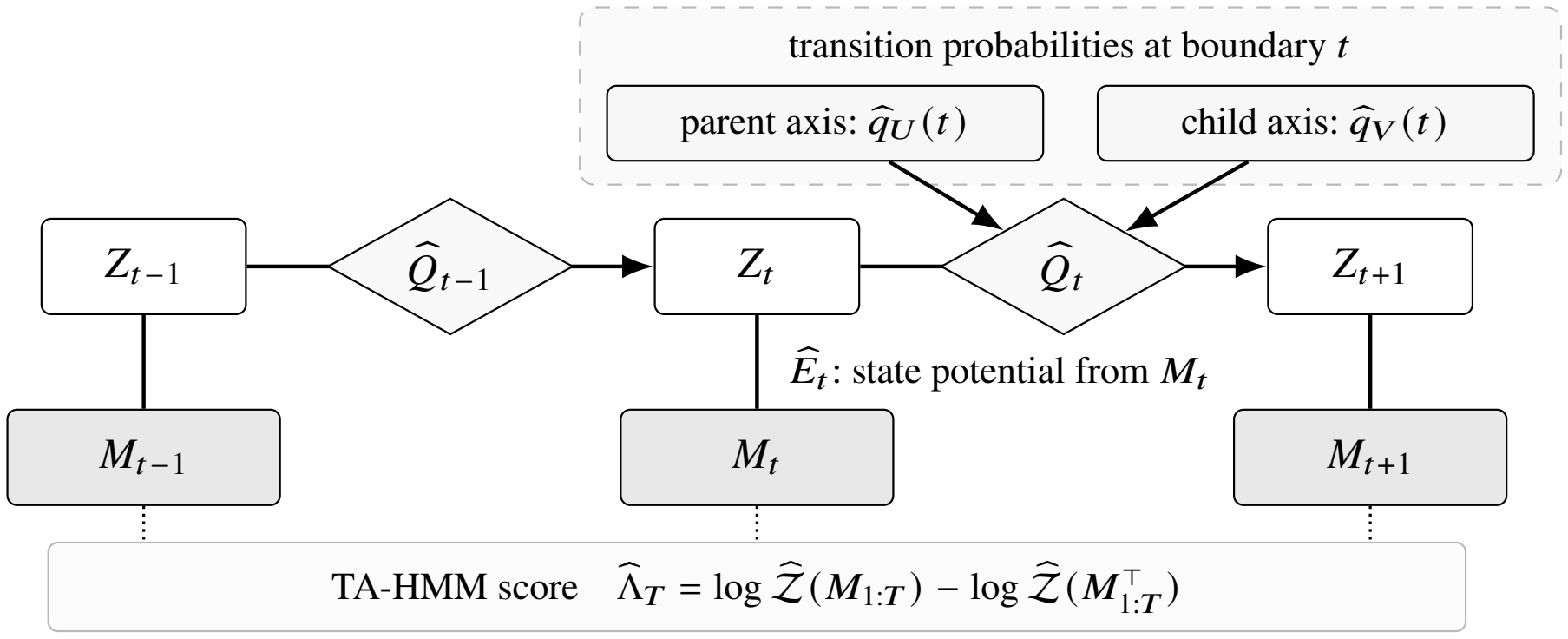

%% Binomial evidence for each candidate sharing state %%
For fixed $p_0\in(0,1)$ and $\varepsilon\in(0,1-p_0)$, the proposed parametrization assigns to each cell $z=(u,v)$ in block $t$ the binomial log score
\begin{equation}\label{eq:binomial-score}
e_t^{A_t}(u,v)
=
A_t(u,v)\log\frac{1-\varepsilon}{p_0}
+\bigl(n_t-A_t(u,v)\bigr)\log\frac{\varepsilon}{1-p_0}.
\end{equation}
%The score in \eqref{eq:binomial-score} is the log-likelihood ratio between two binomial match-count models with agreement probabilities $1-\varepsilon$ and $p_0$.
%% Baseline agreement and transmission mismatch probabilities %%
$p_0$ specifies the baseline agreement probability for a haplotype pair not sharing a transmitted segment, and $\varepsilon$ the mismatch probability for a candidate transmitted pair. For each chromosome, $p_0$ and $\varepsilon$ are computed from the data and shared across blocks, as described in Section~\ref{app:baseline-parameters}.
%On chromosome $c$, we estimate $p_0$ by omitting one best-matching cell in each nonempty block and averaging the three remaining match fractions $M_t(z)/n_t$ over cells and blocks. Tied best matches have the same count, so the estimate is independent of which one is omitted. We clip the result to $[10^{-6},1-10^{-6}]$ to obtain $\widehat p_{0,c}$ and set a fixed upper bound on the mismatch probability $\varepsilon_c=\min\{\varepsilon_0,(1-\widehat p_{0,c})/2\}$. Both probabilities are shared across blocks on the chromosome.

%% Normalizing the four state weights %%
The corresponding state potential normalizes the raw score over the four cells,
\[
\widehat E_t^{A_t}(z)=e_t^{A_t}(z)-\log\sum_{z'}\exp\bigl(e_t^{A_t}(z')\bigr),
\]
so that $\exp(\widehat E_t^{A_t})$ is a probability distribution on the four candidate cells. For the observed input, write $e_t(z)=e_t^{M_t}(z)$ and $\widehat E_t(z)=\widehat E_t^{M_t}(z)$. The probability mass functions $g_t(\cdot\mid z)$ constructed in Section~\ref{app:emission-completion} induce this normalized state potential.

%% The softmax form of the binomial potential %%
The $n_t$ term in \eqref{eq:binomial-score} is common to the four cells and cancels, giving
\begin{equation}\label{eq:emission-softmax}
\exp\bigl(\widehat E_t^{A_t}(z)\bigr)
=
\frac{\exp\bigl(a_tA_t(z)\bigr)}{\sum_{z'}\exp\bigl(a_tA_t(z')\bigr)},
\qquad
a_t=
\log\left(\frac{(1-\varepsilon)(1-p_0)}{\varepsilon p_0}\right).
\end{equation}

%% A positive slope preserves the best matches %%
Thus $a_t\equiv a$ within a run and chromosome. The choice of $\varepsilon\in(0,1-p_0)$ ensures $a_t>0$, so
\[
\arg\max_z\widehat E_t(z)=\arg\max_zM_t(z).
\]

%% How one additional match changes the relative weight %%
The state potential therefore attains its maximum exactly at the dominant cells of the observed match matrix. For fixed $a_t$, a one-count increase in $M_t(z)$ multiplies its weight relative to any unchanged cell by $e^{a_t}$, so $a_t$ controls how strongly the potential mass concentrates on those cells.

%% Coordinate information retained in tied blocks %%
The proposed state potential also retains partial information from tied dominant cells. If they lie within one row or column, the potential assigns greater weight to that row or column without selecting a unique cell, preserving information that discarding tied blocks would lose.

\subsection{Transition probabilities at block boundaries}\label{sec:boundary-transition}

%% Genetic spacing between neighbouring blocks %%
We parametrize the TA-HMM transition to reflect recombination on the parent axis and accommodate phasing label changes on the child axis. Two quantities enter the construction, a genetic spacing $d_t$ and a normalized marker density $\nu_t$. Let $\bar g_t$ be the mean genetic-map coordinate of the retained markers in block $\mathcal W_t$, measured in Morgans, and set
\[
d_t=\bar g_{t+1}-\bar g_t,\qquad t\in\mathcal G.
\]

%% Marker density relative to the chromosome median %%
The nondecreasing map ensures $d_t\ge0$. The density $\nu_t$ is normalized by the chromosome median, as specified in Section~\ref{app:marker-density}.
%At each boundary, the raw marker density is $(n_t+n_{t+1})/\max\{d_t,d_{\min}\}$, with $d_{\min}=0.000625$ Morgans. Within each chromosome, we clip the raw densities at the 5th and 95th percentiles of the positive raw densities and divide by the median of the positive clipped densities to obtain $\nu_t$.
%% Boundary covariates common to both orientations %%
The boundary covariates $(d_t,\nu_t)$ depend only on retained marker positions, the genetic map and the block partition, and are therefore common to both candidate orientations.

%% Parental switching from the genetic map %%
Along the shared-haplotype path, the transmitted parental index differs between $\bar g_t$ and $\bar g_{t+1}$ when an odd number of crossovers intervenes. This motivates defining the parent-axis transition probability using a scaled Haldane map function \citep{Haldane:1919},
\begin{equation}\label{eq:parent-switch}
\widehat q_U(t)
=
\min\left\{\overline{q},
\max\left\{\underline{q},\left(1-\exp(-2\rho d_t)\right)/2\right\}\right\},
\end{equation}
where $\rho>0$ is a map-scale parameter, and $\underline{q}$ and $\overline{q}$ are common lower and upper clipping bounds for both coordinate transitions, with $0<\underline{q}<\overline{q}<1/2$.

%% Child-axis tolerance for phasing discrepancies %%
The child coordinate of the shared-haplotype path is constant along the chromosome. The child-axis transition probability provides tolerance for phasing discrepancies and is modulated by the normalized marker density $\nu_t$ through
\begin{equation}\label{eq:child-switch}
\widehat q_V(t)
=
\min\left\{\overline{q},
\max\left\{\underline{q},1-\exp(-\xi_c d_t \nu_t)\right\}\right\},
\end{equation}
where $\xi_c>0$ controls the magnitude of the child-axis transition probability. Collect these probabilities in $\widehat q=\{\widehat q_U(t),\widehat q_V(t)\}_{t\in\mathcal G}$ and write $\widehat Q_t=Q_{t,\widehat q}$ for the resulting TA-HMM transition. The associated boundary weights are $\widehat w_t=w_{t,\widehat q}$, with $\widehat w=\{\widehat w_t:t\in\mathcal G\}$.

%% Ordering the two switch probabilities before clipping %%
%Let $\xi_0>0$ be a fixed upper bound on the chromosome-specific tolerance parameter.
%On each chromosome we take the largest $\xi_c\le\xi_0$ for which, before clipping, the parental switch odds are at least twice the child switch odds at every boundary with $d_t>0$. If no boundary has both positive spacing and positive density, we use $\xi_0$. This choice gives
For the proposed TA-HMM transition, the choice of $\xi_c$ in Section~\ref{app:transition-parameters} ensures
\begin{equation}\label{eq:xi-alignment}
1-\exp(-\xi_c d_t\nu_t)
<
[1-\exp(-2\rho d_t)]/2
\qquad\text{for every }\; t\in\mathcal G \quad\text{with}\quad d_t>0.
\end{equation}
%% Nonnegative boundary weights after clipping %%
Clipping both probabilities to the same interval gives $\widehat q_V(t)\le\widehat q_U(t)$ and hence $\widehat w_t\ge0$ at every boundary, with $\widehat w_t=0$ when $d_t=0$. Thus, the boundary weights align the coordinate-switch contributions with the biological transmission asymmetry.

\subsection{Computing and aggregating orientation scores}\label{sec:orientation-algorithm}

%% The implemented parametrization and its score %%
The proposed TA-HMM parametrization is $\widehat\vartheta=(\widehat E,\widehat q,\mu)$, where $\mu$ is the uniform initial distribution. For any match-matrix sequence $A$, write $\widehat\Lambda_T(A)=\Lambda_{T,\widehat\vartheta}(A)$, holding $\widehat\vartheta$ fixed as $A$ varies. In particular, write $\widehat{\mathcal Z}=\mathcal Z_{\widehat\vartheta}$ and use the shorter notation $\widehat\Lambda_T=\widehat\Lambda_T(M)$ for the score whose sign determines the orientation.

%% Admissibility of the implemented parametrization %%
The state potential $\widehat E$ is finite and equivariant under transposition and independent row and column label exchanges. The initial distribution is uniform, and the coordinate-switch probabilities $\widehat q_U(t)$ and $\widehat q_V(t)$ lie in $[\underline{q},\overline{q}]\subset(0,1)$. Thus $\widehat\vartheta$ is admissible.

%% Forward recursion for the chromosome normalizer %%
For a chromosome with $T_c$ locally indexed blocks, the forward weight $\alpha_t(z)$ sums all partial paths ending at $z$ in block $t$. The recursion \citep{Rabiner:1989} is
\begin{equation}\label{eq:forward-recursion}
\alpha_1(z)=\mu(z)\exp\bigl(E_1^{A_1}(z)\bigr),\qquad
\alpha_{t+1}(z')=
\exp\bigl(E_{t+1}^{A_{t+1}}(z')\bigr)
\sum_z\alpha_t(z)Q_{t,q}(z'\mid z),
\end{equation}
for $z,z'\in\{1,2\}^2$ and $t=1,\ldots,T_c-1$. The normalizer is $\mathcal Z_\vartheta(A_{1:T_c})=\sum_z\alpha_{T_c}(z)$. We evaluate the recursion on the log scale for numerical stability.

%% Linear-time computation of the genome-wide score %%
For each chromosome, we fit the state-potential parameters and construct the transitions once, then evaluate the state potentials at the match matrices and their transposes without refitting. Subtracting the log normalizers gives the chromosome score, and summing over chromosomes gives the orientation score in \eqref{eq:genome-wide-score}. Given the potentials and transitions, the calculation takes time linear in the total number of blocks. Sections~\ref{app:baseline-parameters}--\ref{app:transition-parameters} give the implementation formulas and default parameter values used in Algorithm~\ref{alg:observed-ta-hmm}.

\begin{algorithm}[!h]
\caption{TA-HMM orientation algorithm.}\label{alg:observed-ta-hmm}
\KwIn{Phased haplotype pairs $(\widehat X^{(1)},\widehat X^{(2)})$ and $(\widehat Y^{(1)},\widehat Y^{(2)})$ at retained markers, block partitions, genetic maps and parameters $(\varepsilon_0,\rho,\xi_0,\underline q,\overline q)$.}
\KwOut{Genome-wide score $\widehat\Lambda_T$ and orientation decision $\widehat D$.}
Set $\mu(z)=1/4$ for $z\in\{1,2\}^2$\;
\For{each chromosome $c$}{
\tcp{Construct the state potentials}
Compute $M_t$ using \eqref{eq:match-matrix}\;
Compute $\widehat p_{0,c}$.
Set $\varepsilon_c=\min\{\varepsilon_0,(1-\widehat p_{0,c})/2\}$ and form $\widehat E_t$ by \eqref{eq:emission-softmax}\;
\tcp{Construct the transition kernels}
Compute the genetic spacing $d_t$, normalized marker density $\nu_t$ and $\xi_c$\;
%Choose the largest $\xi_c\le\xi_0$ giving parental switch odds at least twice the child switch odds before clipping wherever $d_t>0$\;
Form $\widehat q_U(t)$ and $\widehat q_V(t)$ using \eqref{eq:parent-switch} and \eqref{eq:child-switch}, and set $\widehat Q_t=Q_{t,\widehat q}$\;
\tcp{Compute the chromosome-level score}
Apply \eqref{eq:forward-recursion} to $M^{(c)}_{1:T_c}$ and then to $(M^{(c)}_{1:T_c})^\top$ with the same parameters. Subtract the second log normalizer from the first to obtain $\widehat\Lambda_{T_c}$\;
}
%$\widehat\Lambda_T=\sum_c\widehat\Lambda_{T_c}$\;
Return $\widehat\Lambda_T=\sum_c\widehat\Lambda_{T_c}$ and $\widehat D$, with $\widehat D=\XY$ if $\widehat\Lambda_T>0$, $\widehat D=\YX$ if $\widehat\Lambda_T<0$, and $\widehat D=\text{unoriented}$ otherwise\;
\end{algorithm}

%% Averaging signed scores before assigning orientation %%
We extend orientation inference to repeated phasing runs by averaging scores computed using the same procedure. Each run recomputes the chromosome-specific $\widehat p_{0,c}$ and $\varepsilon_c$ and hence the state potentials. With fixed retained markers, partition and map, all runs share the transition family $\widehat q$ and boundary weights $\widehat w$. For TA-HMM scores $\widehat\Lambda_T^{(k)}$ from runs $k=1,\ldots,K$, orientation is determined by the sign of
\[
\widehat\Lambda^{\rm mean}_{T,K}
=\frac{1}{K}\sum_{k=1}^K\widehat\Lambda_T^{(k)}.
\]
Section~\ref{sec:aggregation-theory} bounds the error probability for independent runs of this procedure when the expected score favours the true direction.

\section{Quantifying transmission asymmetry at block boundaries}\label{sec:boundary-representation}

%% How block boundaries contribute to the orientation score %%
To clarify how the orientation log-likelihood ratio of Section~\ref{sec:forward-call} captures biological transmission asymmetry, we construct a blockwise reference score on the true haplotypes. We characterize when this reference score identifies the parent. We then express the TA-HMM log-likelihood ratio as an exact sum over all boundaries using the same weights, averaging the switch contrast at each boundary over latent paths along a bridge between the two orientations.

\subsection{A blockwise true-haplotype score}\label{sec:transmission-asymmetry}

%% Intuition for the blockwise true-haplotype score %%
Recombination can change which parental haplotype contributes to the inherited sequence, while leaving it on a single child haplotype. To quantify this transmission asymmetry at block resolution without local sharing ambiguity, the true-haplotype score compares changes in the locally best-matching haplotype pair between adjacent blocks each with a unique best match.

%% True haplotypes and fixed chromosomal labels %%
A superscript $\circ$ marks quantities constructed from the true haplotypes. Assume that $D_0=\XY$, and write $X^{(1)},X^{(2)}$ and $Y^{(1)},Y^{(2)}$ for the two true haplotypes of $X$ and $Y$. For each individual, the haplotype labels $(1)$ and $(2)$ are held fixed along the chromosome.

%% The two coordinates of the inherited sequence %%
At each genomic position, $Y$ inherits an allele from one of the two haplotypes of $X$. Let $U^\circ\in\{1,2\}$ record which haplotype of $X$ is transmitted, and let $V^\circ\in\{1,2\}$ record which haplotype of $Y$ carries the inherited allele. The pair $(U^\circ,V^\circ)$ forms the \emph{shared-haplotype path}.

The parental coordinate $U^\circ$ changes at recombination events \citep{KongEtAl:2002}, while $V^\circ$ remains constant under this labelling (Fig.~\ref{fig:ta-blockwise}(a)). If the shared-haplotype path were known, any discontinuity would therefore identify the parental axis. However, even when the true haplotypes are known, the shared-haplotype path need not be uniquely determined. 

%% Match matrices computed from true haplotypes %%
To turn this unobserved pathwise asymmetry into an orientation score, we introduce a blockwise representation of local sharing. Using the blocks and retained-marker sets of Section~\ref{sec:observed-blocks}, define the true-haplotype match matrix
\begin{equation}\label{eq:true-match-matrix}
M_t^\circ(u,v)
=
\sum_{\ell\in\mathcal J_t}
\1\{X_\ell^{(u)}=Y_\ell^{(v)}\},\qquad u,v\in\{1,2\},
\end{equation}
where $X_\ell^{(u)},Y_\ell^{(v)}\in\{0,1\}$ are the true alleles at marker $\ell$.
The set of dominant cells is
\[
\mathcal A_t^\circ=\arg\max_{z\in\{1,2\}^2}M_t^\circ(z).
\]

%% Resolved blocks and their dominant cells %%
If this set has more than one element, the block does not determine a unique local sharing state. We call block $t$ \emph{resolved} when $\mathcal A_t^\circ$ is a singleton and write $\mathcal B^\circ=\{t:|\mathcal A_t^\circ|=1\}$ for the set of resolved blocks. For each $t\in\mathcal B^\circ$, define the blockwise state
\[
Z_t^\circ=(U_t^\circ,V_t^\circ)
\]
as the unique element of $\mathcal A_t^\circ$. We use $Z_t^\circ$ as a blockwise summary of the evidence for local sharing.

%% Coordinate changes between adjacent resolved blocks %%
On each resolved block, the row and column coordinates of $Z_t^\circ$ record which haplotypes of $X$ and $Y$ dominate the local sharing evidence, respectively. Within the boundary set \(\mathcal G\) of Section~\ref{sec:observed-blocks}, the boundaries joining adjacent resolved blocks form the set
\[
\mathcal G^\circ=\{t\in\mathcal G:t\in\mathcal B^\circ\text{ and }t+1\in\mathcal B^\circ\},
\]
and we define
\[
S_t^{U,\circ}=\1\{U_{t+1}^\circ\ne U_t^\circ\},\qquad
S_t^{V,\circ}=\1\{V_{t+1}^\circ\ne V_t^\circ\},
\qquad t\in\mathcal G^\circ.
\]

%% Blockwise switches and biological crossovers %%
Given the pair's true haplotypes and block design, these indicators are deterministic. These coordinate changes need not be in one-to-one correspondence with biological crossovers.

%% A weighted true-haplotype orientation score %%
We formalize transmission asymmetry through a weighted contrast of row and column coordinate switches across resolved boundaries. Define the blockwise true-haplotype score by
\begin{equation}\label{eq:core-orientation-score}
\Lambda_{T,\mathcal G}^\circ(w)
=
\sum_{t\in\mathcal G^\circ}w_tC_t^\circ.
\end{equation}

%% Boundary weights and the sign convention %%
Here $C_t^\circ=S_t^{U,\circ}-S_t^{V,\circ}$ for $t\in\mathcal G^\circ$, and $w=\{w_t:t\in\mathcal G\}$ is a family of finite real boundary weights. For a given pair, block design and weight family, we say that the score identifies the orientation if it has the correct sign: positive for $D_0=\XY$ and negative for $D_0=\YX$. A zero score leaves the pair unoriented. Across chromosomes, we sum the chromosome-level scores in \eqref{eq:core-orientation-score}, counting only boundaries within chromosomes (Section~\ref{app:chromosomewise-extension}).
%Taking $w=w_q$ uses the boundary weights induced by the TA-HMM transition probabilities. 

\subsection{When the true-haplotype score identifies the parent}\label{sec:resolved-core}

%% Four classes of resolved boundaries %%
To characterize when this score identifies the orientation, define the following classes of resolved boundaries according to their coordinate-switch pattern,
\begin{equation}\label{eq:boundary-classes}
\begin{aligned}
\mathcal I_U^\circ&=\bigl\{t\in\mathcal G^\circ:(S_t^{U,\circ},S_t^{V,\circ})=(1,0)\bigr\},
&\mathcal I_V^\circ&=\bigl\{t\in\mathcal G^\circ:(S_t^{U,\circ},S_t^{V,\circ})=(0,1)\bigr\},\\
\mathcal I_\emptyset^\circ&=\bigl\{t\in\mathcal G^\circ:(S_t^{U,\circ},S_t^{V,\circ})=(0,0)\bigr\},
&\mathcal I_{UV}^\circ&=\bigl\{t\in\mathcal G^\circ:(S_t^{U,\circ},S_t^{V,\circ})=(1,1)\bigr\},
\end{aligned}
\end{equation}
so that $C_t^\circ$ equals $+1$ on $\mathcal I_U^\circ$, $-1$ on $\mathcal I_V^\circ$ and $0$ on $\mathcal I_\emptyset^\circ\cup\mathcal I_{UV}^\circ$.

\begin{proposition}[Orientation identification]
\label{prop:pathwise-alignment}

%% Contribution of single-coordinate switches %%
The true-haplotype score satisfies
\begin{equation}\label{eq:true-haplotype-llr}
\Lambda_{T,\mathcal G}^\circ(w)
=
\sum_{t\in\mathcal I_U^\circ}w_t
-
\sum_{t\in\mathcal I_V^\circ}w_t.
\end{equation}

%% Exact condition for identifying the parent %%
If $D_0=\XY$, the score identifies the orientation if and only if
\begin{equation}\label{eq:alignment-general}
\sum_{t\in\mathcal I_U^\circ}w_t
>
\sum_{t\in\mathcal I_V^\circ}w_t.
\end{equation}

\end{proposition}

%% Identification despite missed or ambiguous switches %%
Our blockwise construction turns transmission asymmetry into a comparison of weighted coordinate switches across resolved boundaries. Proposition~\ref{prop:pathwise-alignment} shows that this comparison can identify the orientation without exact recovery of every shared-path switch. Missed crossovers, simultaneous changes in both dominant-cell coordinates and locally incorrect dominant cells are permitted whenever their combined effect preserves \eqref{eq:alignment-general}. In particular, the coordinate-switch contrast assigns zero contribution to $\mathcal I_\emptyset^\circ$ and $\mathcal I_{UV}^\circ$, so neither class requires further restriction.

\subsection{Exact boundary representation of the TA-HMM log-likelihood ratio}\label{sec:boundary-contributions}

%% Path weights under the first orientation %%
We now connect the TA-HMM log-likelihood ratio to the true-haplotype score by expressing it as a sum of boundary contributions. For a match-matrix sequence $A$ spanning one or more chromosomes, let $z$ specify a sharing path $z^{(c)}_{1:T_c}$ on each chromosome $c$. Under $\XY$, define
\begin{equation}\label{eq:path-score}
f_{X,\vartheta}(A,z)
=
\left(\prod_c\mu(z_1^{(c)})\right)
\prod_{t=1}^{T}\exp\bigl(E_t^{A_t}(z_t)\bigr)
\prod_{t\in\mathcal G}Q_{t,q}(z_{t+1}\mid z_t).
\end{equation}

%% Reverse path weights and chromosome factorization %%
Let $f_{Y,\vartheta}(A,z)$ be \eqref{eq:path-score} with $q_U$ and $q_V$ exchanged between the two coordinate axes. The corresponding path sums factorize over chromosomes as
\[
\sum_zf_{X,\vartheta}(A,z)
=
\prod_c\mathcal Z_{\vartheta}(A^{(c)}_{1:T_c}),
\qquad
\sum_zf_{Y,\vartheta}(A,z)
=
\prod_c\mathcal Z_{\vartheta}
\bigl((A^{(c)}_{1:T_c})^{\top}\bigr).
\]

%% A geometric bridge and its directional endpoints %%
For $s\in[0,1]$, geometric interpolation of $f_{X,\vartheta}(A,z)$ and $f_{Y,\vartheta}(A,z)$ gives the bridge distribution $\Pi_s^A$ with normalizer $\mathcal Z_{s,\vartheta}(A)$,
\begin{equation}\label{eq:bridge-family}
\Pi_s^A(z\mid A)
=
\frac{f_{X,\vartheta}(A,z)^s
f_{Y,\vartheta}(A,z)^{1-s}}
{\mathcal Z_{s,\vartheta}(A)},
\quad
\mathcal Z_{s,\vartheta}(A)
=
\sum_zf_{X,\vartheta}(A,z)^s
f_{Y,\vartheta}(A,z)^{1-s}.
\end{equation}
The endpoints $\Pi_1^A$ and $\Pi_0^A$ are the directional smoothing distributions under $\XY$ and $\YX$, respectively, so $\Lambda_{T,\vartheta}(A)=\log\mathcal Z_{1,\vartheta}(A)-\log\mathcal Z_{0,\vartheta}(A)$. This bridge lets us express the log-normalizer difference as an integral of expected log ratios of the two path weights.

%% Interpolating transition logits along the bridge %%
Because $f_{X,\vartheta}$ and $f_{Y,\vartheta}$ share their initial and state-potential factors, their geometric interpolation changes only the transition factors. After normalization, $\Pi_s^A$ is therefore the smoothing distribution of a TA-HMM with a coordinate-factorized transition whose logits interpolate linearly between the two candidate orientations.

%% The switch contrast for a single path %%
For a state path $z$ with $z_t=(u_t,v_t)$, define the coordinate-switch indicators $S_t^U(z)$, $S_t^V(z)$ and the boundary contrast $C_t(z)$ for each $t\in\mathcal G$ by
\[
S_t^U(z)=\1\{u_{t+1}\ne u_t\},
\qquad
S_t^V(z)=\1\{v_{t+1}\ne v_t\},
\qquad
C_t(z)=S_t^U(z)-S_t^V(z).
\]

%% Averaging boundary contrasts along the bridge %%
Averaging the boundary contrasts over the bridge gives
\begin{equation}\label{eq:bridge-contrast}
\bar\delta_t(A)
=
\int_0^1
\E_{\Pi_s^A}\bigl[C_t(Z)\mid A\bigr]\,ds.
\end{equation}

%% Range of the bridge-averaged contrast %%
Since $C_t(z)\in\{-1,0,1\}$, $\bar\delta_t(A)\in[-1,1]$.

\begin{theorem}[Exact boundary representation and self-duality]
\label{thm:boundary-representation}

%% Exact boundary representation of the log-likelihood ratio %%
For any match-matrix sequence $A$ spanning one or more chromosomes and any admissible parametrization $\vartheta=(E,q,\mu)$, the TA-HMM score satisfies
\begin{equation}\label{eq:exact-representation}
\Lambda_{T,\vartheta}(A)
=
\sum_{t\in\mathcal G}w_{t,q}\,\bar\delta_t(A).
\end{equation}

%% Self-duality under exchange of individuals %%
For every $s\in[0,1]$ and collection of state paths $z$, the bridge satisfies the self-duality relation
\[
\Pi_s^{A^\top}(z^\top\mid A^\top)
=
\Pi_{1-s}^{A}(z\mid A).
\]

%% Reversing orientation reverses each boundary contrast %%
Consequently, $\bar\delta_t(A^\top)=-\bar\delta_t(A)$ for every $t\in\mathcal G$, and $\Lambda_{T,\vartheta}(A^\top)=-\Lambda_{T,\vartheta}(A)$.

\end{theorem}

%% Common weights link the reference and likelihood scores %%
Theorem~\ref{thm:boundary-representation} establishes that the TA-HMM score has the same weighted coordinate-switch structure as the true-haplotype score, with identical boundary weights when $w=w_q$. This common weighting lets us compare the scores without recovering a single sharing path. Exchanging the two individuals reverses the sign of each boundary contribution. Section~\ref{app:bridge-bracket} derives the endpoint bracket, which Section~\ref{sec:1000g} evaluates on real data.

%% Directional information from unresolved blocks %%
The true-haplotype score fixes the contrast at resolved boundaries and omits those adjoining unresolved blocks, whereas TA-HMM averages the coordinate-switch contrast over sharing paths and the bridge at every boundary. To illustrate how such boundaries can still carry directional information, consider two blocks with $n$ markers each and identical true-haplotype match matrices
\[
M_1^\circ=M_2^\circ=
\begin{pmatrix}
n & n-d\\
n & n-d
\end{pmatrix},
\qquad 1\le d\le n.
\]
Both blocks favour the first haplotype of $Y$ and leave the haplotype of $X$ unresolved, so the true-haplotype score is zero.
Nevertheless, because both blocks support the same haplotype of $Y$, TA-HMM favours $\XY$ whenever the first-coordinate switch probability exceeds the second. Summing over the unresolved coordinate of $X$, staying on that haplotype of $Y$ carries higher transition probability under $\XY$ than under $\YX$.
Specifically, suppose the exponentiated state potentials in columns $1$ and $2$ are $a$ and $b$, respectively, for either row in both blocks, with $a>b>0$. Writing $M^\circ=(M_1^\circ,M_2^\circ)$, $q_U=q_U(1)$ and $q_V=q_V(1)$, we obtain
\[
\Lambda_{2,\vartheta}(M^\circ)
=
\log
\frac{a^2+b^2-(a-b)^2q_V}
{a^2+b^2-(a-b)^2q_U}
>0
\qquad\text{if }q_U>q_V.
\]

\section{Sign recovery under phasing uncertainty}\label{sec:consistency-theory}

%% From a single phasing run to repeated runs %%
We first separate the effects of phasing and path marginalization to obtain a non-asymptotic single-run error bound and explicit bounds on these terms for the implemented score. We then derive conditions for the expected score to favour the true direction, under which the error bound for the averaged score decays exponentially across independent runs.

\subsection{Conditional distribution of the phasing output}\label{sec:conditional-phasing-law}

%% Conditional distribution of the phased matches %%
Throughout, we condition on the pair's true haplotypes, realised genotype calls and phasing inputs. Write $\mathbb P$ for the conditional distribution of the statistical phasing output and its induced distribution on $M$. The true-haplotype match matrices remain fixed while $M$ varies. Even when block $t$ is resolved at the true-haplotype level, $M_t$ need not have $Z_t^\circ$ as its unique dominant cell.

%% Scoring a fixed pair under the conditional distribution of the phasing output %%
The conditional distribution $\mathbb P$ is specified separately from the TA-HMM used for scoring. The resulting distribution of $M$ may therefore differ from the one specified by the model. The retained-marker sets, block design and transition family $q$ are fixed. We consider any TA-HMM parametrization $\vartheta=(E,q,\mu)$ that is admissible almost surely, allowing $E$ to depend measurably on the phasing output. Within each realisation, we hold $\vartheta$ unchanged when evaluating $\Lambda_{T,\vartheta}(A)$ at different match-matrix inputs $A$. By exchanging the two individuals if necessary, take $D_0=\XY$, so correct orientation requires a positive score.

\subsection{Hard-proxy decomposition of the TA-HMM score}\label{sec:score-decomposition}

%% Purpose of the hard proxy %%
We introduce a hard proxy score to isolate the effect of blockwise relabelling and separate it from within-block perturbation and path marginalization.
%% Choosing the blockwise projection of haplotype labels %%
For each individual $i$ and block $t$, let $\Phi_t^i\in\{0,1\}$ indicate whether the true-haplotype labels are retained or exchanged. The blockwise projection minimizes allele mismatches with the phased haplotypes over $\mathcal J_t$, with ties broken deterministically. Section~\ref{app:blockwise-projection} gives the detailed definition and properties of this projection.

%% Relabelled true-haplotype proxy matrices %%
Define the relabelled true-haplotype proxy
\[
\widetilde M_t(u,v)=M_t^\circ(u\oplus\Phi_t^X,v\oplus\Phi_t^Y),
\]
where $a\oplus0=a$ and $a\oplus1$ denotes the other haplotype label. The proxy preserves the true match counts up to row and column relabelling. The difference $M_t-\widetilde M_t$ captures residual discrepancies, including those due to within-block phasing switches or genotype errors.

%% Coordinate-switch contrasts after a projected label change %%
For binary indicators, $\oplus$ denotes addition modulo two. Let $\psi_t^i=\Phi_{t+1}^i\oplus\Phi_t^i$ indicate a projected label change at boundary $t$. With $C_t^\Phi=0$ outside $\mathcal G^\circ$, define it on $\mathcal G^\circ$ by
\[
C_t^\Phi=
(S_t^{U,\circ}\oplus\psi_t^X)-(S_t^{V,\circ}\oplus\psi_t^Y).
\]

%% Dominant cells of the proxy matrices %%
Because each $\widetilde M_t$ is a row--column permutation of $M_t^\circ$, the proxy has a unique dominant cell on $\mathcal B^\circ$. Thus $C_t^\Phi$ is the boundary contrast between adjacent proxy dominant cells on $\mathcal G^\circ$.

%% Weighted score from proxy dominant cells %%
Define the hard proxy score
\begin{equation}\label{eq:proxy-score}
\Lambda_{T,\mathcal G}^{\Phi}
=
\sum_{t\in\mathcal G}w_{t,q}C_t^\Phi.
\end{equation}

%% Difference between the proxy and true-haplotype scores %%
With $C_t^\circ=0$ outside $\mathcal G^\circ$, comparison with the true-haplotype score at weights $w_q$ gives
\begin{equation}\label{eq:projected-switch-score}
\Lambda_{T,\mathcal G}^{\Phi}
=
\Lambda_{T,\mathcal G}^\circ(w_q)+\mathcal P_T^{\mathrm{sw}},
\qquad
\mathcal P_T^{\mathrm{sw}}
=
\sum_{t\in\mathcal G}w_{t,q}(C_t^\Phi-C_t^\circ).
\end{equation}

%% How projected label changes affect the score %%
The projected-label-change term $\mathcal P_T^{\mathrm{sw}}$ records how changes in the blockwise projection labels alter the hard proxy score. If $\psi_t^X=\psi_t^Y=0$ at every resolved boundary, then $C_t^\Phi=C_t^\circ$ throughout and $\mathcal P_T^{\mathrm{sw}}=0$. Otherwise, changes at boundaries with large $|w_{t,q}|$ have a greater effect.

%% Decomposition into proxy score and two remainder terms %%
For any parent--child pair with specified true haplotypes and any statistical phasing output, the TA-HMM score decomposes as
\begin{equation}\label{eq:score-decomposition}
\Lambda_{T,\vartheta}(M)
=
\Lambda_{T,\mathcal G}^{\Phi}
+\mathcal P_T^{\mathrm{wb}}
+\widetilde{\mathcal S}_T,
\end{equation}
where
\[
\begin{aligned}
\mathcal P_T^{\mathrm{wb}}
=\Lambda_{T,\vartheta}(M)-\Lambda_{T,\vartheta}(\widetilde M),\qquad
\widetilde{\mathcal S}_T
=\Lambda_{T,\vartheta}(\widetilde M)
-\Lambda_{T,\mathcal G}^{\Phi}.
\end{aligned}
\]

%% Within-block discrepancies after label alignment %%
The within-block channel $\mathcal P_T^{\mathrm{wb}}$ is the effect of what remains after the best blockwise relabelling. If both individuals' phased haplotypes match their true haplotypes at all retained markers after blockwise relabelling, then $M=\widetilde M$ and $\mathcal P_T^{\mathrm{wb}}=0$.
%% Controlling discrepancies through changes in state potentials %%
The magnitude $|\mathcal P_T^{\mathrm{wb}}|$ can be controlled through differences between the state potentials evaluated at $M$ and $\widetilde M$, as shown in Section~\ref{app:within-block-stability}.

%% Bridge contrasts relative to proxy dominant cells %%
The path-marginalization term $\widetilde{\mathcal S}_T$ captures the contribution of integrating over latent paths to the hard proxy score. By Theorem~\ref{thm:boundary-representation}, $\Lambda_{T,\vartheta}(\widetilde M)$ uses bridge-averaged coordinate-switch contrasts in place of the fixed contrasts $C_t^\Phi$, with the same boundary weights as the hard proxy score. We measure the absolute differences between the boundary contrasts $C_t(Z)$ and $C_t^\Phi$ by
\[
R_T(\widetilde M)
=
\sum_{t\in\mathcal G}|w_{t,q}|
\int_0^1
\E_{\Pi_s^{\widetilde M}}\bigl[|C_t(Z)-C_t^\Phi|\bigm|\widetilde M\bigr]\,\mathrm{d}s.
\]

%% Bounding the contribution of path marginalization %%
Section~\ref{app:localization-channel} establishes $\widetilde{\mathcal S}_T\ge-R_T(\widetilde M)$,
linking agreement with the proxy boundary contrasts to preservation of the hard proxy's directional evidence.
Path marginalization can also contribute positively to the TA-HMM score by combining evidence from distinct latent paths.

\subsection{Sign recovery in a single phasing run}\label{sec:sign-guarantees}

%% Drift and martingale variation for a single phasing run %%
To bound the orientation error in a single phasing run, we use the Doob decomposition for the filtration in Section~\ref{app:projected-switch-filtration},
\[
\mathcal P_T^{\mathrm{sw}}
=A_T^{\mathrm{sw}}+\mathcal M_T^{\mathrm{sw}},
\]
where $A_T^{\mathrm{sw}}$ is the accumulated predictable drift and $\mathcal M_T^{\mathrm{sw}}$ is the terminal value of a centred martingale with terminal predictable quadratic variation $V_T$. The martingale increments are bounded in absolute value by $c_w=2\max_{t\in\mathcal G^\circ}|w_{t,q}|$, taken as zero if $\mathcal G^\circ$ is empty. Section~\ref{app:projected-switch-filtration} derives the concentration bound \eqref{eq:hard-proxy-concentration}. The score decomposition \eqref{eq:score-decomposition} becomes
\[
\Lambda_{T,\vartheta}(M)
=
\Lambda_{T,\mathcal G}^\circ(w_q)
+A_T^{\mathrm{sw}}
+\mathcal M_T^{\mathrm{sw}}
+\mathcal P_T^{\mathrm{wb}}
+\widetilde{\mathcal S}_T.
\]

\begin{theorem}[Non-asymptotic sign recovery]
\label{thm:sign-guarantee}

%% Within-block bound entering the joint margin %%
Suppose $\Lambda_{T,\mathcal G}^\circ(w_q)>0$. Put
\[
H_T^{\mathrm{wb}}=\sum_{t=1}^T
\Bigl[
\max_z\bigl\{E_t^{M_t}(z)-E_t^{\widetilde M_t}(z)\bigr\}-
\min_z\bigl\{E_t^{M_t}(z)-E_t^{\widetilde M_t}(z)\bigr\}
\Bigr].
\]
%% Positive joint margin and bounded variation on an event %%
Choose constants $m_T\in\mathbb R$ and $V_T^{\max}\ge0$ satisfying
\[
\Lambda_{T,\mathcal G}^\circ(w_q)+A_T^{\mathrm{sw}}
-H_T^{\mathrm{wb}}-R_T(\widetilde M)\ge m_T,
\qquad V_T\le V_T^{\max},
\]
almost surely on a measurable event $\mathcal E$. If $m_T>0$, then

%% Probability of a wrong sign or tie %%
\[
\mathbb P\bigl(\Lambda_{T,\vartheta}(M)\le0\bigr)
\le \mathbb P(\mathcal E^c)+\exp\!\left(
-\frac{m_T^2}
{2\min\!\left\{V_T^{\max}+c_w m_T/3,\ \sum_{t\in\mathcal G^\circ}w_{t,q}^2\right\}}
\right).
\]

\end{theorem}

%% Componentwise sufficient conditions for the joint margin %%
The margin $m_T$ can be obtained by bounding the components separately. One may take
\[
m_T=\Lambda_{T,\mathcal G}^\circ(w_q)+A_T^{\min}-B_T^{\mathrm{wb}}-B_T^{\mathrm{loc}},
\]
provided this value is positive, where $A_T^{\min}$, $B_T^{\mathrm{wb}}$ and $B_T^{\mathrm{loc}}$ are constants satisfying $A_T^{\mathrm{sw}}\ge A_T^{\min}$, $H_T^{\mathrm{wb}}\le B_T^{\mathrm{wb}}$ and $R_T(\widetilde M)\le B_T^{\mathrm{loc}}$ almost surely on $\mathcal E$.
%% Choosing the drift, variation and perturbation bounds %%
Lemma~\ref{lem:deterministic-rates} provides the drift and variation bounds $A_T^{\min}$ and $V_T^{\max}$. Lemma~\ref{lem:chain-score-stability} gives the perturbation bound used to choose $B_T^{\mathrm{wb}}$. For the proposed parametrization, Lemma~\ref{lem:margin-entry} bounds $R_T(\widetilde M)$ for each phasing output, and any constant dominating that expression almost surely on $\mathcal E$ provides a valid $B_T^{\mathrm{loc}}$.

%% Interpretation of the remaining margin %%
Theorem~\ref{thm:sign-guarantee} bounds the error probability for a given pair over the distribution of the phasing output. The margin $m_T$ is a lower bound on the directional evidence left after allowing for drift from label changes, within-block error and path marginalization. On $\mathcal E$, the score has the correct sign whenever the downward fluctuation of the martingale remains below $m_T$. For fixed $\mathcal E$, weights and variation bound, a larger margin gives a tighter error bound.

%% Path marginalization with true haplotypes as input %%
When true haplotypes are used as input, the channels for projected label changes and within-block perturbation vanish. Then $A_T^{\mathrm{sw}}=\mathcal M_T^{\mathrm{sw}}=V_T=0$, so one may take $A_T^{\min}=0$, $V_T^{\max}=0$ and $B_T^{\mathrm{wb}}=0$. The score reduces to $\Lambda_{T,\mathcal G}^\circ(w_q)+\widetilde{\mathcal S}_T$. The remaining term $\widetilde{\mathcal S}_T$ need not vanish for sign recovery. Integrating over latent paths can also strengthen orientation evidence by retaining information beyond the fixed contrasts on resolved boundaries. Table~\ref{tab:sim-margin} reports a positive mean contribution across pairs with true haplotypes as input.

%% Effects of block width, transitions and state potentials %%
The partition determines both the amount and the resolution of the evidence. Wider blocks can give a dominant match more support, but mixing sharing segments can narrow the gap between the leading matches. The partition also affects projected label changes and within-block discrepancies. Given a partition, the transition probabilities determine the boundary weights and affect the bridge distribution. With the partition and transition probabilities fixed, sharper state potentials can concentrate the bridge on paths agreeing with the proxy, but can also make the score more sensitive to within-block discrepancies. Sections~\ref{app:localization-channel} and~\ref{app:within-block-stability} quantify these dependencies through explicit bounds on path marginalization and within-block sensitivity.

\subsection{Bounds for the implemented score}\label{sec:implemented-score-conditions}

%% Within-block stability for the implemented score %%
Algorithm~\ref{alg:observed-ta-hmm} returns $\widehat\Lambda_T=\Lambda_{T,\widehat\vartheta}(M)$ with admissible $\widehat\vartheta$, so Theorem~\ref{thm:boundary-representation} gives its exact boundary representation with $w_q=\widehat w$. Under the margin and fluctuation conditions of Theorem~\ref{thm:sign-guarantee}, the probability of failing to orient the pair correctly satisfies the stated non-asymptotic bound. For the proposed state potential, the general bound in Lemma~\ref{lem:chain-score-stability} takes the explicit form
\[
\left|\mathcal P_T^{\mathrm{wb}}\right|
\le H_T^{\mathrm{wb}}=
\sum_{t=1}^Ta_t
\left[
\max_z\bigl\{M_t(z)-\widetilde M_t(z)\bigr\}
-
\min_z\bigl\{M_t(z)-\widetilde M_t(z)\bigr\}
\right].
\]
%% Match-count discrepancies and the binomial slope %%
Each block contributes $a_t$ times the range of the four entries of $M_t-\widetilde M_t$, thereby bounding how strongly its within-block discrepancies can change the TA-HMM score.

%% Localization through dominant-cell gaps and boundary contrasts %%
For the proposed state potential, gaps to non-dominant cells that dominate adjacent transition penalties suffice to control path marginalization, provided all adjacent dominant-cell pairs agree with the proxy contrasts. More generally, Lemma~\ref{lem:margin-entry} gives the following bound, with the local coefficients $b_t(s;A)$ defined in Section~\ref{app:localization-channel},
\[
R_T(\widetilde M)
\le \sum_{t\in\mathcal G}|\widehat w_t|
\int_0^1 b_t(s;\widetilde M)\,ds,
\]
thereby controlling the path-marginalization term through $\widetilde{\mathcal S}_T\ge -R_T(\widetilde M)$.

\subsection{Conditions for a positive expected TA-HMM score}\label{sec:observation-model}

%% Expected score for a fixed parent--child direction %%
We now examine when the expected TA-HMM score is positive under $D_0=\XY$. Recall from \eqref{eq:projected-switch-score} that $\mathcal P_T^{\mathrm{sw}}$ is the change from the true-haplotype score to the hard proxy score.
%% Boundarywise probabilities of projected label changes %%
To examine how projected label changes affect the expected TA-HMM score, let
\[
\pi_t^i=\mathbb P(\psi_t^i=1),\qquad i\in\{X,Y\},
\]
be the probabilities of projected label changes at boundary $t$. These are not conventional switch-error rates between consecutive heterozygous markers. No independence across boundaries or between individuals is required.

\begin{proposition}[Positive expected TA-HMM score]
\label{prop:positive-mean-score}

%% Lower bound on the expected TA-HMM score %%
Put $r_t=\pi_t^X+\pi_t^Y$ for $t\in\mathcal G^\circ$. Then
\begin{equation}\label{eq:positive-mean-condition}
\E_{\mathbb P}\bigl[\Lambda_{T,\vartheta}(M)\bigr]
\ge
\sum_{t\in\mathcal G^\circ}w_{t,q}(1-r_t)C_t^\circ
+B_T^{\mathrm{imb}}
-
\E_{\mathbb P}\bigl[|\mathcal P_T^{\mathrm{wb}}|\bigr]
-
\E_{\mathbb P}\bigl[R_T(\widetilde M)\bigr],
\end{equation}
where $B_T^{\mathrm{imb}}=\sum_{t\in\mathcal I_\emptyset^\circ}w_{t,q}(\pi_t^X-\pi_t^Y)-\sum_{t\in\mathcal I_{UV}^\circ}w_{t,q}(\pi_t^X-\pi_t^Y)$.

%% Sufficient condition for a positive mean %%
In particular, a positive right-hand side in \eqref{eq:positive-mean-condition} ensures $\E_{\mathbb P}\bigl[\Lambda_{T,\vartheta}(M)\bigr]>0$.

\end{proposition}

%% Mean proxy score under a common label-change rate sum %%
Under Proposition~\ref{prop:positive-mean-score}, the first two terms on the right-hand side of \eqref{eq:positive-mean-condition} give the expected hard proxy score. If $r_t=r$ at every nonzero-contrast boundary, then
\[
\E_{\mathbb P}[\Lambda_{T,\mathcal G}^{\Phi}]
=(1-r)\Lambda_{T,\mathcal G}^\circ(w_q)+B_T^{\mathrm{imb}}.
\]

%% From the proxy mean to the TA-HMM mean %%
Equal projected label-change probabilities on $\mathcal I_\emptyset^\circ\cup\mathcal I_{UV}^\circ$ give $B_T^{\mathrm{imb}}=0$, so the expected hard proxy score preserves the sign of the true-haplotype score whenever that score is nonzero and $r<1$. Unequal probabilities allow these zero-contrast boundaries to contribute to the proxy mean through $B_T^{\mathrm{imb}}$, which can reinforce or oppose the true-haplotype direction. The expected TA-HMM score is positive if this retained proxy mean exceeds the expected within-block and path-marginalization bounds.

\subsection{Averaging independent phasing runs}\label{sec:aggregation-theory}

%% Mean score across repeated phasing runs %%
For independent runs of the same phasing and scoring procedure, a positive expected score gives an error bound for the averaged score that decreases exponentially with the number of runs. With a common transition family, the exact boundary representation bounds the scores uniformly even when the state potentials are recomputed in each run.
% Let $\Lambda_T^{(1)},\ldots,\Lambda_T^{(K)}$ denote the TA-HMM scores from $K$ phasing runs, and write
% \[
% \Lambda^{\rm mean}_{T,K}
% =\frac1K\sum_{k=1}^K\Lambda_T^{(k)}.
% \]

\begin{corollary}[Aggregation over phasing runs]
\label{cor:aggregation}

%% Exponential error bound under independent identical runs %%
Let $\Lambda_T^{(1)},\ldots,\Lambda_T^{(K)}$ be independent and identically distributed TA-HMM scores from $K$ runs of the same phasing procedure under the conditional distribution $\mathbb P$. Assume that each run yields an admissible parametrization and that all runs share the same transition family $q$.  Write $\Lambda^{\rm mean}_{T,K}=K^{-1}\sum_{k=1}^K\Lambda_T^{(k)}$ and put $W_T=\sum_{t\in\mathcal G}|w_{t,q}|$. If $\E_{\mathbb P}[\Lambda_T^{(1)}]>0$, then
\[
\begin{aligned}
\mathbb P\bigl(\Lambda^{\rm mean}_{T,K}\le0\bigr)
&\le
\exp\!\left[
-\frac{K\left(\E_{\mathbb P}[\Lambda_T^{(1)}]\right)^2}
{2\min\!\left\{
\operatorname{var}_{\mathbb P}(\Lambda_T^{(1)})
+2W_T\E_{\mathbb P}[\Lambda_T^{(1)}]/3,\,
W_T^2
\right\}}
\right].
\end{aligned}
\]
\end{corollary}

%% Variance, score range and the gain from aggregation %%
Corollary~\ref{cor:aggregation} quantifies the gain from aggregation at finite $K$. The first term in the minimum incorporates the single-run score variance, whereas the second uses only the deterministic range $W_T$. For a given pair under a fixed phasing and scoring procedure with $\E_{\mathbb P}[\Lambda_T^{(1)}]>0$, the bound has the form $\exp(-cK)$, where $c>0$ is independent of $K$, so the averaged score recovers the correct orientation with probability tending to one as $K\to\infty$. Proposition~\ref{prop:positive-mean-score} gives a sufficient condition for a positive expected score.

%% Application to repeated runs of the orientation algorithm %%
For repeated runs of Algorithm~\ref{alg:observed-ta-hmm} with the same retained markers, partition and genetic map, all runs share the same transition family $\widehat q$ and $W_T$. Each run recomputes \(\widehat p_{0,c}\) and \(\varepsilon_c\) from its phased haplotypes, allowing the state potentials to vary. Independent phasing randomizations still yield independent and identically distributed scores, as required by Corollary~\ref{cor:aggregation}.

\section{Numerical experiments}\label{sec:results}

%% Simulated transmissions and 1000 Genomes validation %%
We evaluate Algorithm~\ref{alg:observed-ta-hmm} on synthetic transmissions and real phased parent--child pairs from the expanded 1000 Genomes Project \citep{ByrskaBishop2022}. Using 1240K panel sites \citep{RohlandEtAl:2022}, the simulations examine how block width, switch-error rate and switch-error dependence affect the score decomposition of Section~\ref{sec:score-decomposition}. Specifically, we relate the projected-label-change, within-block and path-marginalization terms to orientation accuracy. The real-data analysis compares input marker panels and evaluates score aggregation over phasing runs.

%% Orientation methods and matched scoring inputs %%
Both analyses compare TA-HMM with the phased-IBD score of \citet{WilliamsEtAl:2025} and with a local hard score derived from the same match matrices. All three scores use the same haplotypes and retained markers within each comparison. Phased-IBD segment calling also uses a background sample (Section~\ref{app:comparison}). The local hard score uses TA-HMM boundary weights only between observed blocks with unique best matches (Section~\ref{app:synthetic-comparators}), whereas TA-HMM combines partial matching evidence across blocks through the transition model even without unique best matches. We compare the hotspot and equal-cM partitions in both analyses. For evaluation, we take $D_0=\XY$, so correct orientation requires a positive score.

For one pair on the 1240K panel, runtimes after shared preprocessing were 65.5~min for CARROT feature computation alone \citep{KyriazopoulouPanagiotopoulouEtAl:2011}, 22.0~min for phased IBD and 1.1~s for TA-HMM. We therefore exclude CARROT from the comparisons.

\subsection{Orientation under simulated switch errors}\label{sec:simulation}

%% Simulated meioses, block widths and switch-error dependence %%
We generate four meiosis replicates for each of 100 fixed founder pairs with Ped-sim \citep{Caballero2019}, yielding 400 parent--child pair realisations. No statistical phasing or genotype-error injection is performed. We evaluate the same haplotypes with the hotspot partition and equal-cM partitions of $0.05$, $0.25$ and $1.00$. Switch errors are introduced between adjacent retained heterozygous sites using a stationary binary Markov chain with switch-error probability $\epsilon$ and dependence parameter $\eta\in\{0,0.2,0.5\}$. We consider $0\le\epsilon\le0.01$, with $\eta=0$ as the independent-switch control. Increasing $\eta$ at fixed $\epsilon$ makes consecutive switch errors more likely while preserving the switch-error rate. Section~\ref{app:simulation-processing} details the simulation design. Section~\ref{app:asymmetric-switch-errors} considers unequal parent and child switch-error probabilities.

%% Score components on true haplotypes %%
Table~\ref{tab:sim-margin} compares the true-haplotype score, $\Lambda^\circ$, with the TA-HMM score, $\widehat\Lambda$, both summed over autosomes, at zero switch error. With true haplotypes as input, $\mathcal P_T^{\rm sw}=\mathcal P_T^{\rm wb}=0$, so the decomposition reduces to $\widehat\Lambda=\Lambda^\circ+\widetilde{\mathcal S}_T$.

\begin{table}[!htbp]
\setlength{\tabcolsep}{2.5pt}
\small
\tbl{Scores and decomposition with true haplotypes as input.}{
\begin{tabular*}{\textwidth}{@{\extracolsep{\fill}}lccccc@{}}
\noalign{\vskip 4pt}
Partition &
$\Lambda^\circ$ &
$\widetilde{\mathcal S}_T$ &
$\widehat\Lambda$ &
$\Lambda^\circ>0$ &
$\widehat\Lambda>0$ \\[3pt]
Hotspot & $45.97\ (11.15)$ & $36.43\ (10.38)$ & $82.39\ (12.80)$ & $400/400$ & $400/400$ \\
Equal $0.05$ cM & $8.55\ (5.05)$ & $82.83\ (13.78)$ & $91.38\ (13.54)$ & $390/400$ & $400/400$ \\
Equal $0.25$ cM & $49.26\ (10.57)$ & $32.53\ (10.01)$ & $81.80\ (12.13)$ & $400/400$ & $400/400$ \\
Equal $1.00$ cM & $78.59\ (11.52)$ & $3.49\ (3.54)$ & $82.08\ (11.85)$ & $400/400$ & $400/400$ \\
\end{tabular*}}
\label{tab:sim-margin}
\begin{tabnote}
%% Units and summaries for the simulated scores %%
Entries are means (standard deviations in parentheses) or positive-score counts. cM, centimorgan.
\end{tabnote}
\end{table}

%% Orientation at zero switch error %%
The true-haplotype score uses only resolved boundaries, whereas the TA-HMM score also averages over paths through unresolved blocks, as in the two-block example in Section~\ref{sec:boundary-contributions}. In these simulations, path marginalization increased the mean score under all four partitions and raised accuracy from $97.5\%$ to $100\%$ with $0.05$ cM blocks. On the hotspot partition, the mean true-haplotype score was 45.97 and the mean path-marginalization term was +36.43, giving a mean TA-HMM score of 82.39. With 0.05 cM blocks, the mean path-marginalization term was +82.83. TA-HMM achieved $100\%$ accuracy under all four partitions.

\begin{figure}[tbp]
\centering
\includegraphics[width=\textwidth]{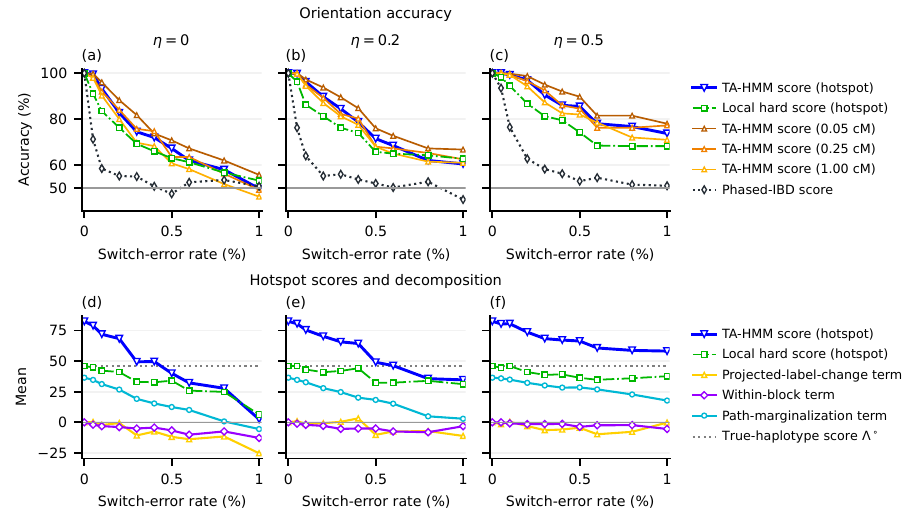}
\caption{Orientation under simulated switch errors. Columns correspond to $\eta=0,0.2,0.5$. Panels (a)--(c) show accuracy (\%) over 400 realisations; (d)--(f) show mean signed TA-HMM and local hard scores and the three decomposition terms. The TA-HMM score is the sum of the true-haplotype score and the three decomposition terms.}
\label{fig:finiteres}
\figurealttext{Accuracy generally falls with increasing switch-error rate. At 0.5\%, the strongest switch dependence gives higher hotspot TA-HMM accuracy and mean path-marginalization contribution than independent switches.}
\end{figure}

%% Accuracy under independent switch errors %%
With switch errors, TA-HMM was more accurate than phased IBD across nearly all tested settings in Fig.~\ref{fig:finiteres}(a)--(c). Under independent switches, increasing the switch-error rate from $0.05\%$ to $0.5\%$ lowered hotspot TA-HMM accuracy from $99.5\%$ to $67.25\%$ and phased-IBD accuracy from $71.25\%$ to $47.5\%$. Switch errors can redistribute called sharing between haplotypes and thereby change the concentration used by the phased-IBD score (Section~\ref{app:comparison}).

%% Clustering of switch errors at a fixed rate %%
At the same $0.5\%$ switch-error rate, hotspot TA-HMM achieved $85.5\%$ accuracy at $\eta=0.5$, exceeding phased IBD by $32.5$ percentage points. The mean path-marginalization contribution was larger than under independent switches, while the projected-label and within-block contributions changed less (Fig.~\ref{fig:finiteres}(d)--(f)). Complementing these results, hotspot TA-HMM outperformed the local hard score at all tested switch-error rates from $0.05\%$ to $0.5\%$ for all three values of $\eta$.

\subsection{100 parent--child pairs from the 1000 Genomes Project}\label{sec:1000g}

%% Validation design and marker-panel comparison %%
We use 50 reported trios from the expanded 1000 Genomes Project \citep{ByrskaBishop2022,NYGC3202:2022}. Each trio contributes two parent--child pairs with the same child, yielding 100 pairs for evaluation. Pedigree labels specify the evaluation directions but are not supplied for phasing. We use the 1240K panel and its Human Origins, 390K and Affymetrix 6.0 subsets as phasing inputs. Changing the input marker panel can affect both the markers scored and the phased haplotypes.

%% Phasing settings and score aggregation %%
We evaluate orientation in two phasing settings. In the large-reference setting, we use Eagle through the TOPMed Imputation Server with its R3 reference panel of 133,597 individuals \citep{LohEtAl:2016,TaliunEtAl:2021}. In the small-reference setting, we perform ten phasing runs with different seeds using Beagle~5.5 \citep{BrowningTianZhouBrowning:2021} and approximately 3,000 reference individuals from the expanded 1000 Genomes Project, excluding the evaluation individuals and their identified relatives (Section~\ref{app:nygc-reconstruction}). For TA-HMM, phased IBD and the local hard score, we average each pair's ten signed genome-wide scores (Section~\ref{app:aggregation-results}).

%% 1240K input accuracy within each phasing setting %%
On the 1240K input, TA-HMM achieved 99--100\% accuracy across the four partitions in the large-reference setting, compared with 59\% for phased IBD (Table~\ref{tab:partitions-topmed}). In the small-reference setting, with 0.05 cM blocks, averaging ten genome-wide scores increased TA-HMM accuracy from 63\% to 69\%, while phased IBD accuracy fell from 52.7\% to 48\%.

\begin{figure}[tbp]
\centering
\includegraphics[width=\textwidth]{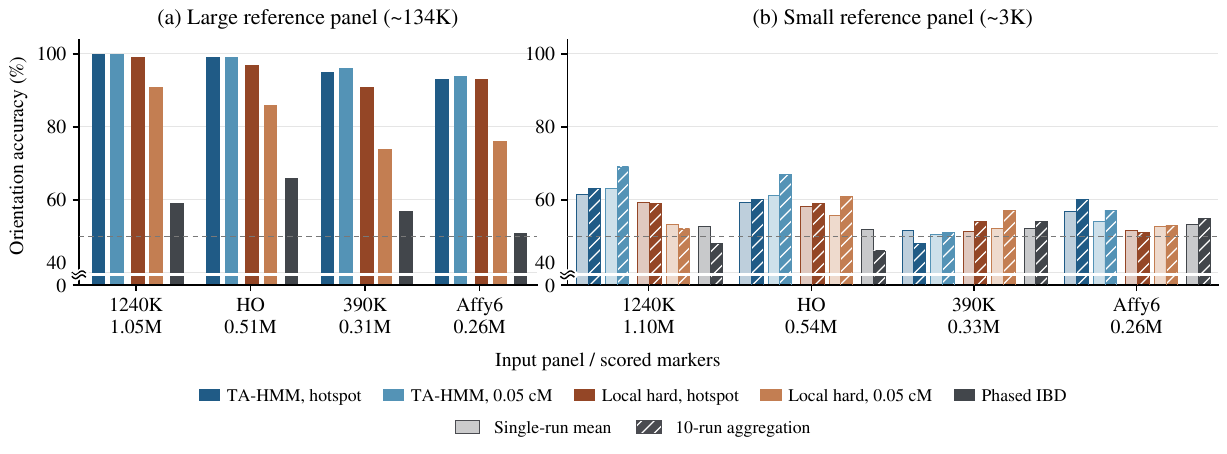}
\caption{Orientation accuracy by input marker panel. Panel (a) shows accuracy after one large-reference run. In (b), light bars show mean single-run accuracy and hatched bars show accuracy after averaging ten signed scores. Section~\ref{app:density-results} compares other partitions and scored marker sets. HO, Human Origins; Affy6, Affymetrix 6.0.}
\label{fig:nygc-density}
\figurealttext{TA-HMM exceeds phased IBD on all four panels in the large-reference setting. In the small-reference setting, averaging improves TA-HMM accuracy except with hotspot blocks on 390K.}
\end{figure}

%% Orientation accuracy on reduced marker panels %%
In the large-reference setting, TA-HMM maintained at least $93\%$ accuracy on each panel as the number of scored markers fell from about 1.05 million to 0.26 million (Fig.~\ref{fig:nygc-density}(a)). TA-HMM exceeded phased IBD by $33$--$45$ percentage points across the four panels and four partitions (Table~\ref{tab:partitions-topmed}). The local hard score was close to TA-HMM with the hotspot partition but less accurate with 0.05 cM blocks. In the small-reference setting, after score averaging, TA-HMM outperformed phased IBD across all four partitions on Human Origins and Affymetrix 6.0. Both methods remained near $50\%$ on 390K.

%% Why aggregation gains can vary across panels %%
Averaging scores improved TA-HMM accuracy in 15 of the 16 combinations of input marker panel and block partition (Section~\ref{app:density-results}). For phased IBD, averaging instead reduced accuracy on 1240K and Human Origins and had little effect on the other panels. The gains for TA-HMM are consistent with Corollary~\ref{cor:aggregation}, which gives an error bound that decreases exponentially with the number of runs under its stated conditions.

%% Endpoint brackets for the observed orientations %%
The endpoint bracket provides a certificate of sign stability along the bridge between the two candidate directions (Section~\ref{sec:boundary-contributions}). When the bracket excludes zero, the expected weighted switch contrast has the same strict sign throughout the bridge (Section~\ref{app:bridge-bracket}). With the hotspot partition, the large-reference bracket excluded zero for 99 of 100 pairs on 1240K and 79 on Affymetrix 6.0. All such pairs were correctly oriented. On 1240K in the small-reference setting, the averaged bracket (Section~\ref{app:aggregation-results}) excluded zero for 19 pairs, of which 12 were correctly oriented. The bracket can help identify orientations supported throughout the bridge. Improved phasing or alternative uncertainty measures could broaden coverage.

%% Child phase consistency and orientation accuracy %%
To examine how phase consistency in the child relates to orientation accuracy, we compute a Mendelian-informed switch-error rate on the scored markers (Section~\ref{app:child-switch-error}). Reduced marker panels increased this rate in both settings, alongside generally lower orientation accuracy, consistent with the simulation results in Fig.~\ref{fig:finiteres}(a)--(c). From the 1240K input to Affymetrix 6.0, the rate rose from $0.27\%$ to $1.49\%$ and from $1.86\%$ to $7.32\%$ in the large- and small-reference settings, respectively. The Mendelian-informed rate assesses phase consistency in the child, whereas orientation depends on phasing errors in both the parent and the child, including their relative frequencies. The additional simulations illustrate this distinction (Section~\ref{app:asymmetric-switch-errors}).

\section{Discussion}\label{sec:discussion}

%% Orientation evidence from ambiguous matches %%
TA-HMM incorporates orientation evidence from ambiguous local haplotype matches while retaining the boundary weights of the blockwise true-haplotype score. Even true haplotypes can support several sharing paths. In simulations without switch errors, marginalization increased the mean score relative to the true-haplotype score under all four partitions (Table~\ref{tab:sim-margin}).

%% Effects of model choices on the sign-recovery margin %%
The exact boundary representation and score decomposition show how model choices enter the remaining margin in Theorem~\ref{thm:sign-guarantee} across the admissible class of TA-HMMs. Specifically, the block partition determines the resolution of the true-haplotype score, the transition probabilities determine the boundary weights, and the state potentials affect both path localization and sensitivity to within-block discrepancies. Further state potentials and transition models can therefore be developed and analysed within the same framework.

%% Interpreting empirical comparisons and repeated phasing %%
Empirical performance depends strongly on the phasing setting as well as the scoring rule. In the 1000 Genomes analysis, using the same phased haplotypes allows direct comparison within each setting. The settings differ in phasing software, reference panel and scored markers. Practical gains from repeated phasing likewise depend on whether the phasing procedure yields favourable expected scores. Future empirical work could study missing genotype calls and reference-panel mismatch.

%% Bridge-sign stability and orientation certification %%
The small-reference results illustrate a limitation of the endpoint bracket: a stable sign is not necessarily a correct one. The endpoint bracket excluding zero certifies bridge-sign stability, but does not quantify the probability of selecting the wrong parent (Section~\ref{app:bridge-bracket}). The probability of incorrect orientation depends on the distribution of phased haplotypes induced by the phasing method and reference panel. Characterizing this distribution and combining it with the TA-HMM score could yield decision thresholds that leave insufficiently supported pairs unoriented.

%% Extensions to joint inference and directed genealogies %%
Several promising methodological extensions warrant further study. First, joint phasing–orientation inference could propagate genotype and phasing uncertainty to orientation decisions and use orientation evidence to inform haplotype posteriors. Second, combining orientation scores for known parent--child pairs subject to generational ordering, acyclicity and Mendelian constraints could help transform undirected kinship graphs into directed genealogies. Information from connected pairs could then orient pairs with weak or conflicting evidence in partially observed pedigrees, including those with missing relatives. This extension is particularly relevant to ancient cemeteries and other small sampled communities, where undirected kinship graphs are increasingly recoverable but their generational direction remains uncertain \citep{MittnikEtAl:2019,RivollatEtAl:2023,RingbauerEtAl:2024}.

\fi

\ifSubmissionMain
  \section*{Supplementary material}
  The Supplementary Material gives proofs, implementation details and further results.
\else
\appendix
\ifSubmissionSupplement\else
\section*{Supplementary material}
\fi
\renewcommand{\thesection}{S\arabic{section}}
\numberwithin{equation}{section}
% Separate supplementary numbering while retaining the combined draft PDF.
\makeatletter
\@for\suppcounter:=table,figure,theorem,lemma,proposition,corollary,definition,assumption,remark,algocf\do{%
  \setcounter{\suppcounter}{0}%
  \expandafter\edef\csname the\suppcounter\endcsname{%
    S\noexpand\arabic{\suppcounter}}%
}
\makeatother

\section{Properties of the orientation scores}\label{app:ta-hmm-auxiliary}

\subsection{Chromosomewise pooling and label invariance}\label{app:chromosomewise-extension}

%% Pooling blocks within chromosomes %%
For an analysis of several chromosomes, index the blocks globally in chromosome order and take the block and boundary sets to be disjoint unions of their chromosome-level counterparts. The pooled boundary set contains no boundary across a chromosome break.

%% True-haplotype score under global relabelling %%
Haplotype labels may be chosen independently on each chromosome. Exchanging the two true-haplotype labels of either individual throughout a chromosome preserves the resolved blocks and coordinate-switch indicators, and hence the true-haplotype score.

%% TA-HMM likelihood ratio under global relabelling %%
The TA-HMM score is also invariant under chromosome-wide haplotype label exchanges for any admissible parametrization. To verify this, fix an admissible $\vartheta$. Let $A'$ and $z'$ be obtained from $A$ and $z$ by the same row and column label exchanges, applied consistently throughout each chromosome. The exchanges may differ between chromosomes. The state-potential and initial factors are unchanged by Definition~\ref{def:admissible}(i) and (ii), respectively. Each transition factor is unchanged because the same label exchanges at its two endpoints preserve the coordinate-switch indicators. Thus the path weights in \eqref{eq:path-score} satisfy
\[
f_{d,\vartheta}(A',z')=f_{d,\vartheta}(A,z),
\qquad d\in\{X,Y\}.
\]
The map $z\mapsto z'$ is a bijection of the path space, so
\[
\sum_{z'}f_{d,\vartheta}(A',z')
=\sum_zf_{d,\vartheta}(A,z),
\qquad d\in\{X,Y\}.
\]
Taking the log ratio of the two path sums gives $\Lambda_{T,\vartheta}(A')=\Lambda_{T,\vartheta}(A)$.

\subsection{Probability mass functions for admissible parametrizations}\label{app:emission-completion}

%% Constructing emission distributions from admissible potentials %%
Every admissible parametrization admits probability mass functions under which the TA-HMM score is the orientation log-likelihood ratio. We construct such functions for a fixed admissible $\vartheta=(E,q,\mu)$. For block $t$, let $\mathfrak M_t$ be the finite set of match matrices of the form \eqref{eq:match-matrix}, and define
\[
g_t(A_t\mid z)
=
\frac{\exp\bigl(E_t^{A_t}(z)\bigr)}
{\sum_{B\in\mathfrak M_t}\exp\bigl(E_t^B(z)\bigr)}.
\]
This is a positive probability mass function over $A_t$ for each $z$. By Definition~\ref{def:admissible}(i), its denominator is independent of $z$: row and column label exchanges map any cell to any other and permute $\mathfrak M_t$.

%% Cancellation of the emission normalization %%
The induced state potential yields the same TA-HMM score as $E$. Indeed, the denominator cancels when $g_t(A_t\mid z)$ is normalized over states:
\[
\frac{g_t(A_t\mid z)}
{\sum_{z'}g_t(A_t\mid z')}
=
\frac{\exp\bigl(E_t^{A_t}(z)\bigr)}
{\sum_{z'}\exp\bigl(E_t^{A_t}(z')\bigr)}.
\]
Thus $g_t$ induces $E_t^{A_t}(z)-\log\sum_{z'}\exp\bigl(E_t^{A_t}(z')\bigr)$. By transposition equivariance, the sum over states is the same at $A_t$ and $A_t^\top$. Normalizing the state potentials therefore divides both normalizers in the TA-HMM score by the same factor $\prod_t\sum_{z'}\exp\bigl(E_t^{A_t}(z')\bigr)$, leaving the score unchanged. The proposed state potential $\widehat E$ satisfies $\sum_z\exp(\widehat E_t^{A_t}(z))=1$, so $g_t$ induces not only the same score but also $\widehat E$ itself.

%% Emissions and the conditional distribution of the phasing output %%
This construction does not assume that the resulting TA-HMM describes the conditional distribution of the phasing output. The TA-HMM score is evaluated directly from $E$, $q$ and $\mu$, without constructing $g_t$.

\subsection{Endpoint bridge bracket}\label{app:bridge-bracket}

%% Bounds from the bridge endpoints %%
The endpoint bridge bracket can certify sign stability throughout the bridge from expectations under $\Pi_0^A$ and $\Pi_1^A$. For an admissible parametrization $\vartheta$ and a pooled match-matrix sequence $A$, let
\[
m_{s,\vartheta}(A)
=
\sum_{t\in\mathcal G}w_{t,q}\,
\E_{\Pi_s^A}\bigl[C_t(Z)\mid A\bigr]
\]
be the expectation of the weighted coordinate-switch contrast under $\Pi_s^A$. Differentiating $\log\mathcal Z_{s,\vartheta}(A)$ with respect to $s$ gives
\[
\frac{\mathrm d}{\mathrm ds}\log\mathcal Z_{s,\vartheta}(A)
=m_{s,\vartheta}(A),
\qquad
\frac{\mathrm d}{\mathrm ds}m_{s,\vartheta}(A)
=\operatorname{var}_{\Pi_s^A}\!\left(
\log\frac{f_{X,\vartheta}(A,Z)}{f_{Y,\vartheta}(A,Z)}\,\middle|\,A
\right)\ge0.
\]
Thus $m_{s,\vartheta}(A)$ is nondecreasing in $s$, and
\[
m_{0,\vartheta}(A)
\le
\int_0^1m_{s,\vartheta}(A)\,\mathrm{d}s
=
\Lambda_{T,\vartheta}(A)
\le m_{1,\vartheta}(A).
\]
We call the interval $[m_{0,\vartheta}(A),m_{1,\vartheta}(A)]$ the endpoint bridge bracket. If $m_{0,\vartheta}(A)>0$ or $m_{1,\vartheta}(A)<0$, then $m_{s,\vartheta}(A)$ has the same strict sign throughout $s\in[0,1]$, and the TA-HMM score has that sign. This certifies sign stability along the bridge, but does not establish whether that sign agrees with the true-haplotype sign.

%% Bracket width and divergence between path distributions %%
The gaps between the TA-HMM score and the bracket endpoints are given exactly by
\[
\begin{aligned}
m_{1,\vartheta}(A)-\Lambda_{T,\vartheta}(A)
=\operatorname{KL}(\Pi_1^A\Vert\Pi_0^A),\qquad
\Lambda_{T,\vartheta}(A)-m_{0,\vartheta}(A)
=\operatorname{KL}(\Pi_0^A\Vert\Pi_1^A).
\end{aligned}
\]
Thus the bracket width is Jeffreys divergence.

%% Computing chromosome-level and genome-wide brackets %%
We compute the bracket endpoints by forward--backward recursion under each candidate direction, using the posterior probabilities of adjacent state pairs. For each pair, we sum these endpoints across chromosomes to bound the genome-wide score.

\section{Proofs of the main results}\label{app:proofs}

\subsection{Orientation identification and boundary representation}\label{app:identification-proofs}

\begin{proof}[of Proposition~\ref{prop:pathwise-alignment}]
%% Weighted counts on resolved boundaries %%
In the defining sum $\Lambda_{T,\mathcal G}^\circ(w)=\sum_{t\in\mathcal G^\circ}w_tC_t^\circ$, the contrast $C_t^\circ$ is zero when both switch indicators agree, one on $\mathcal I_U^\circ$ and minus one on $\mathcal I_V^\circ$. Partitioning the sum accordingly gives
\[
\Lambda_{T,\mathcal G}^\circ(w)
=
\sum_{t\in\mathcal I_U^\circ}w_t
-
\sum_{t\in\mathcal I_V^\circ}w_t.
\]
For $D_0=\XY$, the score therefore identifies the orientation if and only if $\sum_{t\in\mathcal I_U^\circ}w_t>\sum_{t\in\mathcal I_V^\circ}w_t$.
\end{proof}

\begin{proof}[of Theorem~\ref{thm:boundary-representation}]
%% Reindexing paths under transposition %%
On each chromosome, $z^{(c)}\mapsto(z^{(c)})^\top$ is a bijection of the path space. Reindexing the transposed chain normalizer under this map exchanges the two coordinate kernels while leaving the initial and state-potential factors unchanged, because $\mu(z^\top)=\mu(z)$ and $E_t^{A_t^\top}(z^\top)=E_t^{A_t}(z)$. Together with chromosomewise factorization, this gives
\[
\begin{aligned}
\sum_z f_{X,\vartheta}(A,z)
=\prod_c\mathcal Z_{\vartheta}(A^{(c)}_{1:T_c}), \qquad
\sum_z f_{Y,\vartheta}(A,z)
=\prod_c\mathcal Z_{\vartheta}\bigl((A^{(c)}_{1:T_c})^{\top}\bigr).
\end{aligned}
\]

%% Transition probabilities along the bridge %%
The transition kernel defined in \eqref{eq:transition-factorization} satisfies
\[
\begin{aligned}
\log Q_{t,q}(z_{t+1}\mid z_t)
=S_t^U(z)\logit q_U(t)+S_t^V(z)\logit q_V(t)+\log\bigl((1-q_U(t))(1-q_V(t))\bigr).
\end{aligned}
\]
Geometrically weighting the two directional transition factors therefore gives, after normalization, a coordinate-factorized transition whose first- and second-coordinate logits are
\[
s\logit q_U(t)+(1-s)\logit q_V(t),
\qquad
s\logit q_V(t)+(1-s)\logit q_U(t),
\]
respectively. The transition normalizing factors depend only on $t$ and $s$, so they cancel when the bridge path distribution is normalized. Thus $\Pi_s^A$ is the smoothing distribution with these transitions and the original initial and state-potential factors.

%% Integrating the expected path log ratio %%
Set $\ell_A(z)=\log f_{X,\vartheta}(A,z) -\log f_{Y,\vartheta}(A,z)$. The initial and state-potential factors in \eqref{eq:path-score} cancel, as does the common term $\log\bigl((1-q_U(t))(1-q_V(t))\bigr)$ at each boundary. Hence
\begin{equation}\label{eq:path-log-ratio}
\begin{aligned}
\ell_A(z)
&=\sum_{t\in\mathcal G}
  \log\frac{Q_{t,q}(z_{t+1}\mid z_t)}
  {Q_{t,q}(z_{t+1}^{\top}\mid z_t^{\top})}\\
&=\sum_{t\in\mathcal G}\Bigl[
  S_t^U(z)\bigl(\logit q_U(t)-\logit q_V(t)\bigr)
  +S_t^V(z)\bigl(\logit q_V(t)-\logit q_U(t)\bigr)
  \Bigr]\\
&=\sum_{t\in\mathcal G}w_{t,q}
  \bigl(S_t^U(z)-S_t^V(z)\bigr)
 =\sum_{t\in\mathcal G}w_{t,q}C_t(z).
\end{aligned}
\end{equation}
By \eqref{eq:bridge-family}, $\log \mathcal Z_{s,\vartheta}(A)=\log\sum_zf_{Y,\vartheta}(A,z)e^{s\ell_A(z)}$, so $s\mapsto\log \mathcal Z_{s,\vartheta}(A)$ is the cumulant generating function of $\ell_A$ under $\Pi_0^A$ up to the additive constant $\log \mathcal Z_{0,\vartheta}(A)$. It is therefore differentiable on $[0,1]$ with
\[
\frac{\mathrm{d}}{\mathrm{d}s}\log \mathcal Z_{s,\vartheta}(A)=\E_{\Pi_s^A}\bigl[\ell_A(Z)\mid A\bigr]=\sum_{t\in\mathcal G}w_{t,q}\E_{\Pi_s^A}\bigl[C_t(Z)\mid A\bigr]=m_{s,\vartheta}(A),
\]
using \eqref{eq:path-log-ratio} and the definition of $m_{s,\vartheta}(A)$ in Section~\ref{app:bridge-bracket}. This derivative identity is the path-sampling identity of \citet{GelmanMeng:1998}. Since $\log \mathcal Z_{1,\vartheta}(A)-\log \mathcal Z_{0,\vartheta}(A)=\Lambda_{T,\vartheta}(A)$, the fundamental theorem of calculus gives
\[
\Lambda_{T,\vartheta}(A)=\int_0^1m_{s,\vartheta}(A)\,\mathrm{d}s=\sum_{t\in\mathcal G}w_{t,q}\int_0^1\E_{\Pi_s^A}\bigl[C_t(Z)\mid A\bigr]\,\mathrm{d}s=\sum_{t\in\mathcal G}w_{t,q}\bar\delta_t(A),
\]
which is \eqref{eq:exact-representation}. The interchange of the finite sum and the integral is immediate.

%% Self-duality of the bridge distribution %%
For self-duality, transposing every block match matrix exchanges the roles of the two axes, so $f_{X,\vartheta}(A^\top,z^\top)=f_{Y,\vartheta}(A,z)$ and $f_{Y,\vartheta}(A^\top,z^\top)=f_{X,\vartheta}(A,z)$. The state-potential and initial factors match by Definition~\ref{def:admissible}(i) and (ii), and the transition factors match because $z\mapsto z^\top$ interchanges the two coordinate axes. Consequently
\[
f_{X,\vartheta}(A^\top,z^\top)^sf_{Y,\vartheta}(A^\top,z^\top)^{1-s}=f_{X,\vartheta}(A,z)^{1-s}f_{Y,\vartheta}(A,z)^{s},
\]
so $\mathcal Z_{s,\vartheta}(A^\top)=\mathcal Z_{1-s,\vartheta}(A)$ and $\Pi_s^{A^\top}(z^\top\mid A^\top)=\Pi_{1-s}^{A}(z\mid A)$.

%% Sign reversal of boundary contrasts %%
The contrast is antisymmetric, $C_t(z^\top)=-C_t(z)$, since exchanging the coordinates exchanges its two switch indicators. Therefore
\[
\E_{\Pi_s^{A^\top}}\bigl[C_t(Z)\mid A^\top\bigr]
=
-\E_{\Pi_{1-s}^{A}}\bigl[C_t(Z)\mid A\bigr],
\]
and hence
\[
\begin{aligned}
\bar\delta_t(A^\top)
&=\int_0^1
  \E_{\Pi_s^{A^\top}}\bigl[C_t(Z)\mid A^\top\bigr]\,\mathrm{d}s
=-\int_0^1
  \E_{\Pi_{1-s}^{A}}\bigl[C_t(Z)\mid A\bigr]\,\mathrm{d}s\\
&=-\int_0^1
  \E_{\Pi_s^{A}}\bigl[C_t(Z)\mid A\bigr]\,\mathrm{d}s
=-\bar\delta_t(A).
\end{aligned}
\]
Using \eqref{eq:exact-representation}, we obtain
\[
\begin{aligned}
\Lambda_{T,\vartheta}(A^\top)
=\sum_{t\in\mathcal G}w_{t,q}\bar\delta_t(A^\top)
=-\sum_{t\in\mathcal G}w_{t,q}\bar\delta_t(A)
=-\Lambda_{T,\vartheta}(A).
\end{aligned}
\tag*{\QEDlogo}
\]
\NoEndMark
\end{proof}

\subsection{Sign recovery and aggregation}\label{app:sign-recovery-proofs}

\begin{proof}[of Theorem~\ref{thm:sign-guarantee}]
%% Lower-tail bound for the remaining margin %%
The stability and localization bounds apply to each realised admissible parametrization, including when $E$ depends on the phasing output. Lemma~\ref{lem:chain-score-stability} and \eqref{eq:localization-observable} therefore give, almost surely,
\[
\mathcal P_T^{\mathrm{wb}}\ge-H_T^{\mathrm{wb}},
\qquad
\widetilde{\mathcal S}_T\ge-R_T(\widetilde M).
\]
Let $x=m_T>0$. The score decomposition and the joint-margin assumption give, almost surely on $\mathcal E$,
\[
\begin{aligned}
\Lambda_{T,\vartheta}(M)
\ge\Lambda_{T,\mathcal G}^\circ(w_q)+A_T^{\mathrm{sw}}
-H_T^{\mathrm{wb}}-R_T(\widetilde M)+\mathcal M_T^{\mathrm{sw}}
\ge x+\mathcal M_T^{\mathrm{sw}}.
\end{aligned}
\]
Since $V_T\le V_T^{\max}$ on $\mathcal E$, up to a null set,
\[
\{\Lambda_{T,\vartheta}(M)\le0\}\cap\mathcal E
\subseteq\{\mathcal M_T^{\mathrm{sw}}\le-x,\ V_T\le V_T^{\max}\}.
\]
Splitting according to $\mathcal E$ and its complement yields
\[
\begin{aligned}
\mathbb P\bigl(\Lambda_{T,\vartheta}(M)\le0\bigr)
&\le\mathbb P(\mathcal E^c)
+\mathbb P(\mathcal M_T^{\mathrm{sw}}\le-x,\ V_T\le V_T^{\max})\\
&\le\mathbb P(\mathcal E^c)
+\exp\!\left(
-\frac{x^2}{2\min\!\left\{V_T^{\max}+c_wx/3,\ \sum_{t\in\mathcal G^\circ}w_{t,q}^2\right\}}
\right).
\end{aligned}
\]
The last inequality follows from \eqref{eq:hard-proxy-concentration} with $\mathcal M_T^{\mathrm{sw}}=\mathcal P_T^{\mathrm{sw}}-A_T^{\mathrm{sw}}$ and $v=V_T^{\max}$. This inequality is applied under the original law $\mathbb P$, not conditionally on $\mathcal E$, so no independence between $\mathcal E$ and the martingale is required.
\end{proof}

\begin{proof}[of Proposition~\ref{prop:positive-mean-score}]
%% Expected contrast at a resolved boundary %%
Fix a resolved boundary $t\in\mathcal G^\circ$. The bit identity $a\oplus b=a+(1-2a)b$ and $\E_{\mathbb P}[\psi_t^i]=\pi_t^i$ give
\[
\E_{\mathbb P}[C_t^{\Phi}]
=\bigl(S_t^{U,\circ}-S_t^{V,\circ}\bigr)+\bigl(1-2S_t^{U,\circ}\bigr)\pi_t^X-\bigl(1-2S_t^{V,\circ}\bigr)\pi_t^Y .
\]
No independence between projected label changes is required.

%% Expected hard proxy score by boundary class %%
Evaluating this identity on the four boundary classes in \eqref{eq:boundary-classes} and summing with the weights in \eqref{eq:proxy-score} gives
\begin{align*}
\E_{\mathbb P}[\Lambda_{T,\mathcal G}^{\Phi}]
&=\sum_{t\in\mathcal I_U^\circ}w_{t,q}\bigl(1-\pi_t^X-\pi_t^Y\bigr)
-\sum_{t\in\mathcal I_V^\circ}w_{t,q}\bigl(1-\pi_t^X-\pi_t^Y\bigr)\\
&\quad+\sum_{t\in\mathcal I_\emptyset^\circ}w_{t,q}\bigl(\pi_t^X-\pi_t^Y\bigr)
-\sum_{t\in\mathcal I_{UV}^\circ}w_{t,q}\bigl(\pi_t^X-\pi_t^Y\bigr).
\end{align*}
The four classes partition $\mathcal G^\circ$, and boundaries outside $\mathcal G^\circ$ contribute zero. Substituting $r_t=\pi_t^X+\pi_t^Y$ and the definition of $B_T^{\mathrm{imb}}$ gives
\[
\begin{aligned}
\E_{\mathbb P}[\Lambda_{T,\mathcal G}^{\Phi}]
  =\sum_{t\in\mathcal I_U^\circ}w_{t,q}(1-r_t)
  -\sum_{t\in\mathcal I_V^\circ}w_{t,q}(1-r_t)
  +B_T^{\mathrm{imb}}
  =\sum_{t\in\mathcal G^\circ}w_{t,q}(1-r_t)C_t^\circ+B_T^{\mathrm{imb}}.
\end{aligned}
\]
If $r_t=r$ on $\mathcal I_U^\circ\cup\mathcal I_V^\circ$, factoring out $1-r$ and using \eqref{eq:true-haplotype-llr} gives $\E_{\mathbb P}[\Lambda_{T,\mathcal G}^{\Phi}]=(1-r)\Lambda_{T,\mathcal G}^\circ(w_q)+B_T^{\mathrm{imb}}$. When $B_T^{\mathrm{imb}}=0$ and $r<1$, this preserves the true-haplotype sign.

%% Lower bound on the expected TA-HMM score %%
The score decomposition gives
\[
\Lambda_{T,\vartheta}(M)
=\Lambda_{T,\mathcal G}^{\Phi}
+\mathcal P_T^{\mathrm{wb}}
+\widetilde{\mathcal S}_T.
\]
Using $\mathcal P_T^{\mathrm{wb}}\ge-|\mathcal P_T^{\mathrm{wb}}|$ and $\widetilde{\mathcal S}_T\ge-R_T(\widetilde M)$ from \eqref{eq:localization-observable}, we obtain
\[
\E_{\mathbb P}\bigl[\Lambda_{T,\vartheta}(M)\bigr]
\ge
\sum_{t\in\mathcal G^\circ}w_{t,q}(1-r_t)C_t^\circ
+B_T^{\mathrm{imb}}
-\E_{\mathbb P}\bigl[|\mathcal P_T^{\mathrm{wb}}|\bigr]
-\E_{\mathbb P}\bigl[R_T(\widetilde M)\bigr],
\]
which proves \eqref{eq:positive-mean-condition} and its positivity conclusion.

\end{proof}

\begin{proof}[of Corollary~\ref{cor:aggregation}]
%% Concentration of independent bounded scores %%
Each score is a measurable function of its own phasing output, so independence of the runs implies independence of the scores. The common conditional distribution of the phasing output and the same state-potential construction with fixed $q$ give the scores a common distribution. Theorem~\ref{thm:boundary-representation} and $\bar\delta_t(A)\in[-1,1]$ give $|\Lambda_T^{(k)}|\le W_T$ for every run, where $W_T=\sum_{t\in\mathcal G}|w_{t,q}|$ is common to the runs because their parametrizations share $q$. Thus the scores have finite variance and satisfy
\[
\left|\Lambda_T^{(k)}
-\E_{\mathbb P}[\Lambda_T^{(k)}]\right|\le2W_T.
\]
Since the scores have the same positive expectation,
\[
\begin{aligned}
\mathbb P(\Lambda^{\rm mean}_{T,K}\le0)
&=\mathbb P\left(
\sum_{k=1}^K
\bigl(\Lambda_T^{(k)}-\E_{\mathbb P}[\Lambda_T^{(k)}]\bigr)
\le-K\E_{\mathbb P}[\Lambda_T^{(1)}]
\right).
\end{aligned}
\]
The centred scores are independent, and their variances sum to $K\operatorname{var}_{\mathbb P}(\Lambda_T^{(1)})$. Bernstein's inequality therefore gives
\[
\mathbb P(\Lambda^{\rm mean}_{T,K}\le0)
\le
\exp\!\left[
-\frac{K\bigl(\E_{\mathbb P}[\Lambda_T^{(1)}]\bigr)^2}
{2\bigl(\operatorname{var}_{\mathbb P}(\Lambda_T^{(1)})
+2W_T\E_{\mathbb P}[\Lambda_T^{(1)}]/3\bigr)}
\right].
\]
Since each score lies in $[-W_T,W_T]$, Hoeffding's inequality \citep{Hoeffding:1963} also gives
\[
\begin{aligned}
\mathbb P(\Lambda^{\rm mean}_{T,K}\le0)
\le
\exp\!\left[
-\frac{2\bigl(K\E_{\mathbb P}[\Lambda_T^{(1)}]\bigr)^2}
{K(2W_T)^2}
\right]
=
\exp\!\left[
-\frac{K\bigl(\E_{\mathbb P}[\Lambda_T^{(1)}]\bigr)^2}
{2W_T^2}
\right].
\end{aligned}
\]
Taking the smaller of these two bounds gives the stated result. For a fixed single-run distribution with positive expectation, both bounds decrease exponentially in $K$.
\end{proof}

\section{Supporting results for sign recovery}\label{app:event-verification}

%% Bounds for the three score components %%
This section develops the blockwise projection and derives three types of bounds used in Theorem~\ref{thm:sign-guarantee}: drift and variation bounds for projected label changes, a score bound for within-block perturbation, and a bound on the path-marginalization term.

\subsection{Blockwise projection}\label{app:blockwise-projection}

%% Choosing blockwise haplotype labels %%
The blockwise projection minimizes allele mismatches between the phased and relabelled true haplotypes within each block. For $i\in\{X,Y\}$, write $(\widehat i,i)=(\widehat X,X)$ or $(\widehat Y,Y)$ as appropriate, and let $a\oplus0=a$ and $a\oplus1$ be the other haplotype label. For each block define
\[
D_t^i(\varphi)
=
\sum_{\ell\in\mathcal J_t}\sum_{a=1}^2
\1\{\widehat i_\ell^{(a)}\ne i_\ell^{(a\oplus\varphi)}\},
\qquad
\Phi_t^i\in\arg\min_{\varphi\in\{0,1\}}D_t^i(\varphi).
\]
Ties are resolved by any fixed deterministic rule. In the simulations, ties are resolved by retaining the original haplotype labels.

%% Projected switches between proxy dominant cells %%
Each proxy matrix is a row--column permutation of the true match matrix, so its resolved blocks are exactly $\mathcal B^\circ$. On a resolved block, its dominant cell is $(U_t^\circ\oplus\Phi_t^X,V_t^\circ\oplus\Phi_t^Y)$. Across a resolved boundary $t\in\mathcal G^\circ$, the true-haplotype coordinate-switch indicators are
\[
S_t^{U,\circ}=\1\{U_{t+1}^\circ\ne U_t^\circ\},
\qquad
S_t^{V,\circ}=\1\{V_{t+1}^\circ\ne V_t^\circ\}.
\]
For binary indicators, $\oplus$ denotes addition modulo two. With $\psi_t^i=\Phi_{t+1}^i\oplus\Phi_t^i$, the corresponding proxy indicators are $S_t^{U,\circ}\oplus\psi_t^X$ and $S_t^{V,\circ}\oplus\psi_t^Y$, giving the contrast, taken as zero outside $\mathcal G^\circ$,
\[
C_t^\Phi=(S_t^{U,\circ}\oplus\psi_t^X)-(S_t^{V,\circ}\oplus\psi_t^Y),
\qquad t\in\mathcal G^\circ.
\]

%% Decomposition under chromosome-wide relabelling %%
For a fixed admissible parametrization, chromosome-wide haplotype label exchanges preserve the individual terms in \eqref{eq:score-decomposition} whenever the projection minimizers are unique. Such an exchange interchanges $D_t^i(0)$ and $D_t^i(1)$, so every $\Phi_t^i$ changes to $1-\Phi_t^i$ while $\psi_t^i$ remains unchanged. For the true haplotypes, the change in $\Phi_t^i$ compensates for the relabelling, leaving $\widetilde M$ unchanged. For the phased haplotypes, it applies the same row or column permutation to $M$ and $\widetilde M$, under which the TA-HMM scores are unchanged by Section~\ref{app:chromosomewise-extension}. In both cases, the proxy boundary contrasts and all terms in \eqref{eq:score-decomposition} are unchanged.

%% Effect of ties in the projection %%
At projection ties, $\widetilde M$ and the individual terms in \eqref{eq:score-decomposition} may depend on the selection rule, but their sum remains the observed TA-HMM score. The sign-recovery results apply to any fixed deterministic selection rule, with their conditions evaluated for that rule.

\subsection{Projected-label-change drift and variation}\label{app:projected-switch-filtration}

%% Filtration for successive boundary contrasts %%
We derive a concentration bound and bounds on the drift and variation of projected label changes used in Theorem~\ref{thm:sign-guarantee}. Work on the probability space $(\Omega,\mathscr A,\mathbb P)$ for the phasing output described in Section~\ref{sec:conditional-phasing-law}. Put $N=|\mathcal G|$ and list the pooled boundaries as $\tau_1,\ldots,\tau_N$ in chromosome and genomic order. Let
\[
\mathscr F_0=\{\emptyset,\Omega\},
\qquad
\mathscr F_j=\sigma\bigl\{(\psi_{\tau_k}^X,\psi_{\tau_k}^Y):1\le k\le j\bigr\},
\qquad j=1,\ldots,N.
\]
For $t=\tau_j$, write $\mathscr F_{t-}=\mathscr F_{j-1}$ and define
\[
\phi_t^i=\mathbb P(\psi_t^i=1\mid\mathscr F_{t-}),
\qquad i\in\{X,Y\}.
\]
The marginal probability $\pi_t^i=\mathbb P(\psi_t^i=1)$ satisfies $\pi_t^i=\E_{\mathbb P}[\phi_t^i]$. This single filtration orders the pooled analysis without asserting independence across boundaries, individuals or chromosomes.

%% Drift and martingale terms in the projected score %%
To decompose the projected-label-change term into predictable drift and a martingale, define
\begin{align}
\mathcal M_n
&=
\sum_{j=1}^nw_{\tau_j,q}
\left(C_{\tau_j}^\Phi-\E_{\mathbb P}
\bigl[C_{\tau_j}^\Phi\mid\mathscr F_{j-1}\bigr]\right),
\qquad \mathcal M_0=0,
\label{eq:martingale}\\
A_T^{\mathrm{sw}}
&=
\sum_{j=1}^Nw_{\tau_j,q}
\left(\E_{\mathbb P}
\bigl[C_{\tau_j}^\Phi\mid\mathscr F_{j-1}\bigr]-C_{\tau_j}^\circ\right).
\notag
\end{align}
The projected-label-change term has the following Doob decomposition, with terminal martingale value $\mathcal M_T^{\mathrm{sw}}$ and terminal predictable quadratic variation $V_T$:
\begin{equation}\label{eq:doob}
\mathcal P_T^{\mathrm{sw}}=A_T^{\mathrm{sw}}+\mathcal M_T^{\mathrm{sw}},
\qquad
\mathcal M_T^{\mathrm{sw}}:=\mathcal M_N,
\qquad
V_T=\sum_{j=1}^N
\E_{\mathbb P}\bigl[(\mathcal M_j-\mathcal M_{j-1})^2\mid\mathscr F_{j-1}\bigr].
\end{equation}

\begin{lemma}[Concentration of the projected-label-change term]\label{lem:projected-switch-concentration}
With the filtration and contrasts defined above, let $w_{t,q}$ be fixed real boundary weights and put $c_w=2\max_{t\in\mathcal G^\circ}|w_{t,q}|$, taken as zero if $\mathcal G^\circ$ is empty. For every $x>0$ and $v\ge0$,
\begin{equation}\label{eq:hard-proxy-concentration}
\mathbb P\left(
\mathcal P_T^{\mathrm{sw}}\le A_T^{\mathrm{sw}}-x,
\quad V_T\le v
\right)
\le
\exp\!\left(
-\frac{x^2}{2\min\!\left\{v+c_wx/3,\ \sum_{t\in\mathcal G^\circ}w_{t,q}^2\right\}}
\right).
\end{equation}
The right-hand side is interpreted as zero if all weights on $\mathcal G^\circ$ vanish.
\end{lemma}

%% Interpretation of the concentration bound %%
Equation~\eqref{eq:hard-proxy-concentration} controls downward deviations of the hard proxy score from the true-haplotype score plus predictable drift on events where the variation is bounded.

\begin{proof}[of Lemma~\ref{lem:projected-switch-concentration}]
%% Bounded martingale increments %%
Each increment in \eqref{eq:martingale} is $\mathscr F_j$-measurable and has zero conditional mean given $\mathscr F_{j-1}$. Since $C_t^\Phi\in\{-1,0,1\}$ and $C_t^\Phi=0$ outside $\mathcal G^\circ$, the increments satisfy
\[
|\mathcal M_j-\mathcal M_{j-1}|\le2|w_{\tau_j,q}|\1\{\tau_j\in\mathcal G^\circ\}
\]
almost surely, so $(\mathcal M_n,\mathscr F_n)_{n=0}^N$ is an integrable martingale.

%% Variation-based bound for a downward deviation %%
Put $s_w^2=\sum_{t\in\mathcal G^\circ}w_{t,q}^2$. If $s_w^2=0$, all increments vanish and the event in \eqref{eq:hard-proxy-concentration} is empty. Suppose henceforth that $s_w^2>0$. Freedman's inequality \citep{Freedman:1975}, applied to $-\mathcal M_n$, gives, for every $x>0$ and $v\ge0$,
\[
\mathbb P(\mathcal M_T^{\mathrm{sw}}\le-x,\ V_T\le v)
\le\exp\left(-\frac{x^2}{2(v+c_wx/3)}\right).
\]

%% Conditional-range bound for the same martingale %%
We also bound the lower tail using the conditional ranges of the increments. Put $D_j=\mathcal M_j-\mathcal M_{j-1}$. Given $\mathscr F_{j-1}$, the centring term in $D_j$ is fixed and $C_{\tau_j}^{\Phi}\in[-1,1]$, with $C_{\tau_j}^{\Phi}=0$ outside $\mathcal G^\circ$. Thus $D_j$ has conditional mean zero and lies in an interval of length $2|w_{\tau_j,q}|\1\{\tau_j\in\mathcal G^\circ\}$. Hoeffding's lemma \citep{Hoeffding:1963} gives, for every $\lambda>0$,
\[
\E_{\mathbb P}\bigl[e^{-\lambda D_j}\mid\mathscr F_{j-1}\bigr]
\le\exp\left(\frac{\lambda^2 w_{\tau_j,q}^2}{2}\1\{\tau_j\in\mathcal G^\circ\}\right).
\]
Iterating conditional expectations yields $\E_{\mathbb P}[e^{-\lambda\mathcal M_T^{\mathrm{sw}}}]\le e^{\lambda^2s_w^2/2}$. Markov's inequality and minimization over $\lambda>0$ give
\[
\mathbb P(\mathcal M_T^{\mathrm{sw}}\le-x)
\le\inf_{\lambda>0}\exp(-\lambda x+\lambda^2s_w^2/2)
=\exp\left(-\frac{x^2}{2s_w^2}\right).
\]
This also bounds the event with $V_T\le v$. Taking the smaller of the two bounds and using \eqref{eq:doob} proves \eqref{eq:hard-proxy-concentration}.
\end{proof}

%% Contrast discrepancies and predictable variation %%
% For $t=\tau_j$, let $\chi_t$ be the conditional probability that the proxy and true-haplotype contrasts differ,
% \[
% \chi_t=\mathbb P(C_t^\Phi\ne C_t^\circ\mid\mathscr F_{t-}).
% \]
% Since $C_t^\circ$ is fixed under $\mathbb P$ and both contrasts take values in $\{-1,0,1\}$,
% \[
% \begin{aligned}
% \operatorname{var}_{\mathbb P}(C_t^\Phi\mid\mathscr F_{t-})
% &=\E_{\mathbb P}\bigl[(C_t^\Phi-C_t^\circ)^2\mid\mathscr F_{t-}\bigr]
% -\bigl(\E_{\mathbb P}[C_t^\Phi-C_t^\circ\mid\mathscr F_{t-}]\bigr)^2\\
% &=\E_{\mathbb P}\Bigl[
% \1\{C_t^\Phi\ne C_t^\circ\}
% +3\cdot\1\{C_t^\circ\ne0,\ C_t^\Phi=-C_t^\circ\}
% \Bigm|\mathscr F_{t-}\Bigr]
% -\bigl(\E_{\mathbb P}[C_t^\Phi\mid\mathscr F_{t-}]-C_t^\circ\bigr)^2\\
% &=\chi_t+3\cdot\1\{C_t^\circ\ne0\}
% \mathbb P(C_t^\Phi=-C_t^\circ\mid\mathscr F_{t-})
% -\bigl(\E_{\mathbb P}[C_t^\Phi\mid\mathscr F_{t-}]-C_t^\circ\bigr)^2.
% \end{aligned}
% \]
% Both contrasts vanish outside $\mathcal G^\circ$, so summing with weights $w_{t,q}^2$ gives
% \begin{equation*}
% \begin{aligned}
% V_T
% =\sum_{t\in\mathcal G^\circ}w_{t,q}^2\chi_t
% +3\sum_{t\in\mathcal I_U^\circ\cup\mathcal I_V^\circ}
% w_{t,q}^2\mathbb P(C_t^\Phi=-C_t^\circ\mid\mathscr F_{t-})
% -\sum_{t\in\mathcal G^\circ}w_{t,q}^2
% \left(\E_{\mathbb P}[C_t^\Phi\mid\mathscr F_{t-}]-C_t^\circ\right)^2.
% \end{aligned}
% Unnumbered display: eq:variation-identity
% \end{equation*}

The following lemma expresses the drift and variation bounds in terms of conditional projected-label-change probabilities.

\begin{lemma}[Projected-label-change drift and variation bounds]\label{lem:deterministic-rates}
%% Deterministic bounds from conditional label-change probabilities %%
Suppose $w_{t,q}\ge0$ for every $t\in\mathcal G^\circ$. Write $\phi_{t,+}=\phi_t^X+\phi_t^Y$ and $\Delta\phi_t=\phi_t^X-\phi_t^Y$. Suppose deterministic bounds satisfy
\[
\phi_{t,+}^{\min}\le\phi_{t,+}\le\phi_{t,+}^{\max},
\qquad
\Delta\phi_t^{\min}\le\Delta\phi_t\le\Delta\phi_t^{\max}
\]
almost surely for every $t\in\mathcal G^\circ$. Then $A_T^{\mathrm{sw}}\ge A_T^{\min}$ and $V_T\le V_T^{\max}$ almost surely, where
\[
\begin{aligned}
A_T^{\min}
=-\sum_{t\in\mathcal I_U^\circ}w_{t,q}\phi_{t,+}^{\max}
+\sum_{t\in\mathcal I_V^\circ}w_{t,q}\phi_{t,+}^{\min}
+\sum_{t\in\mathcal I_\emptyset^\circ}w_{t,q}\Delta\phi_t^{\min}
-\sum_{t\in\mathcal I_{UV}^\circ}w_{t,q}\Delta\phi_t^{\max}.
\end{aligned}
\]
The variation bound is
\[
\begin{aligned}
V_T^{\max}
={}&\sum_{t\in\mathcal I_\emptyset^\circ\cup\mathcal I_{UV}^\circ}
w_{t,q}^2\left[
\min\{1,\phi_{t,+}^{\max},2-\phi_{t,+}^{\min}\}
-\bigl(\max\{0,\Delta\phi_t^{\min},-\Delta\phi_t^{\max}\}\bigr)^2
\right]\\
&+\sum_{t\in\mathcal I_U^\circ\cup\mathcal I_V^\circ}
w_{t,q}^2\left[
1-\bigl(\max\{0,1-\phi_{t,+}^{\max},\phi_{t,+}^{\min}-1\}\bigr)^2
-\max\{0,\Delta\phi_t^{\min},-\Delta\phi_t^{\max}\}
\right].
\end{aligned}
\]
\end{lemma}

%% Frequency and imbalance of projected label changes %%
The sum $\phi_t^X+\phi_t^Y$ determines the drift on nonzero-contrast boundaries. The difference $\phi_t^X-\phi_t^Y$ determines the drift on resolved boundaries with zero contrast. Both also enter the variation bound, connecting the frequency and asymmetry of projected label changes to the sign-recovery bound. The proof is pointwise in these conditional probabilities, so the same conclusions hold almost surely on any event $\mathcal E$ where the assumed bounds hold, as required by Theorem~\ref{thm:sign-guarantee}.

\begin{proof}[of Lemma~\ref{lem:deterministic-rates}]
%% Drift contributions from the four boundary classes %%
Since $C_t^\Phi=C_t^\circ=0$ outside $\mathcal G^\circ$, it suffices to consider $t\in\mathcal G^\circ$ for both the drift and variation. For bits, $a\oplus b=a+(1-2a)b$, so
\[
\E_{\mathbb P}[C_t^\Phi\mid\mathscr F_{t-}]
=C_t^\circ+(1-2S_t^{U,\circ})\phi_t^X-(1-2S_t^{V,\circ})\phi_t^Y.
\]
On the four boundary classes, this gives
\[
\E_{\mathbb P}[C_t^\Phi\mid\mathscr F_{t-}]
=\begin{cases}
1-\phi_{t,+}, & t\in\mathcal I_U^\circ,\\
-(1-\phi_{t,+}), & t\in\mathcal I_V^\circ,\\
\Delta\phi_t, & t\in\mathcal I_\emptyset^\circ,\\
-\Delta\phi_t, & t\in\mathcal I_{UV}^\circ.
\end{cases}
\]
Applying the assumed bounds with $w_{t,q}\ge0$ yields
\[
\begin{aligned}
\Lambda_{T,\mathcal G}^\circ(w_q)+A_T^{\mathrm{sw}}
&=\sum_{t\in\mathcal G^\circ}w_{t,q}\E_{\mathbb P}[C_t^\Phi\mid\mathscr F_{t-}]\\
&\ge
\sum_{t\in\mathcal I_U^\circ}w_{t,q}(1-\phi_{t,+}^{\max})
-\sum_{t\in\mathcal I_V^\circ}w_{t,q}(1-\phi_{t,+}^{\min})
+
\sum_{t\in\mathcal I_\emptyset^\circ}w_{t,q}\Delta\phi_t^{\min}
-\sum_{t\in\mathcal I_{UV}^\circ}w_{t,q}\Delta\phi_t^{\max}\\
&=\Lambda_{T,\mathcal G}^\circ(w_q)+A_T^{\min}.
\end{aligned}
\]
Thus $A_T^{\mathrm{sw}}\ge A_T^{\min}$.

%% Bounding the conditional variance by boundary class %%
For the variation bound, the conditional joint probability of two projected label changes satisfies
\[
\max\{0,\phi_{t,+}-1\}
\le\mathbb P(\psi_t^X=\psi_t^Y=1\mid\mathscr F_{t-})
\le\min\{\phi_t^X,\phi_t^Y\}.
\]
On nonzero-contrast boundaries, $C_t^\Phi=\pm(1-\psi_t^X-\psi_t^Y)$, so the upper bound gives
\[
\begin{aligned}
\operatorname{var}_{\mathbb P}(C_t^\Phi\mid\mathscr F_{t-})
&=\phi_{t,+}
+2\mathbb P(\psi_t^X=\psi_t^Y=1\mid\mathscr F_{t-})
-\phi_{t,+}^2\\
&\le\phi_{t,+}(2-\phi_{t,+})-|\Delta\phi_t|
=1-(1-\phi_{t,+})^2-|\Delta\phi_t|.
\end{aligned}
\]
On zero-contrast boundaries, $C_t^\Phi=\pm(\psi_t^X-\psi_t^Y)$, and the lower bound gives
\[
\begin{aligned}
\operatorname{var}_{\mathbb P}(C_t^\Phi\mid\mathscr F_{t-})
&=\phi_{t,+}
-2\mathbb P(\psi_t^X=\psi_t^Y=1\mid\mathscr F_{t-})
-(\Delta\phi_t)^2\\
&\le\min\{\phi_{t,+},2-\phi_{t,+}\}-(\Delta\phi_t)^2.
\end{aligned}
\]

Combining these bounds in \eqref{eq:doob} yields
\[
\begin{aligned}
V_T
&=\sum_{t\in\mathcal G^\circ}w_{t,q}^2
\operatorname{var}_{\mathbb P}(C_t^\Phi\mid\mathscr F_{t-})\\
&\le\sum_{t\in\mathcal I_\emptyset^\circ\cup\mathcal I_{UV}^\circ}
w_{t,q}^2\left[
\min\{\phi_{t,+},2-\phi_{t,+}\}-(\Delta\phi_t)^2
\right]+\sum_{t\in\mathcal I_U^\circ\cup\mathcal I_V^\circ}
w_{t,q}^2\left[
1-(1-\phi_{t,+})^2-|\Delta\phi_t|
\right].
\end{aligned}
\]

In the first sum, we use $\min\{\phi_{t,+},2-\phi_{t,+}\} \le\min\{1,\phi_{t,+}^{\max},2-\phi_{t,+}^{\min}\}$. For the subtracted terms, we use $|1-\phi_{t,+}| \ge\max\{0,1-\phi_{t,+}^{\max},\phi_{t,+}^{\min}-1\}$ and $|\Delta\phi_t| \ge\max\{0,\Delta\phi_t^{\min},-\Delta\phi_t^{\max}\}$. Hence
\begin{align*}
V_T
&\le\sum_{t\in\mathcal I_\emptyset^\circ\cup\mathcal I_{UV}^\circ}
w_{t,q}^2\left[
\min\{1,\phi_{t,+}^{\max},2-\phi_{t,+}^{\min}\}
-\bigl(\max\{0,\Delta\phi_t^{\min},-\Delta\phi_t^{\max}\}\bigr)^2
\right]\\
&\quad+\sum_{t\in\mathcal I_U^\circ\cup\mathcal I_V^\circ}
w_{t,q}^2\left[
1-\bigl(\max\{0,1-\phi_{t,+}^{\max},\phi_{t,+}^{\min}-1\}\bigr)^2
-\max\{0,\Delta\phi_t^{\min},-\Delta\phi_t^{\max}\}
\right]\\
&=V_T^{\max}.
\tag*{\QEDlogo}
\end{align*}
\NoEndMark
\end{proof}

\subsection{Within-block perturbation}\label{app:within-block-stability}

%% Within-block stability from potential differences %%
The following lemma bounds changes in the TA-HMM score by the range of state-potential differences within each block. Taking $A=M$ and $B=\widetilde M$ gives a bound on the within-block term.

\begin{lemma}[Stability of the TA-HMM score]\label{lem:chain-score-stability}
%% Score perturbation for a fixed parametrization %%
Fix an admissible parametrization $\vartheta=(E,q,\mu)$, and let $A$ and $B$ be pooled match-matrix sequences on the same block design. Then
\begin{equation*}
\left|\Lambda_{T,\vartheta}(A)-\Lambda_{T,\vartheta}(B)\right|
\le
\sum_{t=1}^T
\left[
\max_z\bigl\{E_t^{A_t}(z)-E_t^{B_t}(z)\bigr\}
-
\min_z\bigl\{E_t^{A_t}(z)-E_t^{B_t}(z)\bigr\}
\right].
\end{equation*}
\end{lemma}

%% Interpretation of within-block stability %%
Only the range of the potential changes across states enters the bound, so changes common to all states in a block have no effect on the score.

\begin{proof}[of Lemma~\ref{lem:chain-score-stability}]
%% Bounding the two directional path sums %%
Put
\[
\delta_t^-=\min_z\bigl\{E_t^{A_t}(z)-E_t^{B_t}(z)\bigr\},
\qquad
\delta_t^+=\max_z\bigl\{E_t^{A_t}(z)-E_t^{B_t}(z)\bigr\}.
\]
The initial and transition factors are fixed across inputs, so for $d\in\{X,Y\}$,
\[
\exp\Bigl(\sum_t\delta_t^-\Bigr)
\le\frac{f_{d,\vartheta}(A,z)}{f_{d,\vartheta}(B,z)}
=\exp\Bigl[\sum_t\bigl(E_t^{A_t}(z_t)-E_t^{B_t}(z_t)\bigr)\Bigr]
\le\exp\Bigl(\sum_t\delta_t^+\Bigr).
\]
Multiplying by $f_{d,\vartheta}(B,z)$, summing over $z$ and taking logarithms yields
\[
\sum_t\delta_t^-
\le\log\frac{\sum_zf_{d,\vartheta}(A,z)}{\sum_zf_{d,\vartheta}(B,z)}
\le\sum_t\delta_t^+,
\qquad d\in\{X,Y\}.
\]
Since both log ratios lie in the same interval,
\begin{align*}
\left|\Lambda_{T,\vartheta}(A)-\Lambda_{T,\vartheta}(B)\right|
=\left|
\log\frac{\sum_zf_{X,\vartheta}(A,z)}{\sum_zf_{X,\vartheta}(B,z)}
-\log\frac{\sum_zf_{Y,\vartheta}(A,z)}{\sum_zf_{Y,\vartheta}(B,z)}
\right|
\le%\sum_{t=1}^T\delta_t^+-\sum_{t=1}^T\delta_t^-=
\sum_{t=1}^T(\delta_t^+-\delta_t^-).
\tag*{\QEDlogo}
\end{align*}
\NoEndMark
\end{proof}

%% Explicit perturbation bound for the binomial potential %%
\emph{Within-block bound.} For the proposed state potential with $a_t$ held fixed, \eqref{eq:emission-softmax} gives
\[
\widehat E_t^{A_t}(z)-\widehat E_t^{B_t}(z)
=a_t\bigl(A_t(z)-B_t(z)\bigr)
-\log\frac{\sum_{z'}\exp\bigl(a_tA_t(z')\bigr)}{\sum_{z'}\exp\bigl(a_tB_t(z')\bigr)}.
\]
The logarithmic term is constant over $z$ and cancels when taking the maximum minus the minimum over states. Applying Lemma~\ref{lem:chain-score-stability} with $A=M$ and $B=\widetilde M$ gives
\[
\left|\mathcal P_T^{\mathrm{wb}}\right|
\le
\sum_{t=1}^Ta_t
\left[
\max_z\bigl\{M_t(z)-\widetilde M_t(z)\bigr\}
-
\min_z\bigl\{M_t(z)-\widetilde M_t(z)\bigr\}
\right].
\]

%% Residual allele mismatches and match-count discrepancies %%
\emph{Residual allele mismatches.} The matrix discrepancy can in turn be bounded by the allele mismatches remaining after projection. Let $r_t^i=D_t^i(\Phi_t^i)$ be the number of retained allele mismatches after the blockwise projection of individual $i$. A match indicator can differ from its proxy value only where at least one of the aligned alleles differs, so summing over markers gives
\begin{equation*}
\lVert M_t-\widetilde M_t\rVert_\infty
:=\max_z|M_t(z)-\widetilde M_t(z)|
\le r_t^X+r_t^Y.
% Unnumbered display: eq:marker-contamination-buffer
\end{equation*}

%% Preservation of a unique best match %%
\emph{Preservation of the dominant cell.} The same discrepancy also gives a sufficient condition for preserving the proxy's unique dominant cell. Let $\Delta_t(A)$ be the dominant-cell gap, the largest entry of $A_t$ minus its second largest. Each entry changes by at most $\lVert M_t-\widetilde M_t\rVert_\infty$, so the gap between the proxy maximizer and any competing entry decreases by at most twice this amount. Hence
\begin{equation*}
\Delta_t(\widetilde M)>2\lVert M_t-\widetilde M_t\rVert_\infty
\quad\Longrightarrow\quad
\arg\max_zM_t(z)=\arg\max_z\widetilde M_t(z).
% Unnumbered display: eq:rank-stability
\end{equation*}

\subsection{Bridge localization}\label{app:localization-channel}

%% Contrasts between adjacent dominant cells %%
We first relate the boundary-contrast discrepancy $R_T(A)$ to the TA-HMM score under any admissible parametrization. We then give an explicit bound on $R_T(A)$ for the proposed state potential, allowing tied dominant cells.

Fix an admissible parametrization $\vartheta$, and let $A$ be a pooled match-matrix sequence. For each block $t$ with a unique dominant cell, denote it by $z_t^A$. For each boundary $t\in\mathcal G$, let $C_t^A$ be the coordinate-switch contrast between the dominant cells of its adjacent blocks if both are unique, and zero otherwise. Let $\Pi_s^A$ and $\bar\delta_t(A)$ denote the bridge quantities of \eqref{eq:bridge-family} and \eqref{eq:bridge-contrast} evaluated at $A$ with $\vartheta$. Define
\[
R_T(A)=\sum_{t\in\mathcal G}|w_{t,q}|
\int_0^1\E_{\Pi_s^A}\bigl[|C_t(Z)-C_t^A|\bigm| A\bigr]\,ds.
\]

%% Bridge-averaged bound on contrast disagreement %%
Since both contrasts take values in $\{-1,0,1\}$,
\[
|C_t(Z)-C_t^A|=\1\{C_t(Z)\ne C_t^A\}
+\1\{C_t^A\ne0,\ C_t(Z)=-C_t^A\}.
\]
Taking expectations under the bridge and integrating gives
\[
\begin{aligned}
|\bar\delta_t(A)-C_t^A|
&\le\int_0^1\E_{\Pi_s^A}\bigl[|C_t(Z)-C_t^A|\bigm| A\bigr]\,ds\\
&=\int_0^1\Pi_s^A\bigl(C_t(Z)\ne C_t^A\mid A\bigr)\,ds+\1\{C_t^A\ne0\}
\int_0^1\Pi_s^A\bigl(C_t(Z)=-C_t^A\mid A\bigr)\,ds.
\end{aligned}
\]
The boundary representation in Theorem~\ref{thm:boundary-representation} therefore gives
\begin{equation}\label{eq:localization-observable}
\left|
\Lambda_{T,\vartheta}(A)-\sum_{t\in\mathcal G}w_{t,q}C_t^A
\right|
\le R_T(A).
\end{equation}

%% Localization for proxy and observed matrices %%
At $A=\widetilde M$, the path-marginalization term satisfies $|\widetilde{\mathcal S}_T|\le R_T(\widetilde M)$. At $A=M$, the bound can be evaluated from the observed matrices and the fixed parametrization. The bound depends on agreement of boundary contrasts, allowing distinct latent paths to contribute the same contrasts.

%% Local gaps and bridge transition penalties %%
To state the explicit localization bound, we now define the transition penalties, state-potential gaps and local pair weights. Fix the proposed parametrization $\widehat\vartheta$, including the coefficients $a_u$ and the transition probabilities, as $A$ varies. Write
\[
C(x,y)=\1\{x_1\ne y_1\}-\1\{x_2\ne y_2\},
\qquad x,y\in\{1,2\}^2,
\]
so that $C_t(Z)=C(Z_t,Z_{t+1})$. Let $\mathcal G_{\mathrm{res}}(A)$ be the set of boundaries in $\mathcal G$ whose two blocks have unique dominant cells. For $s\in[0,1]$, define the bridge transition factor and its log-range by
\[
\begin{aligned}
&K_{t,s}(y\mid x)
=\widehat Q_t(y\mid x)^s
\widehat Q_t(y^\top\mid x^\top)^{1-s},\\
&L_t(s)=\max_{x,y}\log K_{t,s}(y\mid x)
-\min_{x,y}\log K_{t,s}(y\mid x).
\end{aligned}
\]
Set $L_t(s)=0$ for indices outside $\mathcal G$.

At resolved boundaries, the coefficients depend on each state-potential gap after subtracting the adjacent transition penalties. For a block $u$ with a unique dominant cell, define
\[
g_u(s;A)=a_u\Delta_u(A)-L_{u-1}(s)-L_u(s).
\]
Here $\Delta_u(A)$ is the dominant-cell gap defined in Section~\ref{app:within-block-stability}; $g_u(s;A)$ need not be positive.

%% Pair weights at boundaries involving tied dominant cells %%
At boundaries involving ties, the coefficient instead compares the local pair weights supporting zero and nonzero contrasts. For $t\in\mathcal G\setminus\mathcal G_{\mathrm{res}}(A)$, put
\[
\begin{aligned}
&H_{t,s}^A(x,y)
=\exp\bigl(\widehat E_t^{A_t}(x)+\widehat E_{t+1}^{A_{t+1}}(y)\bigr)
K_{t,s}(y\mid x),\\
&Z_{t,0}(s;A)=\sum_{C(x,y)=0}H_{t,s}^A(x,y),
&&Z_{t,\ne0}(s;A)=\sum_{C(x,y)\ne0}H_{t,s}^A(x,y).
\end{aligned}
\]
\begin{lemma}[Bridge localization with tied dominant cells]\label{lem:margin-entry}
%% Local coefficients without a uniqueness assumption %%
Let $\vartheta=\widehat\vartheta$, and let $A$ be a pooled match-matrix sequence. With the quantities defined above,
\begin{equation}\label{eq:margin-entry}
R_T(A)\le\sum_{t\in\mathcal G}|\widehat w_t|
\int_0^1 b_t(s;A)\,ds,
\end{equation}
where, writing $g_u=g_u(s;A)$,
\[
b_t(s;A)=
\begin{cases}
\begin{aligned}
&1-f_3(g_t)f_3(g_{t+1})
+|C_t^A|\bigl(1-f_1(g_t)f_1(g_{t+1})\bigr),
\end{aligned}
&t\in\mathcal G_{\mathrm{res}}(A),\\[3pt]
\beta_t(s;A),&t\in\mathcal G\setminus\mathcal G_{\mathrm{res}}(A).
\end{cases}
\]
Here $f_k(g)=(1+ke^{-g})^{-1}$ for $k\in\{1,3\}$, and for $t\in\mathcal G\setminus\mathcal G_{\mathrm{res}}(A)$,
\[
\beta_t(s;A)
=\frac{e^{L_{t-1}(s)+L_{t+1}(s)}Z_{t,\ne0}(s;A)}
{Z_{t,0}(s;A)+e^{L_{t-1}(s)+L_{t+1}(s)}Z_{t,\ne0}(s;A)}.
\]
\end{lemma}

%% Interpretation of the local coefficients %%
At resolved boundaries, increasing the state-potential gaps relative to adjacent transition penalties decreases $b_t(s;A)$. At boundaries involving ties, $C_t^A=0$, and $\beta_t(s;A)$ compares the pair weights supporting nonzero contrast with those supporting zero contrast. Thus a tie need not produce a large contribution to $R_T(A)$; its effect depends on the contrasts supported by the tied cells.

\begin{proof}[of Lemma~\ref{lem:margin-entry}]
%% Conditional probabilities of competing sharing states %%
Fix $s\in[0,1]$ and write $g_u=g_u(s;A)$. For a block $u$ with a unique dominant cell, let $Z_{-u}$ denote the states at all other blocks. By \eqref{eq:emission-softmax}, for every $x\ne z_u^A$,
\[
\widehat E_u^{A_u}(x)-\widehat E_u^{A_u}(z_u^A)
=a_u\bigl[A_u(x)-A_u(z_u^A)\bigr]
\le-a_u\Delta_u(A).
\]
Conditional on $Z_{-u}$, only the state potential at $u$ and at most two adjacent transition factors depend on $Z_u$. The initial factor, when present, is uniform and cancels. The combined log-ratio of the adjacent transition factors is at most $L_{u-1}(s)+L_u(s)$, giving
\[
\frac{\Pi_s^A(Z_u=x\mid Z_{-u},A)}
{\Pi_s^A(Z_u=z_u^A\mid Z_{-u},A)}
\le e^{-g_u}.
\]
Summing the ratios over the three competitors gives the first inequality below. For a single competitor, its probability relative to the total probability of that competitor and $z_u^A$ gives the second:
\[
\begin{aligned}
&\Pi_s^A(Z_u=z_u^A\mid Z_{-u},A)\ge f_3(g_u),\\
&\Pi_s^A(Z_u=x\mid Z_{-u},A)\le1-f_1(g_u),
\qquad x\ne z_u^A.
\end{aligned}
\]
Both bounds are uniform in $Z_{-u}$ and hence also hold after averaging over any of the conditioning states.

%% Disagreement at resolved boundaries %%
Consider $t\in\mathcal G_{\mathrm{res}}(A)$. Conditional expectation first at block $t$ and then the marginal bound at block $t+1$ give
\[
\begin{aligned}
\Pi_s^A(Z_t=z_t^A,Z_{t+1}=z_{t+1}^A\mid A)
&=\E_{\Pi_s^A}\bigl[
\1\{Z_{t+1}=z_{t+1}^A\}
\Pi_s^A(Z_t=z_t^A\mid Z_{-t},A)\bigm|A\bigr]\\
&\ge f_3(g_t)\Pi_s^A(Z_{t+1}=z_{t+1}^A\mid A)
\ge f_3(g_t)f_3(g_{t+1}).
\end{aligned}
\]
On this event the boundary contrast equals $C_t^A$, so
\[
\Pi_s^A(C_t(Z)\ne C_t^A\mid A)
\le1-f_3(g_t)f_3(g_{t+1}).
\]
No independence between adjacent states is required.

%% Probability of a contrast with the opposite sign %%
Suppose $C_t^A\ne0$. If $z_{t+1}^A=(u,v)$, put $y^\dagger=(3-u,3-v)$. For each $y$, exactly one state $x$ gives $C(x,y)=-C_t^A$, and this state equals $z_t^A$ if and only if $y=y^\dagger$. When $Z_{t+1}\ne y^\dagger$, the required state at $t$ is a competitor, so its conditional probability is at most $h_t=1-f_1(g_t)$. When $Z_{t+1}=y^\dagger$, bound the conditional probability by one. Since $y^\dagger\ne z_{t+1}^A$, the marginal single-competitor bound at $t+1$ gives
\[
\begin{aligned}
\Pi_s^A(C_t(Z)=-C_t^A\mid A)
&\le h_t\Pi_s^A(Z_{t+1}\ne y^\dagger\mid A)
+\Pi_s^A(Z_{t+1}=y^\dagger\mid A)\\
&=h_t+(1-h_t)\Pi_s^A(Z_{t+1}=y^\dagger\mid A)\\
&\le h_t+(1-h_t)[1-f_1(g_{t+1})]=1-f_1(g_t)f_1(g_{t+1}).
\end{aligned}
\]
Combining these two probability bounds with the contrast decomposition preceding \eqref{eq:localization-observable} proves the stated coefficient for resolved boundaries. When $C_t^A=0$, only the first probability bound is needed.

%% Conditional pair probabilities at boundaries involving ties %%
Now let $t\in\mathcal G\setminus\mathcal G_{\mathrm{res}}(A)$, so that $C_t^A=0$. Conditional on all states except $(Z_t,Z_{t+1})$, the pair $(x,y)$ has weight proportional to $H_{t,s}^A(x,y)F_{t,s}(x,y)$, where
\[
F_{t,s}(x,y)
=K_{t-1,s}(x\mid Z_{t-1})K_{t+1,s}(Z_{t+2}\mid y).
\]
Here $H_{t,s}^A$ contains the two block potentials and their internal transition, while $F_{t,s}$ contains the two external transition factors connecting them to the fixed neighbouring states. Factors absent at chromosome ends are omitted, and the uniform initial factor cancels. Write $F_{\min}=\min_{x,y}F_{t,s}(x,y)>0$ and $F_{\max}=\max_{x,y}F_{t,s}(x,y)$. The definitions of $L_{t-1}(s)$ and $L_{t+1}(s)$ imply $F_{\max}/F_{\min}\le e^{L_{t-1}(s)+L_{t+1}(s)}$. Consequently,
\[
\frac{\Pi_s^A(C_t(Z)\ne0\mid Z_{-\{t,t+1\}},A)}
{\Pi_s^A(C_t(Z)=0\mid Z_{-\{t,t+1\}},A)}
\le\frac{F_{\max}Z_{t,\ne0}(s;A)}
{F_{\min}Z_{t,0}(s;A)}
\le e^{L_{t-1}(s)+L_{t+1}(s)}\frac{Z_{t,\ne0}(s;A)}{Z_{t,0}(s;A)}.
\]
Converting this odds bound to a probability bound and averaging over the conditioning states gives
\[
\E_{\Pi_s^A}\bigl[|C_t(Z)-C_t^A|\bigm|A\bigr]
=\Pi_s^A(C_t(Z)\ne0\mid A)\le\beta_t(s;A).
\]
Integrating the two boundarywise bounds over $s$ and summing yields
\begin{align*}
R_T(A)
=\sum_{t\in\mathcal G}|\widehat w_t|
\int_0^1\E_{\Pi_s^A}\bigl[|C_t(Z)-C_t^A|\bigm|A\bigr]\,ds
\le\sum_{t\in\mathcal G}|\widehat w_t|
\int_0^1 b_t(s;A)\,ds.
\tag*{\QEDlogo}
\end{align*}
\NoEndMark
\end{proof}

%% Consequences of the localization bound %%
We next identify conditions under which the localization bound is small, relate these conditions to block width, and give an example in which the bound falls below a positive hard-proxy score despite ties.

%% A common gap threshold at resolved boundaries %%
\emph{Resolved boundaries.} A common gap threshold gives a simpler bound. If both endpoints of a resolved boundary satisfy $g_u(s;A)\ge\log(6/\zeta)$ for every $s\in[0,1]$, where $\zeta\in(0,1]$, then
\[
b_t(s;A)
\le1-(1+\zeta/2)^{-2}
+|C_t^A|[1-(1+\zeta/6)^{-2}]
\le\zeta\left(1+\frac{|C_t^A|}{3}\right).
\]
The last inequality uses $1-(1+x)^{-2}\le2x$ for $x\ge0$. If this condition holds at every boundary and all blocks are resolved, then $R_T(A)\le(4\zeta/3)\sum_{t\in\mathcal G}|\widehat w_t|$. The local bound \eqref{eq:margin-entry} does not require a common threshold or exclude tied blocks.

%% Dominant-set gaps and contrast ambiguity %%
\emph{Boundaries involving ties.} Gaps to non-dominant cells control the coefficient when every dominant-cell pair has zero contrast. To make this condition explicit, let
\[
\mathcal D_u(A)=\arg\max_x A_u(x),
\qquad
\Gamma_u(A)=a_u\left[\max_x A_u(x)
-\max_{x\notin\mathcal D_u(A)}A_u(x)\right],
\]
with $\Gamma_u(A)=+\infty$ if $\mathcal D_u(A)=\{1,2\}^2$. Suppose a boundary $t\in\mathcal G\setminus\mathcal G_{\mathrm{res}}(A)$ satisfies
\[
C(x,y)=0
\quad\text{for all }(x,y)\in\mathcal D_t(A)\times\mathcal D_{t+1}(A).
\]
Put $\Gamma_{t,t+1}=\min\{\Gamma_t(A),\Gamma_{t+1}(A)\}$. There are eight nonzero-contrast state pairs, and each must use at least one non-dominant cell. Each therefore loses at least $\Gamma_{t,t+1}$ in summed state potential relative to every dominant pair. All pairs of dominant cells have zero contrast, and the ratio of any two internal transition factors is at most $e^{L_t(s)}$. It follows that
\[
\begin{aligned}
&\frac{Z_{t,\ne0}(s;A)}{Z_{t,0}(s;A)}
\le\frac{8}{|\mathcal D_t(A)|\,|\mathcal D_{t+1}(A)|}e^{-\Gamma_{t,t+1}+L_t(s)},\\
&\beta_t(s;A)
\le\frac{8e^{-\Gamma_{t,t+1}+L_{t-1}(s)+L_t(s)+L_{t+1}(s)}}
{|\mathcal D_t(A)|\,|\mathcal D_{t+1}(A)|+8e^{-\Gamma_{t,t+1}+L_{t-1}(s)+L_t(s)+L_{t+1}(s)}}.
\end{aligned}
\]
Thus gaps separating dominant from non-dominant cells can control localization even when the dominant cell is not unique. If dominant pairs themselves support nonzero contrasts, increasing these gaps alone need not make the tie contribution small.

%% Block width and the state-potential gap %%
\emph{Block width.} The dependence on block width can be seen by separating the marker count from the match-fraction gap. For an observed block with a unique dominant cell,
\begin{equation}\label{eq:resolution-tradeoff}
g_u(s;M)
=a_u n_u
\left[\frac{M_u(z_u^M)}{n_u}
-\max_{z\ne z_u^M}\frac{M_u(z)}{n_u}\right]
-L_{u-1}(s)-L_u(s).
\end{equation}
Wider blocks can supply more retained markers supporting the dominant cell, but recombination or phasing switch errors within a block can redistribute that support among competing cells and reduce the match-fraction gap. Narrower blocks limit the scope for such events but contain fewer markers with which to distinguish the dominant cell. Equation~\eqref{eq:resolution-tradeoff} shows how marker count, match-fraction gap and transition penalties jointly determine the local bound.

%% Small localization error in the presence of ties %%
\emph{An example with ties.} The localization bound can be smaller than a positive hard-proxy score even in the presence of ties. For a fixed number of blocks, fixed positive coefficients $a_u$ and fixed positive transitions, the lemma's envelope tends to zero as all gaps to non-dominant cells increase, provided every adjacent pair of dominant cells has contrast $C_t^A$. This condition permits ties: dominant-cell sets $\{(1,1)\}$, $\{(2,1)\}$ and $\{(2,1),(1,2)\}$ on three successive blocks give contrasts $1$ and $0$. For example, with fixed $a_u=a>0$, these sets and growing gaps are realized by
\[
A_1=\begin{pmatrix}n&n/2\\n/2&n/2\end{pmatrix},
\qquad
A_2=\begin{pmatrix}n/2&n/2\\n&n/2\end{pmatrix},
\qquad
A_3=\begin{pmatrix}0&n\\n&0\end{pmatrix},
\]
where $n$ ranges over positive multiples of four. Each is a feasible binary-allele match matrix, and every finite gap is at least $an/2$. The transition log-ranges are uniformly bounded over $s\in[0,1]$, so both boundary coefficients converge uniformly to zero. If $\widehat w_1>0$, the hard-proxy score is the fixed positive value $\widehat w_1$, and the localization envelope eventually falls below it.

\section{Implementation and comparison scores}\label{app:implementation}

%% TA-HMM implementation and comparison scores %%
This section specifies common-marker selection, block construction and the parameter choices for Algorithm~\ref{alg:observed-ta-hmm}, then defines the phased-IBD and local hard comparison scores. It also describes score aggregation and the calculation of the Mendelian-informed child switch-error rate.
\subsection{Common-marker selection}\label{app:marker-selection}

%% Matching markers and haplotypes across orientation methods %%
For the real-data comparisons, we match biallelic SNP records by chromosome, position, reference allele and alternate allele. At a position with several SNP records, we select the first SNP record in file order and retain it when both individuals have complete phased genotypes. TA-HMM and phased IBD use the same ordered marker set and phased haplotypes. For the 1000 Genomes data, this set is restricted to eligible variants in the IBD background reference panel. The large-reference 1240K comparison also restricts scoring to input variants available in the small-reference 1240K output.
For each phased output, we score either input markers alone or input markers together with additional imputed sites in the 1240K panel. The simulation marker set is specified in Section~\ref{app:simulation-processing}.

\subsection{Block construction}\label{app:block-construction}

%% Hotspot selection and limits on block width %%
We construct the hotspot partition by placing candidate block boundaries at recombination hotspots, an approach used in haplotype-based regional analyses \citep{ShiraliEtAl:2018,OppongEtAl:2022}. For consecutive genetic map positions $b_j$ in base pairs and $g_j$ in centimorgans (cM), the local recombination rate is $10^6(g_{j+1}-g_j)/(b_{j+1}-b_j)$ cM per megabase. Intervals with rates at least $k$ times the chromosome-wide median positive rate are designated as hotspots, and their right endpoints define candidate boundaries. We retain the first candidate and each subsequent candidate at least $\ell_{\min}$ cM from the preceding retained boundary. Gaps between retained boundaries, including those at chromosome ends, that exceed $\ell_{\max}$ cM are subdivided into the fewest equal-length genetic intervals of length at most $\ell_{\max}$. Retained markers are assigned to these intervals, and empty blocks are omitted. For the hotspot partition, we use
\[
k=8,\qquad \ell_{\min}=0.2\ \mathrm{cM},\qquad \ell_{\max}=2\ \mathrm{cM}
\]
throughout the reported comparisons. For the equal-cM designs, boundaries are equally spaced from the first retained marker's map coordinate, and empty blocks are again omitted.

\subsection{State-potential parameters}\label{app:baseline-parameters}

%% Chromosome-specific agreement and mismatch probabilities %%
For each pair, phasing run and scored chromosome $c$, the baseline $p_0$ is estimated as
\[
\widehat p_{0,c}^{\rm raw}
=
\frac{1}{3|\mathcal N_c|}
\sum_{t\in\mathcal N_c}\ \sum_{z\ne\widehat z_t}\frac{M_t(z)}{n_t},
\]
where $\mathcal N_c$ is the set of nonempty blocks on chromosome $c$ and $\widehat z_t\in\arg\max_zM_t(z)$ is any maximizing cell. Tied maximizers have equal counts, so the estimate does not depend on which is excluded. We clip the estimate to $[p_{\min},p_{\max}]$,
\[
\widehat p_{0,c}=\min\bigl\{p_{\max},\max\{p_{\min},\widehat p_{0,c}^{\rm raw}\}\bigr\},
\qquad p_{\min}=10^{-6},\quad p_{\max}=1-10^{-6},
\]
and set $\varepsilon_c=\min\bigl\{\varepsilon_0,\tfrac12(1-\widehat p_{0,c})\bigr\}$ with $\varepsilon_0=0.01$. Both parameters are shared across blocks within each pair, run and chromosome. For the simulations, \(p_0\) is estimated from true-haplotype match matrices and held constant across error conditions, with details given in Section~\ref{app:simulation-processing}.

%% Label invariance and positivity of the binomial slope %%
These estimation rules preserve the state-potential conditions for admissibility in Definition~\ref{def:admissible}(i). The estimate of $p_0$ depends on each block's cell counts only through their sum and maximum, so transposition and row or column label exchanges leave both parameters unchanged and preserve the equivariance of the state potential. The bounds $0<\widehat p_{0,c}<1$ and $0<\varepsilon_c<1-\widehat p_{0,c}$ keep the binomial log score finite. The construction also ensures $a_t>\log2$.

%% Sensitivity to the state-potential constant %%
On the 1240K and Human Origins inputs, we varied $\varepsilon_0$ to $0.005$ or $0.02$, keeping the phased haplotypes, hotspot partition and other parameters fixed. TA-HMM accuracy changed by at most one percentage point in the large-reference setting and by at most three percentage points after score averaging in the small-reference setting.

% Small-reference sensitivity and imputed-marker comparisons: d8a701ac in
% osm9911/allele-chr-gw-results, topmed_density_sweep/individual_main_followups_20261212/.
% Fixed-constant sensitivity source for this subsection and Transition parameters:
% Repository: https://github.com/osm9911/allele-chr-gw-results
% Commit: b2f7182c2df85e6c99f20a58007fee5e0cf4ccfd (MS-CONSTANT-SENSITIVITY-001).
% Directory: stage5_code/MS_CONSTANT_SENSITIVITY_001/.
% Full results: table_constants.tsv, table_paired_vs_base.tsv, table_parameters.tsv,
% summary.json and RESPONSE_MS_CONSTANT_SENSITIVITY_001.md; executed code and receipts included.
% Bracket exclusions stayed at 99/93 for large-reference 1240K/Human Origins.

\subsection{Marker-density normalization}\label{app:marker-density}

%% Clipping and scaling adjacent-block marker densities %%
We use relative marker density to modulate the child-axis tolerance for phasing label changes. This treats denser intervals as offering more opportunities for label changes, with chromosome-wise normalization separating relative density from its overall scale.
The normalized marker density $\nu_t$ is constructed separately on each chromosome from the adjacent-block densities
\[
\nu_t^{\mathrm{raw}}=\frac{n_t+n_{t+1}}{\max\{d_t,d_{\min}\}},
\qquad d_{\min}=0.000625\ \text{Morgans}=0.0625\ \text{cM}.
\]
Let $\widetilde\nu_t$ be $\nu_t^{\mathrm{raw}}$ clipped at the 5th and 95th percentiles of the positive densities on that chromosome, and set
\[
\nu_t=\frac{\widetilde\nu_t}{\operatorname{median}_{s:\widetilde\nu_s>0}\widetilde\nu_s}.
\]
The floor $d_{\min}$ stabilizes densities at zero or very short genetic spacings, while percentile clipping moderates extreme densities.

%% Sensitivity to relative marker-density modulation %%
On the same inputs, setting $\nu_t=1$ with the phased haplotypes and hotspot partition fixed changed TA-HMM accuracy by at most one percentage point in the large-reference setting. In the small-reference setting, accuracy after score averaging rose from $63\%$ to $65\%$ on 1240K and remained at $60\%$ on Human Origins.

\subsection{Transition parameters}\label{app:transition-parameters}

%% Chromosome-specific tolerance for child-axis switches %%
We choose the child-axis tolerance parameter so that the boundary weights computed before clipping are at least $\log2$ at boundaries with $d_t>0$. On each chromosome $c$, we set
\[
\xi_c
=
\min\Bigl\{\xi_0,\ \min_{t:d_t>0,\ \nu_t>0}\frac{\log\bigl(1+\tfrac12\tanh(\rho d_t)\bigr)}{d_t\nu_t}\Bigr\},
\qquad
\rho=1,\quad \xi_0=0.1,
\]
with the inner minimum omitted when its index set is empty.

%% Clipping preserves the ordering of switch probabilities %%
The choice of $\xi_c$ ensures the ordering in \eqref{eq:xi-alignment} before clipping. In \eqref{eq:parent-switch} and \eqref{eq:child-switch}, we use the common clipping bounds $\underline{q}=10^{-6}$ and $\overline{q}=0.49$. After clipping, the boundary weights remain nonnegative but need not retain the lower bound of $\log2$.

%% Sensitivity to the transition constants %%
On the same inputs, we varied $\xi_0$ to $0.05$ or $0.2$ and, separately, changed the lower bound on the boundary weights before clipping from $\log2$ to $\log1.5$ or $\log4$. TA-HMM accuracy changed by at most one percentage point in the large-reference setting and by at most two percentage points after score averaging in the small-reference setting. With $\xi_0=0.1$ and the lower bound $\log2$, we obtained $\xi_c=\xi_0$ on all evaluated chromosomes in both settings. Lowering the bound to $\log1.5$ left the scores unchanged in both settings.

\subsection{Phased-IBD score and segment calling}\label{app:comparison}

%% Chromosome-specific concentration of called IBD sharing %%
IBD1 and IBD2 denote regions where the two individuals share one and two pairs of homologues by descent, respectively. The PONDEROSA implementation \citep{WilliamsEtAl:2025} partitions called segments at their endpoints and retains only intervals covered by a single haplotype-pair assignment, excluding IBD2 regions and other overlapping assignments. Let $L_{i,c,a}$ be the total retained sharing length assigned to haplotype $a\in\{1,2\}$ of individual $i$ on chromosome $c$, and set $L_{i,c}=L_{i,c,1}+L_{i,c,2}$. The haplotype score is
\begin{equation*}
h_i=
\frac{\sum_c\max\{L_{i,c,1},L_{i,c,2}\}}
     {\sum_c L_{i,c}}.
\end{equation*}
Thus $h_i$ is one when the called sharing of $i$ lies on one homologue on every chromosome and decreases as it is divided between the two homologues. For a directed pair with parent $X$ and child $Y$, we use $h_Y-h_X$ as the phased-IBD score, which is positive when the child's sharing is more concentrated.

%% Segment-calling thresholds and background samples %%
IBD segments are called by hap-IBD \citep{ZhouBrowningBrowning:2020} from the same haplotypes used by TA-HMM. The minimum lengths of seed and reported IBD segments are $2$ cM, with at least $100$ markers per seed. We retain the defaults \texttt{min-mac=2}, \texttt{max-gap=1000} bp and \texttt{min-extend=1.0} cM, and apply no additional segment stitching when computing $h_i$. For hap-IBD, the simulation input includes all 300 samples described in Section~\ref{app:simulation-processing}. For each 1000 Genomes pair, hap-IBD uses the pedigree-excluded 1000 Genomes background panel together with the pair's phased haplotypes from either phasing setting. Only segments between the evaluated pair enter the phased-IBD score.

%% Sensitivity of chromosome-wide haplotype concentration %%
The phased-IBD score measures haplotype concentration over whole chromosomes and is sensitive to long-range phasing errors \citep{WilliamsEtAl:2025}. Even a single switch can reassign a substantial fraction of a chromosome's sharing to the other haplotype, reducing concentration when sharing was initially confined to one haplotype. Its effect therefore depends on the switch location and the sharing length reassigned, not simply on the number of switches. Phasing errors may also alter which IBD segments are called.

%% Blockwise contrasts and path marginalization in TA-HMM %%
TA-HMM instead uses blockwise matching evidence and coordinate-switch contrasts between adjacent blocks. In the hard proxy score, a consistent label exchange over consecutive blocks leaves contrasts within that region unchanged. The score decomposition separates changes at boundaries where the projected labels change from perturbations of within-block matching evidence. Path marginalization additionally retains partial matching evidence when the best match is not unique. These features help explain the higher TA-HMM accuracies under simulated switch errors and in the large-reference setting of the real-data analysis (Sections~\ref{sec:simulation} and~\ref{sec:1000g}).

\subsection{Local hard score}\label{app:synthetic-comparators}

%% Local hard orientation score from observed match matrices %%
The local hard score sums $\widehat w_t(S_t^U-S_t^V)$ over boundaries where both adjacent observed match matrices have unique dominant cells, with the coordinate-switch indicators determined by those cells. All other boundaries contribute zero. Genome-wide scores sum over chromosomes.

Comparing TA-HMM with the local hard score assesses the effect of path marginalization relative to fixed contrasts on resolved boundaries, using the same observed match matrices. The theoretical term $\widetilde{\mathcal S}_T$ makes the corresponding comparison on the relabelled true-haplotype proxy, using the hard proxy score.

\subsection{Score aggregation}\label{app:aggregation-results}

%% Signed score averages across matched phasing runs %%
We apply the score-averaging rule in Section~\ref{sec:orientation-algorithm} to phased IBD and the local hard score as well as TA-HMM. Writing $S^{(k)}$ for any of these genome-wide scores in run $k$ and $\mathcal K$ for a set of runs, we use
\[
\overline S_{\mathcal K}
=\frac{1}{|\mathcal K|}\sum_{k\in\mathcal K}S^{(k)}
\]
and assign orientation from its sign. Single-run accuracy is summarized by the mean and sample standard deviation over the ten phasing runs in the small-reference setting. All scoring methods use the same ten seeds and evaluation pairs.
For TA-HMM, averaging the bracket endpoints in Section~\ref{app:bridge-bracket} over the same runs gives a bracket for the mean genome-wide score.

\subsection{Mendelian-informed child switch-error rate}\label{app:child-switch-error}

%% Mendelian assessment of child phase consistency %%
We assess phase consistency in the child using Mendelian-informed switch errors on the markers used for orientation scoring \citep{LohPalamaraPrice:2016}. At an informative marker, the child is heterozygous and the parent is homozygous, so the parental allele identifies the child haplotype carrying that parent's contribution. Let $o_{c,j}\in\{0,1\}$ denote this haplotype index at the $j$th informative marker on chromosome $c$, and let $n_c$ be the number of informative markers. The Mendelian-informed child switch-error rate is
\[
\textstyle
\widehat{\mathrm{SER}}_{\mathrm{child}}
=\bigl(\sum_{c=1}^{22}\sum_{j=2}^{n_c}
\mathbf{1}\{o_{c,j}\ne o_{c,j-1}\}\bigr)
\,\big/\,
\bigl(\sum_{c=1}^{22}\max\{n_c-1,0\}\bigr).
\]
We count every change between consecutive informative markers within a chromosome, including short excursions. This rate assesses phase consistency at informative markers conditional on the called genotypes, so both genotype errors and marker selection can affect its value. We report the median rate over the 100 pairs for each run, averaging these medians over ten runs in the small-reference setting.

\section{Additional analyses}\label{app:empirical-results}

%% Additional simulation and real-data analyses %%
We first examine unequal parent and child switch-error probabilities in the simulations. For the 1000 Genomes data, we compare marker panels and block partitions.

\subsection{Unequal parent and child switch-error probabilities}\label{app:asymmetric-switch-errors}

%% Empirical motivation and matched error conditions %%
Higher mean switch-error rates in parents than in children have been reported under different phasing settings. \citet[][Supplementary Table~4]{LohEtAl:2016} observed this pattern across the Eagle and SHAPEIT2 settings examined in the GERA European-ancestry reference-based phasing benchmarks, using references that excluded the evaluated families. \citet[][Fig.~5C]{ByrskaBishop2022} reported mean autosomal rates of $0.22\%$ in parents and $0.09\%$ in children in the expanded 1000 Genomes panel, where statistical phasing was followed by pedigree-based correction of child haplotypes. These observations motivate examining how the allocation of phasing errors between parent and child affects orientation.

We use the same 400 parent--child realisations and retained markers as in Section~\ref{sec:simulation}, with the switch-error generator and true-haplotype estimates of $p_0$ described in Section~\ref{app:simulation-processing}. The parent and child receive switch-error probabilities $\epsilon_X$ and $\epsilon_Y$, respectively. At mean error probability $(\epsilon_X+\epsilon_Y)/2=0.001$ or $0.003$, we compare equal probabilities with ratios of $1.1{:}1$ and $1.5{:}1$ in both assignments, at $\eta=0,0.2,0.5$. All scoring methods use the same perturbed haplotypes.

%% Accuracy comparisons across error allocations %%
TA-HMM outperforms phased IBD over a broad range of error allocations across the four partitions, with exceptions confined to conditions where orientation accuracy is near or below chance (Figs.~\ref{fig:asymmetric-low} and~\ref{fig:asymmetric-high}). With the hotspot partition, TA-HMM is more accurate in 22 of the 30 conditions. All conditions with equal or higher parental error favour TA-HMM. Its advantage also extends to mild child-side imbalance. At mean error probability $0.001$, a parent:child ratio of $1{:}1.1$ and $\eta=0$, TA-HMM achieves $67.5\%$ accuracy, compared with $53.25\%$ for phased IBD.

\begin{figure}[!tbp]
\centering
\includegraphics[width=\textwidth]{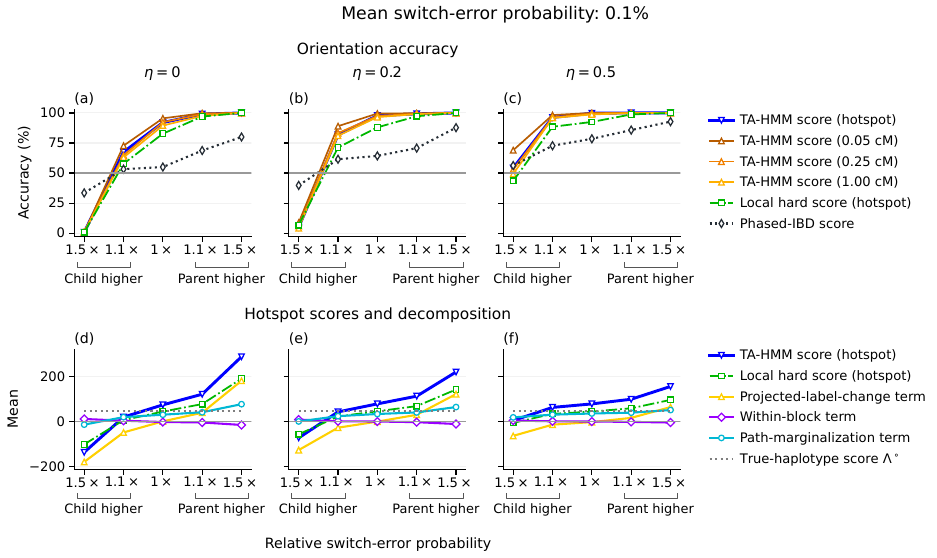}
\caption{Orientation at mean switch-error probability $0.001$. Columns correspond to $\eta=0,0.2,0.5$. Panels (a)--(c) show accuracy (\%) over 400 realisations. Panels (d)--(f) show mean signed hotspot scores and decomposition terms. Multipliers give the higher error probability relative to the other individual, and $1\times$ denotes equal probabilities.}
\label{fig:asymmetric-low}
\figurealttext{TA-HMM generally outperforms phased IBD. Higher parental error shifts scores towards the true direction, while higher child error shifts them oppositely. Greater dependence moderates the response.}
\end{figure}

\begin{figure}[!tbp]
\centering
\includegraphics[width=\textwidth]{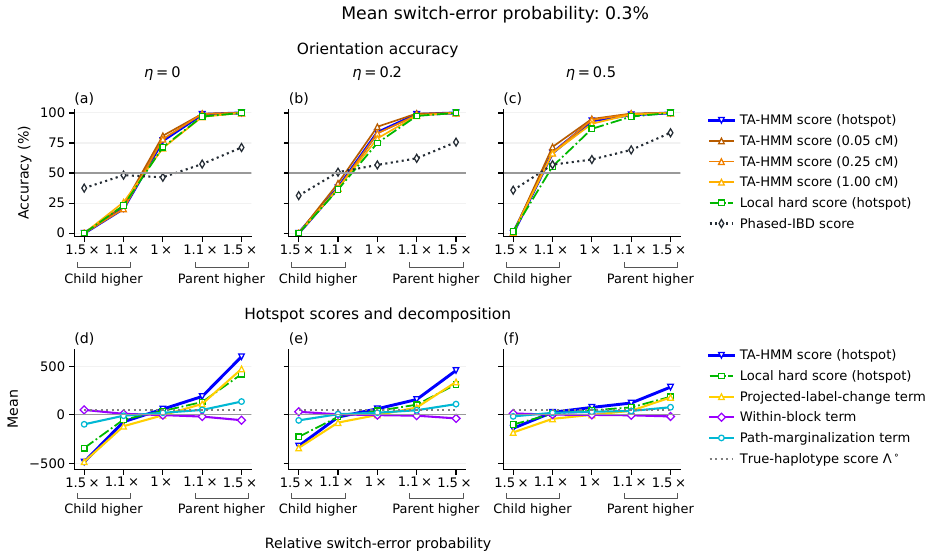}
\caption{Orientation at mean switch-error probability $0.003$. Panels and plotting conventions are as in Fig.~\ref{fig:asymmetric-low}.}
\label{fig:asymmetric-high}
\figurealttext{Error allocation has stronger effects at the higher mean error probability. TA-HMM accuracy rises when parental error is higher and can fall below chance when child error is higher.}
\end{figure}

%% Directional responses to error imbalance %%
At a fixed mean switch-error probability, both methods tend to identify the individual with the higher error probability as the parent. At mean error probability $0.003$ and $\eta=0$, hotspot TA-HMM accuracy is $77.0\%$ under equal probabilities, $98.75\%$ at a parent:child ratio of $1.1{:}1$, and $20.5\%$ under the reverse assignment. Increasing $\eta$ attenuates the effect of error allocation on the projected-label-change term.

%% Realised asymmetric contribution and interpretation %%
The decomposition connects these directional responses to Proposition~\ref{prop:positive-mean-score}. The retained true-contrast term varies little with error allocation, whereas the realised contribution corresponding to $B_T^{\mathrm{imb}}$ changes sign. For example, at mean error probability $0.003$ and $\eta=0$, this contribution averages $-112.5$ at a parent:child ratio of $1{:}1.1$ and $116.0$ under the reverse assignment, while the retained true-contrast term remains about $41$. Higher parental error, in the direction reported in the phasing studies above, can therefore reinforce correct orientation. Higher child error can instead generate an opposing contribution large enough to reverse the score.

\FloatBarrier
\subsection{Marker panels and partition comparisons}\label{app:density-results}

\begin{table}[!t]
\footnotesize
\setlength{\tabcolsep}{3pt}
\tbl{Results in the large-reference setting by input marker panel and partition.}{
\begin{tabular*}{\textwidth}{@{\extracolsep{\fill}}lccc@{}}
\hline
Partition & TA-HMM & Local hard & Phased-IBD \\
\hline
\multicolumn{4}{@{}l@{}}{\textbf{1240K} --- Input markers --- 1,052,591 markers} \\[2pt]
Hotspot & 100 & 99 & \multirow{4}{*}{59} \\
0.05 cM & 100 & 91 &  \\
0.10 cM & 100 & 96 &  \\
0.25 cM & 99 & 98 &  \\
\noalign{\vskip 3pt}\hline\noalign{\vskip 3pt}
\multicolumn{4}{@{}l@{}}{\textbf{Human Origins} --- Input markers --- 506,457 markers} \\[2pt]
Hotspot & 99 & 97 & \multirow{4}{*}{66} \\
0.05 cM & 99 & 86 &  \\
0.10 cM & 99 & 91 &  \\
0.25 cM & 99 & 98 &  \\
\noalign{\vskip 3pt}\hline\noalign{\vskip 3pt}
\multicolumn{4}{@{}l@{}}{\textbf{Human Origins} --- Input + imputed markers --- 1,053,832 markers} \\[2pt]
Hotspot & 99 & 98 & \multirow{4}{*}{64} \\
0.05 cM & 100 & 86 &  \\
0.10 cM & 99 & 93 &  \\
0.25 cM & 99 & 99 &  \\
\noalign{\vskip 3pt}\hline\noalign{\vskip 3pt}
\multicolumn{4}{@{}l@{}}{\textbf{390K} --- Input markers --- 310,719 markers} \\[2pt]
Hotspot & 95 & 91 & \multirow{4}{*}{57} \\
0.05 cM & 96 & 74 &  \\
0.10 cM & 95 & 85 &  \\
0.25 cM & 96 & 95 &  \\
\noalign{\vskip 3pt}\hline\noalign{\vskip 3pt}
\multicolumn{4}{@{}l@{}}{\textbf{390K} --- Input + imputed markers --- 1,053,672 markers} \\[2pt]
Hotspot & 96 & 96 & \multirow{4}{*}{55} \\
0.05 cM & 97 & 79 &  \\
0.10 cM & 97 & 88 &  \\
0.25 cM & 97 & 96 &  \\
\noalign{\vskip 3pt}\hline\noalign{\vskip 3pt}
\multicolumn{4}{@{}l@{}}{\textbf{Affymetrix 6.0} --- Input markers --- 255,047 markers} \\[2pt]
Hotspot & 93 & 93 & \multirow{4}{*}{51} \\
0.05 cM & 94 & 76 &  \\
0.10 cM & 96 & 83 &  \\
0.25 cM & 95 & 97 &  \\
\noalign{\vskip 3pt}\hline\noalign{\vskip 3pt}
\multicolumn{4}{@{}l@{}}{\textbf{Affymetrix 6.0} --- Input + imputed markers --- 1,053,801 markers} \\[2pt]
Hotspot & 95 & 96 & \multirow{4}{*}{58} \\
0.05 cM & 97 & 76 &  \\
0.10 cM & 97 & 86 &  \\
0.25 cM & 96 & 93 &  \\
\hline
\end{tabular*}}
\label{tab:partitions-topmed}
\begin{tabnote}
%% Hotspot and fixed-width partitions after TOPMed phasing %%
The three score columns give accuracy (\%) over 100 pairs after a single phasing run. Phased-IBD is shared across partitions. TA-HMM, transmission-asymmetry hidden Markov model; IBD, identity by descent. cM, centimorgan.
\end{tabnote}
\end{table}
\begin{table}[!t]
\footnotesize
\setlength{\tabcolsep}{3pt}
\tbl{Results in the small-reference setting by input marker panel and partition.}{
\begin{tabular*}{\textwidth}{@{\extracolsep{\fill}}lcccccc@{}}
\hline
\multirow{2}{*}{Partition} & \multicolumn{2}{c}{TA-HMM} & \multicolumn{2}{c}{Local hard} & \multicolumn{2}{c}{Phased-IBD} \\
\cline{2-3}\cline{4-5}\cline{6-7}
 & Single run & Aggregation & Single run & Aggregation & Single run & Aggregation \\
\hline
\multicolumn{7}{@{}l@{}}{\textbf{1240K} --- Input + imputed markers --- 1,104,290 markers} \\[2pt]
Hotspot & 61.5 (3.1) & 63 & 59.3 (2.4) & 59 & \multirow{4}{*}{52.7 (6.4)} & \multirow{4}{*}{48} \\
0.05 cM & 63.0 (3.0) & 69 & 53.4 (2.5) & 52 &  &  \\
0.10 cM & 63.8 (2.3) & 69 & 55.4 (3.2) & 58 &  &  \\
0.25 cM & 60.9 (3.0) & 67 & 60.7 (2.0) & 65 &  &  \\
\noalign{\vskip 3pt}\hline\noalign{\vskip 3pt}
\multicolumn{7}{@{}l@{}}{\textbf{Human Origins} --- Input markers --- 542,134 markers} \\[2pt]
Hotspot & 59.4 (3.7) & 60 & 58.1 (2.8) & 59 & \multirow{4}{*}{52.0 (6.4)} & \multirow{4}{*}{46} \\
0.05 cM & 61.1 (3.3) & 67 & 55.6 (3.2) & 61 &  &  \\
0.10 cM & 61.7 (3.8) & 65 & 61.9 (2.6) & 62 &  &  \\
0.25 cM & 60.0 (3.2) & 64 & 59.1 (4.2) & 60 &  &  \\
\noalign{\vskip 3pt}\hline\noalign{\vskip 3pt}
\multicolumn{7}{@{}l@{}}{\textbf{Human Origins} --- Input + imputed markers --- 1,104,290 markers} \\[2pt]
Hotspot & 59.5 (4.3) & 62 & 58.8 (2.9) & 62 & \multirow{4}{*}{49.4 (5.6)} & \multirow{4}{*}{51} \\
0.05 cM & 62.5 (3.2) & 71 & 54.7 (3.6) & 55 & & \\
0.10 cM & 62.3 (4.3) & 69 & 58.9 (2.6) & 57 & & \\
0.25 cM & 61.8 (4.0) & 62 & 58.6 (3.3) & 59 & & \\
\noalign{\vskip 3pt}\hline\noalign{\vskip 3pt}
\multicolumn{7}{@{}l@{}}{\textbf{390K} --- Input markers --- 331,899 markers} \\[2pt]
Hotspot & 51.7 (2.2) & 48 & 51.3 (5.3) & 54 & \multirow{4}{*}{52.2 (5.8)} & \multirow{4}{*}{54} \\
0.05 cM & 50.6 (4.1) & 51 & 52.3 (4.2) & 57 &  &  \\
0.10 cM & 50.1 (2.6) & 51 & 52.3 (2.4) & 55 &  &  \\
0.25 cM & 52.1 (3.0) & 55 & 54.6 (3.2) & 57 &  &  \\
\noalign{\vskip 3pt}\hline\noalign{\vskip 3pt}
\multicolumn{7}{@{}l@{}}{\textbf{390K} --- Input + imputed markers --- 1,104,290 markers} \\[2pt]
Hotspot & 50.7 (2.8) & 53 & 54.7 (5.1) & 57 & \multirow{4}{*}{52.8 (5.1)} & \multirow{4}{*}{53} \\
0.05 cM & 50.8 (2.6) & 49 & 50.4 (4.4) & 53 & & \\
0.10 cM & 51.5 (3.7) & 50 & 48.9 (5.0) & 49 & & \\
0.25 cM & 54.2 (3.2) & 57 & 53.3 (3.4) & 54 & & \\
\noalign{\vskip 3pt}\hline\noalign{\vskip 3pt}
\multicolumn{7}{@{}l@{}}{\textbf{Affymetrix 6.0} --- Input markers --- 259,209 markers} \\[2pt]
Hotspot & 56.7 (4.9) & 60 & 51.7 (3.6) & 51 & \multirow{4}{*}{53.3 (8.4)} & \multirow{4}{*}{55} \\
0.05 cM & 54.2 (4.9) & 57 & 52.6 (3.8) & 53 &  &  \\
0.10 cM & 56.3 (4.5) & 63 & 48.6 (3.3) & 50 &  &  \\
0.25 cM & 55.2 (4.4) & 61 & 55.8 (3.5) & 57 &  &  \\
\noalign{\vskip 3pt}\hline\noalign{\vskip 3pt}
\multicolumn{7}{@{}l@{}}{\textbf{Affymetrix 6.0} --- Input + imputed markers --- 1,104,290 markers} \\[2pt]
Hotspot & 54.8 (3.6) & 54 & 50.2 (3.6) & 53 & \multirow{4}{*}{53.6 (7.6)} & \multirow{4}{*}{60} \\
0.05 cM & 53.3 (3.9) & 53 & 50.2 (4.1) & 47 & & \\
0.10 cM & 52.7 (2.3) & 52 & 50.1 (4.5) & 50 & & \\
0.25 cM & 54.0 (4.6) & 54 & 52.0 (4.5) & 55 & & \\
\hline
\end{tabular*}}
\label{tab:partitions-beagle_individual}
\begin{tabnote}
%% Partition comparisons after Beagle score averaging %%
Score columns give accuracy (\%) over 100 pairs. Single run gives the mean (sample standard deviation) over ten phasing runs, and Aggregation gives the accuracy after averaging the ten signed scores. Phased-IBD is shared across partitions. TA-HMM, transmission-asymmetry hidden Markov model; IBD, identity by descent. cM, centimorgan.
\end{tabnote}
\end{table}

%% Additional comparisons on fixed phased outputs %%
Tables~\ref{tab:partitions-topmed} and~\ref{tab:partitions-beagle_individual} compare orientation accuracy across block partitions and scored marker sets. Within each input panel and reference setting, the comparisons use the same phased output. For each reduced panel in both settings, we compare scoring input markers alone with scoring them together with additional imputed 1240K sites. Marker selection and block construction follow the rules in Sections~\ref{app:marker-selection} and~\ref{app:block-construction}.

%% Accuracy maintained across block partitions %%
In the large-reference setting, TA-HMM achieves $99$--$100\%$ accuracy on the 1240K panel and $93$--$99\%$ using input markers from the reduced panels across the four partitions in Table~\ref{tab:partitions-topmed}. TA-HMM exceeds phased IBD by $33$--$45$ percentage points across all tested partitions and scored marker sets in this setting, extending the input-marker comparison in Section~\ref{sec:1000g}.

%% Method-specific use of additional imputed sites %%
With the hotspot partition, including imputed sites leaves TA-HMM accuracy unchanged or improves it on all three reduced panels in the large-reference setting (Table~\ref{tab:partitions-topmed}). Local hard accuracy also improves on all three panels. Phased IBD improves on Affymetrix 6.0 but decreases on Human Origins and 390K.

In the small-reference setting, adding imputed sites increased TA-HMM accuracy after score averaging for three of the four partitions on Human Origins and reduced it for all four on Affymetrix 6.0, with mixed results on 390K (Table~\ref{tab:partitions-beagle_individual}). The Mendelian-informed child switch-error rate was lower on all three panels when imputed sites were included in scoring, even where orientation accuracy declined.

%% Accuracy gains from score aggregation %%
For the marker sets used in Section~\ref{sec:1000g}, Table~\ref{tab:partitions-beagle_individual} shows that averaging scores improves TA-HMM accuracy by $5.2$--$6.1$ percentage points with equal-cM blocks on 1240K and by $3.3$--$5.9$ percentage points on Human Origins. On both panels, the averaged TA-HMM scores outperform phased IBD and the corresponding local hard score across the four partitions. On 390K, averaged TA-HMM accuracies range from $48\%$ to $55\%$, compared with $54\%$ for phased IBD.

%% Bridge-sign stability in the two reference settings %%
In the large-reference setting, all brackets excluding zero when scoring input markers give the correct orientation across the four panels and four partitions. On 390K, including imputed sites increases the number of hotspot brackets excluding zero from 79 to 92, of which 91 give the correct orientation. In the small-reference setting with the hotspot partition and the marker sets used in Section~\ref{sec:1000g}, the averaged bracket excludes zero for 19, 8, 6 and 5 pairs on 1240K, Human Origins, 390K and Affymetrix 6.0, respectively. Of these, 12, 4, 3 and 3 are correctly oriented.

\section{Experimental design and data processing}\label{app:experimental-details}

%% Simulation generation and real-data phasing procedures %%
This section describes the generation of simulated transmissions and switch errors, followed by the genotype preparation and statistical phasing procedures for the 1000 Genomes data.

\subsection{Simulated transmissions and switch errors}\label{app:simulation-processing}

%% Founder selection and replicated meioses %%
We sample 200 European individuals without replacement from the expanded 1000 Genomes Project \citep{ByrskaBishop2022} and assign them to 100 fixed founder pairs. The two founders within each pair belong to different reported pedigree connected components. One is designated as the evaluated parent and assigned maternal or paternal status at random, while the other serves as the mate. Ped-sim \citep{Caballero2019} generates one child through one meiosis from each founder. Crossover positions are simulated using the sex-averaged Eagle genetic map for GRCh38 \citep{EagleGeneticMap} and the chromosome- and sex-specific Campbell interference parameters supplied to Ped-sim. The evaluated parent--child pair consists of the designated parent and that child. We generate four independent meiosis replicates with the same founder assignments. The same genetic map is used for scoring, with genome-wide scores summed over autosomes.

%% Simulated switch errors and matched scoring inputs %%
We select biallelic SNPs and keep the first SNP record in file order when multiple records share a position. We then retain only sites with complete phased genotypes in all 200 founders and 100 children in each replicate. Starting from the known haplotypes, we introduce switch errors directly into both members of each evaluated parent--child pair rather than perform statistical phasing. For each evaluated individual and chromosome, let $I_j$ indicate a switch at the $j$th boundary between consecutive retained heterozygous sites. We generate $(I_j)$ as a stationary binary Markov chain with $I_1\sim\operatorname{Bernoulli}(\epsilon)$ and transition probabilities
\begin{align*}
\Prb(I_{j+1}=1\mid I_j=0)=\epsilon(1-\eta),\qquad
\Prb(I_{j+1}=1\mid I_j=1)=\epsilon+\eta(1-\epsilon).
\end{align*}
For $0<\epsilon<1$, this chain has $\E[I_j]=\epsilon$ and $\operatorname{Corr}(I_j,I_{j+h})=\eta^{h}$. We retain the original haplotype labels at the first heterozygous site and exchange the two labels whenever $I_j=1$. The exchanged labels remain in effect until the next switch. This changes phase without altering genotypes. At $\epsilon=0$ no switch occurs, so the same true-haplotype inputs are used for all three dependence settings. The evaluated values are
\[
\eta\in\{0,0.2,0.5\},\qquad
\epsilon\in\{0,0.0005,0.001,0.002,0.003,0.004,0.005,0.006,0.008,0.01\}.
\]

% Random draws are reproducible from a fixed master seed and the condition identifiers.
For each meiosis replicate and $(\epsilon,\eta)$ condition, we generate one switch-error chain per individual and chromosome, independently across individuals and chromosomes. All partitions and scoring methods use the same haplotypes with these switch errors.

To isolate the effects of switch errors, we introduce no genotype errors and hold $p_0$, estimated from the true haplotypes, fixed across error conditions. For each meiosis replicate, chromosome and block partition, we estimate $p_0$ from the true-haplotype match matrices of the $N=100$ pairs using
\[
p_0^{\mathrm{raw}}
=\frac{1}{3NT}\sum_{i=1}^{N}\sum_{t=1}^{T}
\frac{\sum_{z\in\mathcal Z}M_{i,t}^{\circ}(z)-\max_{z\in\mathcal Z}M_{i,t}^{\circ}(z)}{n_t},
\]
where $M_{i,t}^{\circ}$ is the match matrix for pair $i$ in block $t$, and $n_t$ is the number of markers in that block. The $T$ blocks are shared by all pairs. We apply the clipping rule in Section~\ref{app:baseline-parameters} to obtain $p_0$.

An additional check using pair-specific $p_0$ estimates from the observed match matrices gave similar TA-HMM accuracies across the 120 conditions in Section~\ref{sec:simulation}, with differences of at most $0.75$ percentage points. The unequal-error comparisons in Section~\ref{app:asymmetric-switch-errors} also gave similar accuracies with pair-specific estimates.

\subsection{Statistical phasing of the 1000 Genomes data}\label{app:nygc-reconstruction}

%% Pedigree labels and unphased target genotypes %%
For the 1000 Genomes analysis, we restrict the NYGC whole-genome variant calls \citep{NYGC3202:2022} to the 1240K SNP panel. The Human Origins, 390K and Affymetrix 6.0 inputs retain the intersections with the corresponding marker panels. Each parent--child pair is extracted from a reported trio, with pedigree directions providing the evaluation labels. The phasing inputs contain unphased genotype calls at biallelic SNPs. Within each reference setting, we phase the same target individuals separately for each input panel.

%% Eagle phasing with the TOPMed panel %%
In the large-reference setting, we use the NHLBI BioData Catalyst TOPMed Imputation Server. Each target individual is phased separately against the reference panel using Eagle \citep{LohEtAl:2016}. The recorded pipeline is Genotype Imputation 2.0.13-statgen.5, with reference panel release topmed-r3 \citep{TaliunEtAl:2021,TOPMedR3} and Minimac~4.1.6 imputation on GRCh38 coordinates. The server's imputation quality threshold is $R^2=0.3$. Input markers are identified by the server's annotation of sites present in the submitted panel. The comparisons in Section~\ref{sec:1000g} use input markers for all four panels. Additional comparisons including imputed markers are reported in Section~\ref{app:density-results}.

%% Individual Beagle phasing %%
In the small-reference setting, we use Beagle~5.5, build 27Feb25.75f \citep{BrowningTianZhouBrowning:2021,Beagle55}. The reference contains 3,052 individuals from the expanded 1000 Genomes Project after removing the 150 evaluation individuals. We use a 3,030-individual reference panel for the six individuals in the four pairs requiring additional relative exclusions. We phase each target individual separately against the reference panel and repeat the procedure with ten different seeds. Beagle imputation \citep{BrowningZhouBrowning:2018} is enabled, and the 1240K input comparison includes both input and imputed markers. Marker selection is described in Section~\ref{app:marker-selection}.

%% Common genetic coordinates for both scores %%
TA-HMM and phased IBD use the Eagle GRCh38 genetic map \citep{EagleGeneticMap}, supplied in PLINK format. TA-HMM assigns marker coordinates by linear interpolation and uses the nearest endpoint value outside the map range. The physical endpoints of called IBD segments are converted to genetic coordinates by the same rule.

\fi

\FloatBarrier
\IfFileExists{references.bib}{%
  \bibliographystyle{biometrika}\bibliography{references}%
}{\input{original-references.bbl}}

\end{document}